%% file: main.tex
\documentclass[opre,nonblindrev]{informs3_hide}

\OneAndAHalfSpacedXI

\input{Preamble}

\input{CommonComnands}
\usepackage{natbib}
\bibpunct[, ]{(}{)}{,}{a}{}{,}%
\def\bibfont{\small}%
\usepackage[colorlinks,allcolors=blue]{hyperref}

\TheoremsNumberedThrough

\EquationsNumberedThrough

\MANUSCRIPTNO{}
\newcommand{\bootweak}{
\underset{\omega}{\overset{p}{\rightsquigarrow}}
}

\begin{document}

\RUNAUTHOR{Chen, Hong, Luo, and Zhang}
\RUNTITLE{Semi-SGD}

\TITLE{Online Learning with Semiparametric Stochastic Approximation}

\ARTICLEAUTHORS{
\AUTHOR{Mingli Chen \thanks{Department of Economics, The University of Warwick}
	Han Hong \thanks{Department of Economics, Stanford University}
	Ye Luo \thanks{Faculty of Business and Economics, The University of Hong Kong}
	Zhengyu Zhang \thanks{School of Economics, Shanghai University of Finance and Economics}
}
}

\ABSTRACT{
We study online estimation and inference using
stochastic gradient descent (SGD) for semiparametric models
where observations arrive sequentially.
The model combines a finite-dimensional parameter of interest with
an infinite-dimensional nuisance function approximated by a sieve
whose dimension may grow over time.
We propose a semiparametric SGD (Semi-SGD) algorithm based on a
zero-padding scheme that preserves the
prediction-space geometry when new basis
functions are introduced. At a common terminal sieve dimension,
we derive prediction risk bounds of the same order
for the padded estimator and the non-padded benchmark, which
holds the sieve dimension fixed within each run, under their
respective regularity conditions. For both schemes, we establish
asymptotic normality for smooth scalar functionals of the
semiparametric parameter and show that the online multiplier
bootstrap yields asymptotically valid confidence intervals at
predetermined horizons.
}


\maketitle
\clearpage

\section{Introduction}
Stochastic approximation methods---and stochastic gradient descent (SGD) in particular---are increasingly used in empirical work where data arrive sequentially and decisions must be updated in real time. In many economic environments (e.g.\ online platforms, high-frequency markets, administrative records, and large-scale experimental systems), observations are generated continuously, storage is costly, and recomputing an estimator from scratch after each new observation is infeasible. SGD offers a computationally attractive alternative: it updates an estimate without storing the full data history, with storage and per-period arithmetic costs determined by the current parameter dimension rather than by the number of previously processed observations.

The classical roots of SGD go back to the stochastic approximation algorithms of \citet{robbins1951stochastic} and \citet{kiefer1952stochastic}, and subsequent refinements that improve efficiency and stability (e.g.\ Polyak--Ruppert averaging \citep{ruppert1988efficient, polyak1992acceleration}).

While earlier work primarily emphasized estimation, statistical inference for SGD poses distinct challenges. A large modern literature studies statistical inference for SGD and related stochastic optimization methods \citep[e.g.][]{chen2020statistical,forneronng2021three, forneron2022estimation,fang2018online,chen2021first, zhu2023online,lee2022fast}. Much of this work focuses on fixed-dimensional parameters, where the target is a finite-dimensional minimizer of a population objective and the algorithm evolves in a fixed Euclidean space.

This paper studies a different but empirically important regime: online estimation and inference in semiparametric models where the parameter of interest is low-dimensional, but the nuisance component is infinite-dimensional and must be approximated. Specifically, we consider the semiparametric additive model
\begin{equation}\label{eq:model_intro}
y_t = x_t^\top\theta^*_1 + \lambda^*(v_t) + \varepsilon_t,
\qquad
\mathbb{E}[\varepsilon_t\mid x_t,v_t]=0,
\end{equation}
where $\theta^*_1\in\mathbb R^{d}$ is the parameter of interest (with fixed $d$) and
$\lambda^*(\cdot)$ is an unknown function capturing nonlinearities or high-dimensional structure.
This specification arises, for example, in control-function corrections for endogeneity, and as a building block in semiparametric and double/debiased machine learning procedures, where $\lambda^*(\cdot)$ represents a nuisance regression or correction term.

To estimate the nuisance component $\lambda^*(\cdot)$, we employ sieve approximations of the form $P^{k}(v_t)^\top\theta_2$, where $k$ denotes the sieve dimension. Our framework uses this generic construction in two distinct ways that differ in whether the approximation dimension is fixed within the data stream (the non-padded benchmark) or allowed to expand over time (the padded scheme).

In the non-padded benchmark, for each terminal horizon $T$, a sieve dimension
$k_T$ is selected in advance and held fixed throughout every update in that
run. Thus the estimator evolves in the single Euclidean space
$\mathbb R^{d+k_T}$. Across the triangular array of experiments, $k_T\to\infty$ as $T\to\infty$.

In the padded scheme, the sieve dimension is a non-decreasing sequence
$\{k_t\}$ that changes within the data stream. The iterate at time $t$ lies in
$\mathbb R^{d+k_t}$ and must be embedded into the enlarged space whenever
$k_{t+1}>k_t$. The resulting zero-padding step preserves previously estimated
coordinates while initializing newly introduced basis coefficients at zero.

This distinction separates classical sieve triangular-array asymptotics from
genuine within-stream dimension growth.
In both cases, the terminal sieve dimension $k_T$ may diverge as $T\to\infty$.

Computationally, Semi-SGD is a one-pass procedure that requires no storage of past observations. Storage and per-update arithmetic costs scale linearly with the current parameter dimension, $O(d+k_T)$ in the non-padded benchmark
and $O(d+k_t)$ in the padded scheme. For inference, the online multiplier procedure maintains $\mathcal B$ perturbed SGD paths alongside the original recursion, with computational and storage costs scaling linearly in $\mathcal B$ and the current model dimension. Statistically, the method combines a fixed-dimensional parameter of interest with an expanding nuisance approximation.

This paper develops a unified Semi-SGD framework that accommodates both fixed
and increasing sieve dimensions and delivers risk bounds together
with asymptotically normal inference for smooth scalar functionals of the semiparametric parameter $(\theta_1^*,\lambda^*)$, including fixed linear contrasts of $\theta_1^*$. For online nonparametric regression, \citet{zhang2022sieve} establish minimax-optimal convergence rates over Sobolev ellipsoids using an increasing-dimensional sieve and Polyak averaging. We study the terminal SGD iterate in a semiparametric setting, where sieve approximation bias can also affect estimation of the finite-dimensional parameter. More importantly, we develop a distributional theory for smooth functionals of the semiparametric parameter and establish the validity of an online multiplier bootstrap for both the non-padded and padded schemes.

\paragraph{Contributions.}
First, we provide a unified error decomposition for online Semi-SGD that
separates (a) stochastic estimation error within the current sieve space, (b)
sieve approximation bias, and (c) the additional dimension-jump terms induced
by within-stream sieve expansion. Second, we establish risk bounds for the
padded recursion under conditions ensuring that contraction dominates both
stochastic noise and dimension-expansion effects. At a common terminal sieve dimension $k_T$, both schemes yield prediction risk bounds of order $k_TT^{-\alpha}$ under their respective moment, stability, and growth conditions.
Third, we develop online multiplier-bootstrap procedures for the fixed and
padded recursions. We establish conditional bootstrap validity for both procedures at predetermined terminal horizons and examine their finite-sample performance numerically. Both procedures use one pass through the data and modest storage.

\section{Motivation and Literature}

Economic decisions are often made while the data needed to improve them are
still arriving. A digital platform, for example, may observe transactions one
at a time and want to update a price-response coefficient as it learns about
new markets and customers. The response can depend linearly on price or another
policy variable while varying nonlinearly with market characteristics,
customer composition, or a control-function index. Similarly, an agency
monitoring a wage or training program may wish to update a return-to-schooling
or treatment-effect estimate as administrative records arrive, while flexibly
adjusting for covariates or selection. \footnote{ Covariates may also be constructed from textual data. For examples of text-based economic measurement, see \citet{demingkahn2018skill} on skill requirements in job postings and \citet{chenetal2026evolution} on the evolution of research topics in econometrics.} In these settings, repeatedly storing
the full history and refitting a flexible model can be costly or too slow for
timely decisions. Yet a purely parametric online regression risks confounding
the coefficient of interest with misspecified nonlinearities. The semiparametric
structure in \eqref{eq:model_intro} addresses this tension: it keeps the
parameter of interest finite-dimensional while allowing the nuisance
component to be approximated flexibly.

Other economic applications have the same combination of a low-dimensional
coefficient and a flexible nuisance relationship. In production economics,
firm-level output and input records can be used to update estimates of output
elasticities while allowing productivity to vary with firms' observed choices
and latent conditions; control-function approaches to production-function
estimation illustrate the role of modeling these unobservables
\citep{olley1996dynamics,levinsohn2003estimating}. In consumer finance, a
lender receiving loan applications and repayment outcomes sequentially may
wish to update the effect of credit scores or contract terms on lending
outcomes while flexibly accounting for borrower risk; the effects of credit
scoring on consumer lending are studied by \citet{einav2013impact}. In
environmental and agricultural economics, ongoing weather and crop reports
could motivate updating estimates of the effect of weather shocks on output,
with a nonlinear response to temperature and precipitation; the economic
impacts of weather variation on agricultural output are examined by
\citet{deschenes2007economic}. These examples illustrate settings in which sequential updating of an
interpretable economic parameter alongside a flexible nuisance component may
be useful.

This problem connects stochastic approximation with the econometric
literatures on series estimation and semiparametric regression.
Robbins--Monro stochastic approximation and its subsequent developments
provide the foundation for recursive estimation, while Polyak--Ruppert
averaging and modern SGD analyses clarify how learning-rate choices affect
stability and statistical accuracy
\citep{robbins1951stochastic,kiefer1952stochastic,kushner2003stochastic,
ruppert1988efficient,polyak1992acceleration}. In semiparametric econometrics,
series methods provide a flexible representation of unknown functions and
support large-sample inference for functionals of those objects
\citep{robinson1988root,newey1997convergence,newey1999nonparametric,
chen2007large}. Applications such as control-function approaches to
endogeneity illustrate why this flexibility matters: the coefficient of
interest may be interpretable, but credible estimation can depend on modeling
an unknown conditional relationship or selection correction
\citep{blundell2004endogeneity,lee2007endogeneity}.

The online-learning literature establishes that stochastic updates can be
effective when observations arrive sequentially, including in adaptive
nonparametric learning and online regression
\citep{chen1998nonparametric,bottou1998online}. More directly,
\citet{zhang2022sieve} study sieve SGD for online nonparametric regression.
In our partially linear model, we study both prediction risk
and inference for smooth functionals of the semiparametric
parameter, including individual regression coefficients.
The distinction matters in applications such as pricing or
program evaluation, where a flexible prediction is useful
but the economic object of interest is often a particular
price or treatment effect.
In related work, \citet*{chen2026fast} develop online inference
for semiparametric monotone index models using averaged iterates
and random scaling. Our analysis focuses on the terminal SGD
iterate and establishes the validity of an online multiplier
bootstrap under both fixed-within-run and increasing sieve
dimensions.

A further challenge is that there are two different ways to use a sieve in a
stream. One can choose a terminal dimension $k_T$ in advance and use that
dictionary at every update, or let the dimension $k_t$ grow as new data
arrive. Classical sieve theory primarily studies approximation and sampling
properties as the dimension grows with sample size; fixed-dimensional SGD
theory, in turn, analyzes updates in a single parameter space. Neither
perspective alone captures a recursion whose state space and approximation
target change during the data stream. In the padded scheme studied here, new
coordinates are initialized at zero, and the analysis must account for both
the changing target and the additional updates associated with dimension
increases. We use the prediction norm to control these effects and obtain risk bounds of the same order for both schemes at a common terminal sieve dimension.

Finally, online estimation is useful for economic decisions only if uncertainty
can also be quantified without a second pass through the data. Existing work
establishes asymptotic inference for fixed-dimensional SGD and develops online
bootstrap methods in parametric settings
\citep{chen2020statistical,fang2018online}. The multiplier procedure of \citet{fang2018online} uses averaged iterates; our inference concerns the terminal iterate. For both sieve procedures, we establish asymptotic normality for smooth scalar functionals of the semiparametric parameter, including fixed linear contrasts of $\theta_1^*$. We also establish the conditional validity of an online multiplier bootstrap at predetermined horizons. Together, these results connect flexible
semiparametric modeling with a genuinely sequential algorithm, clarifying both
the statistical cost of approximation and the additional stability
requirements created by an expanding sieve.

\section{Model Setup}\label{sec:setup}

Let $U_t=(y_t,x_t,v_t)$ denote the observation at time $t$, where $y_t\in\mathbb R$ is the response variable,
$x_t\in\mathcal{X}\subset\mathbb R^{d}$ with fixed $d$, and $v_t\in\mathcal V\subset\mathbb R^{d_v}$.
Let $\mathcal{F}_t:=\sigma(U_1,\ldots,U_t,\theta_0)$ denote the filtration up to time $t$. The initial iterate $\theta_0$ is deterministic or independent of the observation sequence.

We work with the semiparametric model \eqref{eq:model_intro}. We assume that the structural parameter $\theta^*:=(\theta_1^*,\lambda^*)$ is the unique pair $(\theta_1,\lambda)$ satisfying
\begin{equation*}
\mathbb{E}[y_t\mid x_t,v_t]=x_t^\top\theta_1+\lambda(v_t)\quad\text{almost surely},
\end{equation*}
where $\lambda$ ranges over the closed linear span of the basis specified below.

\subsection{Sieve approximation and sieve projection targets}
\label{subsec:sieve}
Let $P_v$ denote the common distribution of $v_t$ and, for any square-integrable
function $f$, define
$\|f\|_{L_2(P_v)}
:=
\left(\int f(v)^2\,dP_v(v)\right)^{1/2}$.
We assume the true nonparametric component admits the series representation
\begin{equation*}
\lambda^*(v)
=
\sum_{j=1}^\infty c_j\,p_j(v),
\end{equation*}
where $\{p_j(\cdot)\}_{j\ge1}$ is a known orthonormal system in $L_2(P_v)$ whose closed linear span contains $\lambda^*$. For each $j$, the function $p_j(\cdot)$ is specified before observing the stream and does not change as $k$ increases. For some constant $C>0$, the coefficients satisfy
\begin{equation}\label{eq:coef_decay}
|c_j|
\le
C (j+1)^{-(\varphi+1/2)},
\qquad
\varphi>1/2.
\end{equation}

Condition~\eqref{eq:coef_decay} imposes a polynomial decay bound on the series coefficients for the given ordering of the basis functions, with larger values of $\varphi$ corresponding to faster decay. The restriction $\varphi>1/2$ ensures absolute summability of the coefficients. The decay bound determines the rate of sieve approximation and, in the padded scheme, controls the magnitude of the additional target coefficients introduced as the sieve dimension increases.

We introduce several notations. For ease of reading, let a positive integer $k$ denote the dimension of a sieve basis.  For each $k$, define the sieve expansion $P^{k}(v) = \big(p_1(v),\dots,p_{k}(v)\big)^\top$ and the sieve space
\begin{equation*}
\mathcal S_{k}
:=
\Bigl\{ P^{k}(\cdot)^\top \theta_2 \,\Big|\, \theta_2\in\mathbb R^{k} \Bigr\}.
\end{equation*}
The population $L_2(P_v)$ projection of $\lambda^*(\cdot)$ onto $\mathcal S_{k}$ is
\[
\lambda^*_{k}(v):= P^{k}(v)^\top\theta^*_{k,2},
\qquad
\theta^*_{k,2} := (c_1,\ldots,c_k)^\top,
\]
with the approximation error
\[
r^*_{k}(v) := \lambda^*(v)-\lambda^*_{k}(v).
\]

Under condition \eqref{eq:coef_decay}, standard orthonormal series arguments imply the approximation bound \citep{newey1997convergence,chen2007large}
\begin{equation}\label{eq:sieve_rate}
\|\lambda^*-\lambda^*_{k}\|_{L_2(P_v)}
=
O(k^{-\varphi}).
\end{equation}
If Eq.~\eqref{eq:coef_decay} holds with $\varphi=r/d_v$, the approximation error is $O(k^{-r/d_v})$. Here $r$ is the smoothness order specified in Assumption~\ref{ass:data}(ii) below.

Define the full regressor (dictionary) vector
\begin{equation*}
\Phi^{k}(w_t)
:=
\bigl(x_t^\top,\,P^{k}(v_t)^\top\bigr)^\top
\in\mathbb R^{d+k}.
\end{equation*}
Here $w_t:=(x_t^\top,v_t^\top)^\top$, and $\mathcal W$ denotes its support.
Throughout, the superscript $k$ indexes the sieve dimension; the fixed
parametric dimension $d$ is suppressed from the notation.

Define the associated sieve projection target
\begin{equation*}
\theta^*_{k}
:=
\begin{pmatrix}
	\theta_1^*\\
	\theta^{*}_{k,2}
\end{pmatrix}
\in
\mathbb R^{d+k}.
\end{equation*}

Then the model admits the finite-dimensional representation
\begin{equation*}
y_t
=
\Phi^{k}(w_t)^\top \theta^*_{k}
+
r^*_{k}(v_t)
+
\varepsilon_t.
\end{equation*}
As $k\to\infty$, $\lambda^*_{k}\to\lambda^*$ in $L_2(P_v)$.

\subsection{Semi-SGD: fixed dimension vs.\ padded increasing dimension}
For a generic sieve dimension $k$, let
$\theta_t=(\theta_{1,t}^\top,\theta_{2,t}^\top)^\top\in\mathbb R^{d+k}$,
where $\theta_{1,t}\in\mathbb R^d$ and $\theta_{2,t}\in\mathbb R^k$.
The subscript $t$ indexes stochastic evolution, whereas $k$ indexes sieve
complexity.

To formulate the Semi-SGD algorithm, let $f_k(\theta;U_t)$ be a per-period loss defined on $\mathbb R^{d+k}$, and
define the stochastic negative-gradient map
\[
G_k(\theta;U_t):=-\nabla_\theta f_k(\theta;U_t).
\]
Define its population counterpart by $\bar G_k(\theta):=\mathbb{E}[G_k(\theta;U_t)]$. Whenever $\bar G_k$ is differentiable at the sieve projection target $\theta_k^*$, let
\[
A_k:=-\nabla_\theta\bar G_k(\theta_k^*)
\]
denote the negative Jacobian of the sieve-restricted population map.
Throughout the subsequent analysis, we use the squared loss
\[
f_k(\theta;U_{t+1})
=
\frac12\bigl(y_{t+1}-\Phi^k(w_{t+1})^\top\theta\bigr)^2,
\]
so the stochastic negative-gradient map takes the form
\begin{equation}\label{eq:grad-sq-loss}
G_k(\theta;U_{t+1})
=
\bigl(y_{t+1}-\Phi^k(w_{t+1})^\top\theta\bigr)\Phi^k(w_{t+1}).
\end{equation}
The sieve dimension may increase with the terminal horizon $T$ while remaining fixed within each run (the non-padded benchmark), or increase with the time index $t$ within the data stream (the padded scheme). Let $\eta_0>0$ and $\alpha\in(1/2,1]$. For both schemes, the nominal step size $\eta_0 t^{-\alpha}$, $t\ge1$, is subject to a dimension-dependent upper bound specified below.

\paragraph{(A) Fixed-within-run benchmark.}
For each terminal horizon $T$, choose $k_T$ in advance and use this same
dimension at every update:
\begin{equation}\label{eq:sgd-fixedk}
\theta_{t+1}
=
\theta_t+\eta_tG_{k_T}(\theta_t;U_{t+1}),
\qquad
\theta_t\in\mathbb R^{d+k_T},\qquad t=0,\ldots,T-1.
\end{equation}
This mirrors classical sieve estimation in the sense that the algorithm evolves in a fixed parameter space for a given sample length. Hence no padding or dimension-jump term appears in
this benchmark.

For each $k$, define $\zeta_0(k):=\sup_{w\in\mathcal W}\|\Phi^k(w)\|_2$. For this run, use
\begin{equation}\label{eq:fixed-step}
\eta_{t,T}:=\min\{\eta_0t^{-\alpha},\,\bar\eta/\zeta_0(k_T)^2\},\quad t\ge1,
\qquad \eta_{0,T}:=\eta_{1,T},
\end{equation}
where $\bar\eta>0$ is a sufficiently small fixed constant. Throughout the fixed-within-run analysis, we suppress the dependence on $T$ and write $\eta_t$ for $\eta_{t,T}$ for $t\ge1$. At $t=0$, the step size in the recursions and sums is $\eta_{0,T}$. The upper bound controls early updates with the full terminal dictionary; after $O(\zeta_0(k_T)^{2/\alpha})$ updates, the step size equals $\eta_0t^{-\alpha}$. This is motivated by the initial constant-step and subsequent decreasing-step strategy in \citet[Theorem 3.2]{gower2019sgd}; the stability calculation below accounts for the sieve dimension and the potentially nonzero gradient at the sieve projection target.

\paragraph{(B) Increasing dimension (padded scheme).}
Let $\{k_t\}_{t\ge1}$ be a predetermined non-decreasing sequence of positive integers. For the padded scheme, set
\[
\eta_t:=\min\{\eta_0t^{-\alpha},\,\bar\eta/\zeta_0(k_{t+1})^2\},\qquad t\ge1,
\]
where the constant $\bar\eta>0$ may differ from that used in the non-padded benchmark. For the first update, set $\widetilde\theta_0=\theta_0\in\mathbb R^{d+k_1}$ and use $\min\{\eta_0,\bar\eta/\zeta_0(k_1)^2\}$. For $t\ge1$, embed $\theta_t\in\mathbb R^{d+k_t}$ into the next parameter space by
\[
\widetilde\theta_t
=
\begin{pmatrix}
\theta_{1,t}\\
\theta_{2,t}\\
\mathbf 0_{k_{t+1}-k_t}
\end{pmatrix}
\in\mathbb R^{d+k_{t+1}}.
\]
The padded recursion is
\begin{equation}\label{eq:sgd_incdim_setup}
\theta_{t+1}
=
\widetilde\theta_t
+
\eta_tG_{k_{t+1}}(\widetilde\theta_t;U_{t+1}),
\qquad
\theta_{t+1}\in\mathbb R^{d+k_{t+1}}.
\end{equation}
Thus the gradient is evaluated in the same enlarged space as the padded
iterate. The fixed and padded schemes may have the same terminal dimension
$k_T$, but they follow different dimension paths before time $T$.

\subsection{Prediction geometry and gradient bias}
\paragraph{Prediction geometry.} Under squared loss, the negative Jacobian defined above coincides with the population second-moment matrix:
\[
A_{k}=\mathbb E\!\left[\Phi^{k}(w_t)\Phi^{k}(w_t)^\top\right]\in\mathbb R^{(d+k)\times(d+k)}.
\]
When $A_k$ is positive definite, define the prediction inner product and norm for $u,v\in\mathbb R^{d+k}$ by
\begin{equation}\label{eq:d_inner_norm}
\langle u,v\rangle_{d,k}:=u^\top A_{k}v,
\qquad
\|u\|_{d,k}:=\sqrt{\langle u,u\rangle_{d,k}}.
\end{equation}
Equivalently,
\[
\|u\|_{d,k}^2
= u^\top A_{k}u
= \mathbb E\!\left[\big(\Phi^{k}(w_t)^\top u\big)^2\right],
\]
so $\|\cdot\|_{d,k}$ is the population prediction norm.

For any $\theta,\vartheta\in\mathbb R^{d+k}$,
\begin{equation}
\|\theta-\vartheta\|_{d,k}^2
=\mathbb E\!\left[\big(\Phi^{k}(w_t)^\top(\theta-\vartheta)\big)^2\right]
=\mathbb E\!\left[\big(x_t^\top(\theta_1-\vartheta_1)+P^{k}(v_t)^\top(\theta_2-\vartheta_2)\big)^2\right],
\end{equation}
which couples the parametric and sieve components through the joint distribution of $(x_t,v_t)$. These components are orthogonal under the prediction inner product if and only if $\mathbb{E}[x_tP^{k}(v_t)^\top]=0$.

When the eigenvalues of $A_k$ lie between constants $0<\psi\le C<\infty$, the prediction and Euclidean norms satisfy
\[
\psi\|u\|_2^2\le \|u\|_{d,k}^2\le C\|u\|_2^2,
\qquad u\in\mathbb R^{d+k}.
\]
Assumption~\ref{ass:static-Phi} imposes this condition at $k=k_T$ for the
fixed-within-run benchmark, whereas Assumption~\ref{ass:uniform}(i) imposes it
uniformly over the dimensions visited by the padded scheme.

\paragraph{Gradient Bias.}
Evaluating the population gradient map at the sieve projection target $\theta^*_{k}$ yields:
\begin{equation}\label{eq:gradient-bias}
	\bar{G}_{k}(\theta^*_{k}) = \mathbb{E}\left[ \Phi^{k}(w_{t+1}) \bigl( y_{t+1} - \Phi^{k}(w_{t+1})^\top \theta^*_{k} \bigr) \right]
	=\mathbb E\!\left[\Phi^{k}(w_{t+1})\big(\lambda^*(v_{t+1})-\lambda^*_{k}(v_{t+1})\big)\right].
\end{equation}
This bias term reflects the cost of approximating the infinite-dimensional $\lambda^*(\cdot)$ with a finite sieve. By Cauchy--Schwarz and the upper eigenvalue bound,
$$
\bigl\|\bar{G}_{k}(\theta^*_{k})\bigr\|_2
\leq \sqrt{\lambda_{\max}(A_{k})}
\cdot \bigl\|\lambda^*(\cdot) - \lambda^*_{k}(\cdot)\bigr\|_{L_2(P_v)}
= O\!\bigl(\bigl\|\lambda^* - \lambda^*_{k}\bigr\|_{L_2(P_v)}\bigr).
$$
Under squared loss, the solution to $\bar G_k(\theta)=0$ is $\theta_k^*+A_k^{-1}\bar G_k(\theta_k^*)$, whereas the sieve projection target $\theta_k^*$ retains the structural coefficient $\theta_1^*$. The prediction norm of the difference between the two is at most $\psi^{-1}\|\bar G_k(\theta_k^*)\|_{d,k}$.

\section{Semiparametric Stochastic Approximation: Fixed-Within-Run Benchmark}
\label{sec:fixed-risk}

For each terminal horizon $T$, select $k_T$ before the recursion begins and
hold it fixed at every update. Thus all iterates in this section belong to
$\mathbb R^{d+k_T}$, and the matrix $A_{k_T}$ and the norm
$\|\cdot\|_{d,k_T}$ are time-invariant within the run. The notation suppresses
a possible triangular-array superscript on $\theta_t$; in particular,
$\theta_t$ denotes the iterate from the run whose terminal horizon is $T$.

\begin{assumption}[Data and Smoothness]\label{ass:data}
\begin{itemize}
\item[(i)]
The observations $\{U_t=(y_t,x_t,v_t)\}_{t\ge1}$ are independently and identically distributed, and
$\mathcal F_t:=\sigma(U_1,\ldots,U_t,\theta_0)$. The support of
$(x_t,v_t)$, $\mathcal X\times\mathcal V\Subset
\mathbb R^d\times\mathbb R^{d_v}$, is compact.
\item[(ii)]
The function $\lambda^*(\cdot)$ is $r$-times continuously differentiable on
the interior of $\mathcal V$, with $r\ge3$.
\end{itemize}
\end{assumption}

For matrices $A$, $\|A\|=[\operatorname{tr}(A^\top A)]^{1/2}$ denotes the Frobenius norm and $\|A\|_{\operatorname{op}}=\sup_{\|u\|_2=1}\|Au\|_2$ denotes the Euclidean operator norm. For symmetric matrices $A$ and $B$ of the same dimension, write $A\preceq B$ when $B-A$ is positive semidefinite.

\begin{assumption}[Eigenvalue Stability]\label{ass:static-Phi}
There exist constants $0<\psi\le C<\infty$, independent of $T$, such that for
every terminal horizon $T$,
\[
\psi I_{d+k_T}\preceq A_{k_T}\preceq CI_{d+k_T}.
\]
\end{assumption}
Assumption~\ref{ass:static-Phi} requires the fixed-within-run Gram matrix to be
uniformly well conditioned along the sequence $\{k_T\}$.
By orthonormality, the Schur complement $\mathbb{E}[x_tx_t^\top]-\mathbb{E}[x_tP^k(v_t)^\top]\mathbb{E}[P^k(v_t)x_t^\top]$ is the second-moment matrix of the residual from projecting $x_t$ onto $\mathcal S_k$. At $k=k_T$, Assumption~\ref{ass:static-Phi} bounds this matrix below by $\psi I_d$, ensuring residual variation for coefficient identification as the sieve expands. If $x_t$ contains an intercept, the constant function must
lie outside the closed linear span of the sieve basis.

For polynomial or power-series bases, a typical envelope rate is $\zeta_0(k)\lesssim k$; for B-splines it is $\zeta_0(k)\lesssim k^{1/2}$. These envelope rates concern suitably normalized bases \citep{newey1997convergence,chen2007large}.

\begin{assumption}[Dictionary growth condition]\label{assump:P}
Along the sequence $T\to\infty$, $\zeta_0(k_T)^2T^{-\alpha/2}\to0$.
\end{assumption}

For the padded recursion, the existing basis functions remain unchanged as the sieve dimension increases. Spline knot refinement that changes these functions requires a corresponding transformation of the coefficients.

\begin{assumption}[Sieve dimension growth condition]\label{ass:power-con}
The fixed-within-run dimension satisfies
\[
k_T^{-2\varphi}=o(T^{-\alpha}),
\qquad \alpha\in(1/2,1].
\]
\end{assumption}
Assumption~\ref{ass:power-con} makes the squared sieve approximation error $o(T^{-\alpha})$, so it is negligible relative to the estimation-error bound in Proposition~\ref{Prop:Risk Bound}. By Assumption~\ref{ass:static-Phi}, Eqs.~\eqref{eq:sieve_rate} and~\eqref{eq:gradient-bias}, and Assumption~\ref{ass:power-con},
\[
\|\bar G_{k_T}(\theta_{k_T}^*)\|_{d,k_T}
\le C\|\lambda^*-\lambda_{k_T}^*\|_{L_2(P_v)}
=O(k_T^{-\varphi})=o(T^{-\alpha/2}).
\]
\begin{remark}[Choice of the sieve dimension]\label{rem:krate}
Let $k_T\asymp T^\nu$. For a dictionary satisfying $\zeta_0(k)\lesssim\sqrt k$, as in the Fourier design of Section~\ref{sec:simulations}, a sufficient condition for Assumptions~\ref{assump:P} and~\ref{ass:power-con} is $\alpha/(2\varphi)<\nu<\alpha/2$. This interval is nonempty when $\varphi>1$. The lower bound makes the sieve approximation error negligible at the scale of inference, $T^{-\alpha/2}$. By Eqs.~\eqref{eq:sieve_rate} and~\eqref{eq:gradient-bias} and Assumption~\ref{ass:static-Phi}, the gradient bias is $O(T^{-\nu\varphi})$. The upper bound ensures that $\zeta_0(k_T)^2=o(T^{\alpha/2})$. More generally, if $\zeta_0(k)\lesssim k^b$ for some $b\ge1/2$, the sufficient upper bound is $\nu<\alpha/(4b)$, and the interval is nonempty when $\varphi>2b$.
\end{remark}

\begin{assumption}[Stochastic gradient regularity]\label{assump:grad}
For the fixed dimension $k_T$, let
\[
\xi_{t+1}(\theta)
:=G_{k_T}(\theta;U_{t+1})-\bar G_{k_T}(\theta)
\]
denote the stochastic gradient noise.
\begin{enumerate}
\item[(i)] (Martingale difference property).
For every $\mathcal F_t$-measurable iterate $\theta_t$ with finite second moment,
$\mathbb{E}[\xi_{t+1}(\theta_t)\mid\mathcal F_t]=0$.
\item[(ii)] (Target gradient second moment).
There exists $C_G<\infty$, independent of $T$, such that
$\mathbb{E}[\|G_{k_T}(\theta_{k_T}^*;U_t)\|_{d,k_T}^2]\le C_G k_T$.
\item[(iii)] The initialization $\theta_0$ is independent of the observations and satisfies
$\sup_T\mathbb{E}[\|\theta_0-\theta_{k_T}^*\|_{d,k_T}^2]<\infty$.
\end{enumerate}
\end{assumption}

For any $\theta\in\mathbb R^{d+k_T}$, the squared-loss identity in Eq.~\eqref{eq:grad-sq-loss} and part (ii) give
\[
\mathbb{E}[\|G_{k_T}(\theta;U_t)\|_{d,k_T}^2]
\le 2C_G k_T+2C\zeta_0(k_T)^2\|\theta-\theta_{k_T}^*\|_{d,k_T}^2,
\]
where $C$ is the upper eigenvalue bound in Assumption~\ref{ass:static-Phi}. Together with the step-size upper bound and part (iii), this controls second moments along the recursion.

To illustrate part (ii), take $k=k_T$ and suppose that
$\mathbb E[\varepsilon_t^2\mid w_t]$ is uniformly bounded.
By Assumption~\ref{ass:static-Phi},
$\mathbb E[\|\varepsilon_t\Phi^k(w_t)\|_{d,k}^2]
\le C\mathbb E[\varepsilon_t^2\|\Phi^k(w_t)\|_2^2]=O(k)$.
The sieve-residual contribution is bounded by
$C\zeta_0(k)^2\|r_k^*\|_{L_2(P_v)}^2=o(1)$
by Eq.~\eqref{eq:sieve_rate} and Assumptions~\ref{assump:P} and~\ref{ass:power-con}.

\begin{proposition}[Risk Bound]\label{Prop:Risk Bound}
Suppose Assumptions~\ref{ass:data}--\ref{assump:grad} hold and the step sizes are given by
Eq.~\eqref{eq:fixed-step} with $\alpha \in (1/2, 1]$. When $\alpha = 1$, assume
additionally that $\psi\eta_0 > 1$. Then there exists a constant
$C_1 > 0$, independent of $T$, such that, for all
sufficiently large $T$,
\[
  \mathbb{E}\bigl[\|\theta_T - \theta^*_{k_T}\|_{d,k_T}^2\bigr]
  \le C_1 k_T T^{-\alpha}.
\]
\end{proposition}
The detailed proof is provided in Appendix~A.

The proposition bounds estimation error relative to the sieve projection target $\theta_{k_T}^*$. Its proof studies
$\Delta_t:=\theta_t-\theta_{k_T}^*$, where the target and the dimension remain
fixed for every $t<T$:
\[
\Delta_{t+1}
=
\Delta_t+\eta_tG_{k_T}(\theta_t;U_{t+1}).
\]
The one-step decomposition is
\begin{align*}
\mathbb{E}\!\left[\|\Delta_{t+1}\|_{d,k_T}^2\mid\mathcal F_t\right]
={}&\|\Delta_t\|_{d,k_T}^2
+\underbrace{2\eta_t\langle\Delta_t,\bar G_{k_T}(\theta_t)\rangle_{d,k_T}}_{\text{drift term}}
+\underbrace{\eta_t^2\mathbb{E}\!\left[
\|G_{k_T}(\theta_t;U_{t+1})\|_{d,k_T}^2
\middle|\mathcal F_t
\right]}_{\text{second-moment term}}.
\end{align*}
The lower eigenvalue bound in Assumption~\ref{ass:static-Phi} and the gradient bias bound following Assumption~\ref{ass:power-con} control the drift term. The gradient second-moment bound following Assumption~\ref{assump:grad} and the step-size upper bound in Eq.~\eqref{eq:fixed-step} control the second-moment term.

\begin{remark}[Effect of sieve approximation error on the SGD recursion]\label{rem:Mt_short}
	When the nonparametric component $\lambda^*(\cdot)$ does not lie exactly in the sieve space
	$\mathcal S_{k_T}$, we can write
	$\lambda^*(v_t)
	=P^{k_T}(v_t)^\top\theta_{k_T,2}^*
	+r_{k_T}^*(v_t)$, where $r_{k_T}^*(\cdot)$ is the sieve approximation error.
	Under squared loss, the stochastic gradient admits the decomposition
    \[
	G_{k_T}(\theta_t;U_{t+1})
	=G_{k_T}^{\mathrm{ideal}}(\theta_t;U_{t+1})+M_{t+1},
	\]
	where
	$G_{k_T}^{\mathrm{ideal}}(\theta_t;U_{t+1})
	:=
	\Phi^{k_T}(w_{t+1})
	\left[
	\Phi^{k_T}(w_{t+1})^\top(\theta_{k_T}^*-\theta_t)
	+\varepsilon_{t+1}
	\right]$,
	and
	$M_{t+1}
	:=
	\Phi^{k_T}(w_{t+1})r_{k_T}^*(v_{t+1})$.
	Consequently, the SGD update includes an additional residual term,
	\[\theta_{t+1}=\theta_t+\eta_t(G_{k_T}^{\mathrm{ideal}}(\theta_t;U_{t+1})+M_{t+1}).\]
	Although the sieve approximation error is orthogonal to $P^{k_T}(v_{t+1})$ by construction, it need not be orthogonal to the full regressor vector $\Phi^{k_T}(w_{t+1})$. Thus, $\mathbb{E}[M_{t+1}] =\bar G_{k_T}(\theta_{k_T}^*)$ need not be zero for a finite sieve dimension. By the definition of $\zeta_0$, the upper eigenvalue bound in Assumption~\ref{ass:static-Phi}, and Eq.~\eqref{eq:sieve_rate}, $\mathbb{E}[\|M_{t+1}\|_{d,k_T}^2]\lesssim\zeta_0(k_T)^2k_T^{-2\varphi}$. The bias bound following Assumption~\ref{ass:power-con} gives $\|\mathbb{E}[M_{t+1}]\|_{d,k_T}=o(T^{-\alpha/2})$. Under the conditions of Proposition~\ref{Prop:Risk Bound} and Theorem~\ref{thm:inference}, these terms leave the order of the risk bound and the limiting distribution unchanged.
\end{remark}
\begin{corollary}[Total Risk]\label{cor:total-risk}
Suppose that the next regressor $w_{T+1}$ is independent of $\mathcal F_T$. Under the conditions of Proposition~\ref{Prop:Risk Bound}, for $\alpha\in(1/2,1]$, with $\psi\eta_0>1$ when $\alpha=1$, we have
\[
\mathbb{E}\!\left[
\left|\Phi^{k_T}(w_{T+1})^\top\theta_T-\bigl(x_{T+1}^\top\theta_1^*+\lambda^*(v_{T+1})\bigr)\right|^2
\right]=O(k_TT^{-\alpha})+O(k_T^{-2\varphi}).
\]
If $k_T\asymp T^\nu$ and $2\nu\varphi>\alpha$, the total prediction risk is $O(T^{-(\alpha-\nu)})$.
\end{corollary}

Combining Proposition~\ref{Prop:Risk Bound} with the sieve approximation error yields
Corollary~\ref{cor:total-risk}, which bounds the total prediction risk by the sum of
a stochastic estimation term and a sieve approximation term.
For a given $T$, the estimation-error bound
increases with the sieve dimension $k_T$, while the
approximation-error bound decreases with $k_T$, reflecting the
familiar trade-off in sieve estimation. When $k_T\asymp T^\nu$,
Assumption~\ref{ass:power-con} implies $2\nu\varphi>\alpha$.
Consequently, the approximation-error bound
is asymptotically negligible relative to the estimation-error
bound, and the total prediction risk is $O(T^{-(\alpha-\nu)})$.

\section{Asymptotic Analysis for the Fixed-Within-Run Benchmark}
\label{sec:fixed-clt}

This section establishes asymptotic normality for smooth functionals of the
terminal Semi-SGD iterate from the fixed-within-run recursion \eqref{eq:sgd-fixedk}. For each $T$, the same dimension $k_T$ is used at every update. Genuine within-stream growth through $k_t$ is reserved for Section~\ref{sec:padded}.

\paragraph{Key objects.}
For a generic finite sieve dimension $k$, the sieve projection target need not be a root of the restricted population gradient. Under model \eqref{eq:model_intro},
\begin{equation*}
\bar G_k(\theta_k^*)
=
\mathbb{E}\!\left[\Phi^k(w_t)r_k^*(v_t)\right].
\end{equation*}
Recall that $A_k=-\nabla_\theta\bar G_k(\theta_k^*)$. We also define
\begin{align*}
	&\xi_k(\theta;U_t):=G_k(\theta;U_t)-\bar G_k(\theta),
	&&\text{(stochastic gradient noise)},\\
	&\Omega_k(\theta)
	:=
	\mathbb{E}\!\left[\xi_k(\theta;U_t)\xi_k(\theta;U_t)^\top\right].
	&&\text{(noise covariance map)}.
\end{align*}
For the fixed-within-run recursion, $\xi_{t+1}(\theta)=\xi_{k_T}(\theta;U_{t+1})$.

\paragraph{Squared-loss specialisation.}
Under squared loss, the negative Jacobian of the population gradient coincides with the population second-moment matrix
\[
A_k=\mathbb{E}\!\left[\Phi^k(w_t)\Phi^k(w_t)^\top\right],
\]
and the gradient noise at the sieve projection target is given by
\[
\xi_k(\theta_k^*;U_t)
=
\Phi^k(w_t)\bigl(\varepsilon_t+r_k^*(v_t)\bigr)
-
\mathbb{E}\!\left[\Phi^k(w_t)r_k^*(v_t)\right].
\]

\begin{assumption}[Covariance bound]\label{assump:Omega}
Let $\Omega_k:=\Omega_k(\theta_k^*)$.
There exists $C_\Omega<\infty$, independent of $T$, such that $\Omega_{k_T}\preceq C_\Omega I_{d+k_T}$ for all sufficiently large $T$.
\end{assumption}

\paragraph{General framework.}
Let $\Lambda$ be a closed linear subspace of $L_2(P_v)$ containing $\lambda^*$ and the sieve basis functions, equipped with the $L_2(P_v)$ norm.

For squared loss, differences in the stochastic gradient noise can be controlled directly in mean square. For every admissible dimension $k$ and deterministic vector $v\in\mathbb R^{d+k}$,
\begin{equation}\label{eq:gradient-ms}
\mathbb{E}\!\left[
\|(\Phi^k(w_t)\Phi^k(w_t)^\top-A_k)v\|_2^2
\right]
\le\mathbb{E}[\|\Phi^k(w_t)\|_2^2(\Phi^k(w_t)^\top v)^2]
\le\zeta_0(k)^2\|v\|_{d,k}^2.
\end{equation}
The first inequality follows from the variance identity. The same bound holds conditionally for a predictable vector and a fresh observation.

\paragraph{Inference on smooth functionals.}
We consider smooth scalar functionals of $(\theta_1^*,\lambda^*)$. Examples include individual coefficients, fixed linear contrasts of $\theta_1^*$, and weighted averages of $\lambda^*(\cdot)$.

Let $g:\mathbb R^d\times\Lambda\to\mathbb R$. For
$\theta=(\theta_1,\theta_2)\in\mathbb R^{d+k}$, define
\[
\lambda_k(\cdot;\theta_2):=P^k(\cdot)^\top\theta_2,
\qquad
 g_k(\theta):=g\bigl(\theta_1,\lambda_k(\cdot;\theta_2)\bigr).
\]
Since $\theta_k^*=(\theta_1^{*\top},\theta_{k,2}^{*\top})^\top$ is the
coefficient vector defined in Section~\ref{subsec:sieve},
\[
g_k(\theta_k^*)=g(\theta_1^*,\lambda_k^*).
\]
Define
\[
B_k:=\nabla_\theta g_k(\theta_k^*)
=
\begin{pmatrix}
\nabla_{\theta_1}g_k(\theta_k^*)\\[2pt]
\nabla_{\theta_2}g_k(\theta_k^*)
\end{pmatrix}
\in\mathbb R^{d+k}.
\]
Under the differentiability condition in
Assumption~\ref{ass:functional} below, the chain rule gives,
for any $u_2\in\mathbb R^k$,
\[
\nabla_{\theta_1,\lambda}g(\theta_1^*,\lambda_k^*)
\bigl[0,P^k(\cdot)^\top u_2\bigr]
=
\nabla_{\theta_2}g_k(\theta_k^*)^\top u_2.
\]
\begin{assumption}[Smooth functionals]\label{ass:functional}
The functional $g:\mathbb R^d\times\Lambda\to\mathbb R$ is Hadamard differentiable.
Its derivative is defined by
\[
\nabla_{\theta_1,\lambda}g(\theta_1,\lambda)[\delta,h]
:=\lim_{\tau\to0}
\frac{g(\theta_1+\tau\delta_\tau,\lambda+\tau h_\tau)-g(\theta_1,\lambda)}{\tau}
\]
whenever $\delta_\tau\to\delta$ in $\mathbb{R}^d$ and $h_\tau\to h$ under the $L_2(P_v)$ norm.
\begin{enumerate}
\item[(i)] As $k\to\infty$,
\[
\left\|\nabla_{\theta_1,\lambda}g(\theta_1^*,\lambda_k^*)
-\nabla_{\theta_1,\lambda}g(\theta_1^*,\lambda^*)\right\|_{\operatorname{op}}\to0,\]
where the operator norm is taken after restricting both derivatives to $\mathbb R^d\times\mathcal S_k$.
\item[(ii)] At least one of the following conditions holds:
\begin{enumerate}
\item[(a)] In a neighborhood of $(\theta_1^*,\lambda^*)$, $g$ can be expressed as a $C^1$ function of finitely many bounded linear functionals.
\item[(b)] For every fixed $M>0$,
\[
g_{k_T}(\theta)-g_{k_T}(\theta_{k_T}^*)
=B_{k_T}^\top(\theta-\theta_{k_T}^*)+o(T^{-\alpha/2})
\]
uniformly over $\|\theta-\theta_{k_T}^*\|_{d,k_T}\le M\sqrt{k_T}T^{-\alpha/2}$.
\end{enumerate}
\end{enumerate}

\end{assumption}

Part (i) and Bessel's inequality yield the tail bound for $\nabla_{\theta_2}g_k(\theta_k^*)$ in Eq.~\eqref{eq:derivative-tail}, which we use to verify the Lindeberg condition. Part (ii)(a) allows us to apply the ordinary delta method to estimates of finitely many linear functionals. Part (ii)(b) directly assumes a uniform first-order expansion, adapting the smoothness conditions of \citet[Assumption~5]{newey1997convergence} and \citet[Section~4.2.1]{chen2007large} to the prediction norm and rates used here.

Suppose $T^{\alpha/2}k_T^{-\varphi}\to0$. In the definition of the Hadamard derivative in Assumption~\ref{ass:functional}, take $\tau=T^{-\alpha/2}$, $\delta_\tau=0$ and $h_\tau=T^{\alpha/2}(\lambda_{k_T}^*-\lambda^*)$. By Eq.~\eqref{eq:sieve_rate}, $h_\tau\to0$ in $L_2(P_v)$. Since $\lambda^*+\tau h_\tau=\lambda_{k_T}^*$,
\[
T^{\alpha/2}\{g_{k_T}(\theta_{k_T}^*)-g(\theta_1^*,\lambda^*)\}
\longrightarrow \nabla_{\theta_1,\lambda}g(\theta_1^*,\lambda^*)[0,0]=0.
\]

An example, following \citet{newey1997convergence}, is the linear functional
\[
g(\theta_1,\lambda)
=a^\top\theta_1+\int_{\mathcal V}\lambda(v)\,\mu(dv),
\]
where $a\in\mathbb R^d$ is fixed and $\mu$ has a square-integrable density with respect to $P_v$. Then $\nabla_{\theta_1}g_k=a$ and $\nabla_{\theta_2}g_k=\int_{\mathcal V}P^k(v)\,d\mu(v)$.

\paragraph{Asymptotic covariance.}
For a generic dimension $k$, define
\begin{equation}\label{eq:Sigma_alpha_lt_1_full}
\Sigma_k
:=
\eta_0\int_0^\infty
\exp(-uA_k)\Omega_k\exp(-uA_k)^\top\,du,
\qquad \alpha\in(1/2,1),
\end{equation}
and
\begin{equation}\label{eq:Sigma_alpha_eq_1_full}
\Sigma_k
:=
\eta_0\int_0^\infty
\exp(u/\eta_0)\exp(-uA_k)\Omega_k\exp(-uA_k)^\top\,du,
\qquad \alpha=1.
\end{equation}
For $\alpha=1$, a sufficient condition for finiteness is $\lambda_{\min}(A_{k_T})>1/(2\eta_0)$ uniformly along the sequence.

\begin{theorem}\label{thm:inference}
Suppose Assumptions~\ref{ass:data}--\ref{ass:functional} hold and the step sizes are given by Eq.~\eqref{eq:fixed-step}. Assume that $\sup_T\|B_{k_T}\|_2<\infty$ and $\liminf_{T\to\infty}B_{k_T}^{\top}\Sigma_{k_T}B_{k_T}>0$. When $\alpha=1$, assume additionally that $\psi\eta_0>1$. Then, as $T\to\infty$,
\begin{equation}\label{eq:fixed-functional-clt}
T^{\alpha/2}(B_{k_T}^\top\Sigma_{k_T}B_{k_T})^{-1/2}\bigl[g_{k_T}(\theta_T)-g_{k_T}(\theta_{k_T}^*)\bigr]\rightsquigarrow N(0,1).
\end{equation}
Here $\Sigma_{k_T}$ is defined in Eqs.~\eqref{eq:Sigma_alpha_lt_1_full}--\eqref{eq:Sigma_alpha_eq_1_full}.
The same limit holds with the structural target $g(\theta_1^*,\lambda^*)$ in place of $g_{k_T}(\theta_{k_T}^*)$.
\end{theorem}

Assumption~\ref{ass:power-con} gives $T^{\alpha/2}k_T^{-\varphi}=o(1)$, so structural centering imposes no further restriction on $k_T$. For a fixed linear contrast $g(\theta_1,\lambda)=a^\top\theta_1$, the two centering terms coincide for every $k_T$.

Theorem~\ref{thm:inference} establishes asymptotic normality for the scalar functional evaluated at the terminal iterate. For $\alpha\in(1/2,1)$, the estimation error is $O_p(T^{-\alpha/2})$. When $\alpha=1$, the functional estimator has root-$T$ scaling, with normalizing variance $B_{k_T}^{\top}\Sigma_{k_T}B_{k_T}$ depending on $\eta_0$ through Eq.~\eqref{eq:Sigma_alpha_eq_1_full}. For comparison, in fixed-dimensional settings, averaged SGD attains root-$T$ convergence for every fixed $\alpha\in(1/2,1)$ under the conditions of \citet[Lemma~1]{fang2018online}. Averaging can also be maintained online with storage linear in the parameter dimension.

For a simulation at terminal sample size $T$, Theorem~\ref{thm:inference}
therefore corresponds to running the entire path with the same basis dimension
$k_T$ from the first update onward. A different terminal sample size may use a different $k_T$.

\section{Inference via Multiplier Bootstrap}
\label{sec:fixed-bootstrap}

Theorem~\ref{thm:inference} provides asymptotic normality for smooth functionals
of the sieve projection target. In practice, the computation of
$\Sigma_{k_T}$ can be difficult, and inaccurate estimates of $\Sigma_{k_T}$
may lead to inaccurate coverage of confidence intervals.

We propose a practical approach to inference via the multiplier bootstrap. We
extend the online bootstrap confidence-interval method for parametric settings
\citep{fang2018online} to our Semi-SGD framework. With each new observation,
both the Semi-SGD estimate and a set of randomly perturbed Semi-SGD estimates
are updated. This section considers the same fixed-within-run benchmark as
Theorem~\ref{thm:inference}: for a given terminal horizon $T$, the original
recursion and every bootstrap recursion use the common sieve dimension $k_T$
at all update times.

Formally, given the flow of data $U_t = (y_t,w_t)$, we update $\mathcal B$ randomly weighted Semi-SGD paths alongside the
original path. All paths start at the common initialization $\theta_0^b=\theta_0$ and use the step sizes in Eq.~\eqref{eq:fixed-step}. For bootstrap
replication $b=1,\ldots,\mathcal B$, define
\begin{equation}\label{eq:SGD-bootstrap}
\theta_{t+1}^{b}
=
\theta_t^{b}
+
\eta_t\omega_{t,b}G_{k_T}(\theta_t^{b};U_{t+1}),\qquad t=0,\ldots,T-1.
\end{equation}
\begin{assumption}[Bootstrap multipliers]\label{ass:multiplier}~
\begin{enumerate}
\item[(i)] The multipliers $\{\omega_{t,b}\}$ are independent across $t$ and $b$, independent of the data and initialization, and satisfy $\mathbb{E}[\omega_{t,b}]=1$ and $\operatorname{Var}[\omega_{t,b}]=1$.
\item[(ii)] For some $\delta>0$, $\sup_{t,b}\mathbb{E}[|\omega_{t,b}|^{4+\delta}]<\infty$.
\end{enumerate}
\end{assumption}

An exponential random variable with unit mean is one admissible choice. Part (ii) of Assumption~\ref{ass:multiplier} is used for the conditional bootstrap CLT.

\begin{proposition}[Bootstrap Risk Bound]\label{prop:Bootstrap bound}
Suppose Assumptions~\ref{ass:data}--\ref{assump:grad} and~\ref{ass:multiplier}(i) hold and the step sizes
are given by Eq.~\eqref{eq:fixed-step} with $\alpha\in(1/2,1]$.
When $\alpha=1$, assume additionally that $\psi\eta_0>1$.
Then, for all sufficiently large $T$, the bootstrap recursion
in Eq.~\eqref{eq:SGD-bootstrap} satisfies
\[
\mathbb{E}\!\left[
\|\theta_T^b-\theta_{k_T}^*\|_{d,k_T}^2
\right]
\leq C_2 k_T T^{-\alpha},
\]
where the expectation is taken jointly over the data and
the multipliers, and $C_2>0$ is independent of both $T$ and $b$.

\end{proposition}

The proof parallels that of Proposition~\ref{Prop:Risk Bound}.
We next establish the conditional validity of the multiplier
bootstrap.

Write $\mathbb{E}_{\omega}[\cdot]:=\mathbb{E}[\cdot\mid\mathcal F_T]$ for expectation over the multipliers conditional on the observed data and the initial iterate $\theta_0$.
For a bootstrap statistic $Z_T^b$ and a random variable $Z$, we follow \citet{kosorok2008introduction} and write $Z_T^b\bootweak Z$ if
$\sup_{h\in BL_1}\left|\mathbb{E}_{\omega}[h(Z_T^b)]-\mathbb{E}[h(Z)]\right|\xrightarrow{p}0$,
where $BL_1$ is the class of real-valued functions bounded by one and with
Lipschitz constant at most one.

\begin{theorem}\label{thm:bootstrap}
Suppose the assumptions of Theorem~\ref{thm:inference} and Assumption~\ref{ass:multiplier} hold. Then
\begin{equation}
T^{\alpha/2}(B_{k_T}^\top\Sigma_{k_T}B_{k_T})^{-1/2}\bigl[g_{k_T}(\theta_T^b)-g_{k_T}(\theta_T)\bigr]\bootweak N(0,1).
\end{equation}
Thus the conditional multiplier distribution consistently approximates the sampling distribution in Theorem~\ref{thm:inference}.
\end{theorem}

Suppose the terminal horizon $T$ is specified in advance and $\mathcal B\to\infty$ as $T\to\infty$. Under the conditions of Theorem~\ref{thm:bootstrap}, Algorithm~\ref{algo:Sieve-SGD-SMR} yields $\mathbb{P}[g(\theta_1^*,\lambda^*)\in CI_{Q,T}]\to1-\gamma$ for fixed $0<\gamma<1$. The empirical quantile argument at the end of the proof of Theorem~\ref{thm:padded-bootstrap} applies here as well.

We examine the finite-sample estimation and inference performance of Algorithm~\ref{algo:Sieve-SGD-SMR} through simulation experiments in Section~\ref{sec:simulations}.

\FloatBarrier

\input{algorithm1}
\FloatBarrier

\section{Online Learning with a Padded Increasing-Dimensional Sieve}
\label{sec:padded}

The preceding analysis holds the sieve dimension at $k_T$ throughout each run. We now allow $k_t$ to increase within the data stream.

Recall that the parameter vector at iteration $t$ is
$\theta_t=(\theta_{1,t}^\top,\theta_{2,t}^\top)^\top\in\mathbb R^{d+k_t}$,
where $\{k_t\}_{t\ge1}$ is a non-decreasing integer sequence.
For a terminal horizon $T$, $k_T$ is the final value of this time-varying dimension sequence.

The theoretical results in this section use one predetermined dimension sequence $\{k_t\}_{t\ge1}$ as the horizon increases and the padded step-size rule specified before Eq.~\eqref{eq:sgd_incdim_setup}. Initialize $\theta_0\in\mathbb R^{d+k_1}$ and set $\widetilde\theta_0=\theta_0$ for the first update. For $t\ge1$, when $k_{t+1}>k_t$, the current iterate is embedded into $\mathbb{R}^{d+k_{t+1}}$ through the zero-padding operation defined before Eq.~\eqref{eq:sgd_incdim_setup}, and the update is evaluated using $G_{k_{t+1}}$. In Algorithm~\ref{algo:Sieve-SGD-padded}, we partition each multiplier iterate $\theta_t^b=((\theta_{1,t}^b)^\top,(\theta_{2,t}^b)^\top)^\top$ in the same way as $\theta_t$.

\FloatBarrier
\input{algorithm2}
\FloatBarrier
Proposition~\ref{prop:padded-bootstrap-risk} bounds the risk of the multiplier iterates in Algorithm~\ref{algo:Sieve-SGD-padded}, and Theorem~\ref{thm:padded-bootstrap} establishes the validity of its multiplier intervals.

Throughout this section, the prediction inner product and prediction norm
defined in Eq. \eqref{eq:d_inner_norm} are evaluated at the current sieve
dimension. Thus, at iteration $t$ we use
$A_{k_t}, \langle\cdot,\cdot\rangle_{d,k_t}$, and $\|\cdot\|_{d,k_t}$,
whereas the update producing $\theta_{t+1}$ is evaluated in the $(d+k_{t+1})$-dimensional space.

For a generic sieve dimension $k$, recall that $\theta_k^*=(\theta_1^{*\top},\theta_{k,2}^{*\top})^\top\in\mathbb R^{d+k}$ denotes the sieve projection target associated with the first $k$ basis functions. Accordingly, the time-varying target for the padded recursion is $\theta_{k_t}^*$.

We retain Assumption~\ref{ass:data} and the smooth-functional framework of Section~\ref{sec:fixed-clt}. Under squared loss, Eq.~\eqref{eq:gradient-ms} bounds differences in the gradient noise in mean square at each sieve dimension.

\begin{assumption}[Uniform Stability and Gradient Control]\label{ass:uniform}
There exist positive constants $\psi,C_L,C_G,C_4,C_P,C_r,C_\Omega$, independent of $k$ and $T$, such that for every terminal horizon $T$ and every admissible $k\leq k_T$:
\begin{enumerate}
\item[(i)] $\psi I_{d+k}\preceq A_k\preceq C_L I_{d+k}$.
\item[(ii)] At the sieve projection target $\theta_k^*$, the stochastic gradient and its noise satisfy
\[
\mathbb{E}\!\left[\|G_k(\theta_k^*;U_t)\|_{d,k}^2\right]\leq C_G k,\qquad
\mathbb{E}\!\left[\|\xi_k(\theta_k^*;U_t)\|_2^4\right]\le C_4 k^2.
\]
Along the predetermined dimension path, assume $\eta_t\zeta_0(k_{t+1})^2\to0$ and $\mathbb{E}[\|\theta_0-\theta_{k_1}^*\|_2^2]<\infty$.

\item[(iii)] (Approximate Convexity). For every $\theta\in\mathbb{R}^{d+k}$,
\[
\langle\theta-\theta_k^*,\bar G_k(\theta)-\bar G_k(\theta_k^*)\rangle_{d,k}\leq-\psi C_P\|\theta-\theta_k^*\|_{d,k}^2+C_r k^{-2\varphi}.
\]
\item[(iv)] (Approximate Stationarity). $\|\bar G_k(\theta_k^*)\|_{d,k}\leq C_G k^{-\varphi}$.
\item[(v)] The covariance matrix of the gradient noise at $\theta_k^*$ satisfies $\Omega_k\preceq C_\Omega I_{d+k}$.
\end{enumerate}
\end{assumption}

Under squared loss, parts (iii) and (iv) follow from part (i) and Eq.~\eqref{eq:sieve_rate}, since $\nabla_\theta\bar G_k(\theta)=-A_k$ and $\|\bar G_k(\theta_k^*)\|_{d,k}\le C_L\|r_k^*\|_{L_2(P_v)}$. Part (v) controls the variance of the gradient noise in each unit direction.

For the total prediction risk below, we evaluate $\theta_t$ at the next regressor $w_{t+1}$, which is independent of $\mathcal F_t$.

\begin{proposition}[Risk Bound with Increasing Dimension]
	\label{prop:incdim-risk}
	Suppose Assumptions~\ref{ass:data} and \ref{ass:uniform} hold.
	Assume $k_t^{-\varphi}=O(t^{-\alpha/2})$. When $\alpha=1$, assume $\psi\eta_0>1/2$.
	Then the padded Semi-SGD iterates defined by Eq.
	\eqref{eq:sgd_incdim_setup} satisfy

\[
	\mathbb{E}\!\left[\|\theta_t-\theta_{k_t}^*\|_{d,k_t}^2\right]
	\leq
	C_\dagger k_t t^{-\alpha}
	\]

	for all sufficiently large $t$, where $C_\dagger>0$ is independent of $t$.
	Consequently, the total prediction risk satisfies

\[
	\mathbb{E}\!\left[
	\left|
	\Phi^{k_t}(w_{t+1})^\top\theta_t
	-
	\bigl(x_{t+1}^\top\theta_1^*+\lambda^*(v_{t+1})\bigr)
	\right|^2
	\right]
	\leq
	2C_\dagger k_t t^{-\alpha}
	+
	2C_{\mathrm{approx}}k_t^{-2\varphi}
	\]

	for some constant $C_{\mathrm{approx}}>0$.
\end{proposition}

This padded online scheme differs from classical sieve
estimation. First, whereas the full terminal dictionary $\Phi^{k_T}$ is
available from the first update onward in the fixed-within-run benchmark, the
padded recursion evolves through the sequence of expanding spaces
$\mathbb R^{d+k_1},\mathbb R^{d+k_2},\ldots,\mathbb R^{d+k_T}$. Second, the sieve approximation error entering the stochastic gradient changes as the sieve expands. Third, each increase in the sieve dimension can induce changes in both the sieve projection target and the population gradient. As a result, convergence
analysis requires simultaneous control of stochastic gradient noise,
approximation error, and dimension growth.

To address these challenges, we analyze the recursion relative to the
time-varying sieve target $\theta_{k_t}^*$.
We use the Euclidean norm to separate the errors in the existing and newly added coordinates, and then apply Assumption~\ref{ass:uniform}(i) to obtain the bound in the prediction norm. Under the conditions of Proposition~\ref{prop:incdim-risk}, $\mathbb{E}[\|\theta_t-\theta_{k_t}^*\|_{d,k_t}^2]=O(k_tt^{-\alpha})$. At $t=T$, this bound has the same order as the corresponding bound in Proposition~\ref{Prop:Risk Bound} at the same terminal dimension $k_T$.

\paragraph{Asymptotic normality.}
We next consider smooth functionals of the padded Semi-SGD iterate. We use $g_k$ and $B_k$ from Section~\ref{sec:fixed-clt} at $k=k_t$.

\begin{theorem}[CLT with Increasing Dimension]\label{thm:incdim-clt}
Suppose the conditions of Proposition~\ref{prop:incdim-risk} hold, and Assumption~\ref{ass:functional} holds along $\{k_t\}$. Assume $k_t\asymp t^\nu$ with $0<\nu<\alpha/2$ and $k_t^{-\varphi}=o(t^{-\alpha/2})$. Suppose also that $\sup_{t\ge1}\|B_{k_t}\|_2<\infty$ and $\liminf_{t\to\infty}B_{k_t}^{\top}\Sigma_{k_t}B_{k_t}>0$. Then
\[
t^{\alpha/2}(B_{k_t}^\top\Sigma_{k_t}B_{k_t})^{-1/2}[g_{k_t}(\theta_t)-g_{k_t}(\theta_{k_t}^*)]\rightsquigarrow N(0,1),
\]
where $\Sigma_{k_t}$ is defined in Eqs.~\eqref{eq:Sigma_alpha_lt_1_full}--\eqref{eq:Sigma_alpha_eq_1_full} at $k=k_t$. The same limit holds with the structural target $g(\theta^*_1,\lambda^*)$ in place of $g_{k_t}(\theta_{k_t}^*)$.
\end{theorem}

For the Fourier dictionary in Remark~\ref{rem:krate}, the growth restrictions on $k_t$ in Theorem~\ref{thm:incdim-clt}, including $\eta_t\zeta_0(k_{t+1})^2\to0$, hold whenever $\alpha/(2\varphi)<\nu<\alpha/2$. For this dictionary, the range coincides with that of the non-padded benchmark in Remark~\ref{rem:krate}. More generally, if $\zeta_0(k)\lesssim k^b$ for some $b\ge1/2$, the sufficient upper bound is $\nu<\min\{\alpha/2,\alpha/(2b)\}$, and the interval is nonempty when $\varphi>\max\{1,b\}$. For $b>1/2$, the upper bound on $\nu$ for the padded scheme exceeds the benchmark bound $\alpha/(4b)$ under the respective moment and stability conditions. As in Theorem~\ref{thm:inference}, structural centering requires no further restriction.

\paragraph{Padded multiplier bootstrap.}
We develop an online multiplier bootstrap for inference on smooth functionals of the padded Semi-SGD iterate. As described in Algorithm~\ref{algo:Sieve-SGD-padded}, the multiplier recursions follow the same dimension path and use the same step sizes as the original recursion.

\begin{proposition}[Padded Bootstrap Risk Bound]\label{prop:padded-bootstrap-risk}
Under the conditions of Proposition~\ref{prop:incdim-risk} and Assumption~\ref{ass:multiplier}(i), the multiplier iterates in Algorithm~\ref{algo:Sieve-SGD-padded} satisfy
\[
\mathbb{E}[\|\theta_t^b-\theta_{k_t}^*\|_{d,k_t}^2]=O(k_t t^{-\alpha}),
\]
where the expectation is over the data and multipliers, and the bound is uniform in $b$.
\end{proposition}

\begin{theorem}[Padded Bootstrap Validity]\label{thm:padded-bootstrap}
Suppose the conditions of Theorem~\ref{thm:incdim-clt} and Assumption~\ref{ass:multiplier} hold. Then
\[
T^{\alpha/2}(B_{k_T}^\top\Sigma_{k_T}B_{k_T})^{-1/2}
[g_{k_T}(\theta_T^b)-g_{k_T}(\theta_T)]\bootweak N(0,1).
\]
Let $\widehat g_T:=g_{k_T}(\theta_T)$ and let $q_{p,T}^{\omega}$ be the empirical $p$-quantile of $\{g_{k_T}(\theta_T^b)-\widehat g_T\}_{b=1}^{\mathcal B}$. For fixed $0<\gamma<1$,  $CI_{Q,T}:=[\widehat g_T-q_{1-\gamma/2,T}^{\omega},\,\widehat g_T-q_{\gamma/2,T}^{\omega}]$ satisfies $\mathbb{P}[g_{k_T}(\theta_{k_T}^*)\in CI_{Q,T}]\to1-\gamma$ as $T\to\infty$ with $\mathcal B\to\infty$. The same interval also satisfies $\mathbb{P}[g(\theta_1^*,\lambda^*)\in CI_{Q,T}]\to1-\gamma$.
\end{theorem}

\input{Simulations}

\section{Conclusions}
This paper develops semiparametric stochastic gradient descent for settings in
which observations arrive sequentially and the nuisance component is
approximated by a sieve. The proposed Semi-SGD framework accommodates both a
fixed sieve dimension within each run and a dimension that expands during the
data stream through zero-padding. Under the stated moment conditions, we establish prediction-risk bounds and smooth-functional central limit theorems for both procedures. At a common terminal sieve dimension $k_T$, both prediction risk bounds are of order $k_TT^{-\alpha}$ under the respective stability and growth conditions. We also establish the conditional validity of the online multiplier bootstrap for both procedures and examine their finite-sample performance numerically. In the simulation design, the fixed and padded estimators have similar prediction risk at the larger horizons, and their multiplier intervals achieve coverage close to the nominal level.

The analysis highlights a central trade-off in online semiparametric
estimation. A richer sieve reduces approximation error, but increases the
complexity of the stochastic recursion; when the sieve grows within the
stream, dimension changes also create additional target and gradient terms.
Our prediction-space analysis provides conditions under which contraction
controls these effects while retaining one-pass computation. The results
therefore give a statistical foundation for updating interpretable
low-dimensional parameters alongside flexible nuisance components, without
reprocessing the entire sample after each new observation.

Several extensions merit further study. The present analysis focuses on
least-squares-type updates under independent sampling and a predetermined
sieve-growth schedule. Quantile objectives and control-function procedures
would broaden the range of economic parameters and endogeneity problems
addressed, but would require corresponding regularity and stability arguments
for nonsmooth or more general estimating equations. Extending the framework
to panel data and other dependent streams is another important direction.
Online linear regression has been used to study synthetic control
\citep{chen2023synthetic}; combining such panel structures with an expanding
semiparametric nuisance sieve would require accounting for dependence and
cross-sectional structure in both risk bounds and inference. These directions
would bring the method closer to the varied data environments in which
economic decisions are updated continuously.

\newpage
\bibliographystyle{ecta}
\bibliography{ref}

\newpage

\pagenumbering{arabic}
\renewcommand*{\thepage}{A\arabic{page}}

\begin{APPENDICES}
\section*{A. Proofs}

Unless otherwise specified, $C$ and $K$ denote positive constants that may vary from line to line but are independent of the time indices, the sieve dimension, the horizon $T$ and the replication index $b$.

\subsection*{Proof of Proposition \ref{Prop:Risk Bound}.}

We work in the fixed-within-run benchmark, where $k_t \equiv k_T$ within a run.
Define $\Delta_t:=\theta_t-\theta^*_{k_T}$.
Set $t_0:=0$ and use the step sizes in Eq.~\eqref{eq:fixed-step}. Choose $0<a<a'<2\psi$; when $\alpha=1$, choose $a$ so that
$\max\{2,2\psi\eta_0-1\}<a\eta_0<2\psi\eta_0$.
Such a choice is possible under $\psi\eta_0>1$. Take $\bar\eta$ sufficiently small that $C\bar\eta\le1/2$ and $4C\bar\eta\le a'-a$, where $C$ is the upper eigenvalue bound. These choices also cover the multiplier recursion below. Since $\zeta_0(k_T)^2\ge k_T\ge1$, they ensure $0<1-a\eta_t<1$ for all update times.

Using the SGD update \eqref{eq:sgd-fixedk}, we obtain that, for all $t_0 \leq t < T$,
\begin{equation*}
	\Delta_{t+1} = \Delta_t + \eta_t G_{k_T}(\theta_t;U_{t+1}).
\end{equation*}
Therefore,
\begin{align}
	\|\Delta_{t+1}\|_{d,k_T}^2
	&=
	\|\Delta_t+\eta_t G_{k_T}(\theta_t;U_{t+1})\|_{d,k_T}^2 \notag\\
	&=
	\|\Delta_t\|_{d,k_T}^2
	+2\eta_t\langle \Delta_t,\,G_{k_T}(\theta_t;U_{t+1})\rangle_{d,k_T}
	+\eta_t^2\|G_{k_T}(\theta_t;U_{t+1})\|_{d,k_T}^2.
\end{align}

Taking conditional expectations, with $\mathbb{E}_t[\cdot]:=\mathbb{E}[\cdot\mid\mathcal{F}_t]$, and using Assumption~\ref{assump:grad}(i) at $\theta_t$ to obtain $\mathbb{E}_t[G_{k_T}(\theta_t;U_{t+1})]=\bar G_{k_T}(\theta_t)$, we obtain
\begin{equation}\label{eq:expectation_step}
	\mathbb E_t \left[\|\Delta_{t+1}\|_{d,k_T}^2 \right]
	=
	\|\Delta_t\|_{d,k_T}^2
	+\underbrace{2\eta_t\langle \Delta_t,\,\bar G_{k_T}(\theta_t)\rangle_{d,k_T}}_{\Psi_1}
	+\underbrace{\eta_t^2\,\mathbb E_t\|G_{k_T}(\theta_t;U_{t+1})\|_{d,k_T}^2}_{\Psi_2}.
\end{equation}
We next bound $\Psi_1$ and $\Psi_2$.

For $\Psi_1$, we decompose the inner product at the sieve projection target $\theta^*_{k_T}$:
\begin{equation}\label{eq:psi1}
	\langle \Delta_t,\bar G_{k_T}(\theta_t)\rangle_{d,k_T}
	=
	\underbrace{\langle \Delta_t,\bar G_{k_T}(\theta_t)-\bar G_{k_T}(\theta^*_{k_T})\rangle_{d,k_T}}_{\Psi_{1,1}}
	+
	\underbrace{\langle \Delta_t,\bar G_{k_T}(\theta^*_{k_T})\rangle_{d,k_T}}_{\Psi_{1,2}}.
\end{equation}

Under squared loss, $\bar G_{k_T}(\theta_t)-\bar G_{k_T}(\theta^*_{k_T})=-A_{k_T}\Delta_t$. Hence
\begin{equation}
	\Psi_{1,1}
	=
	-\Delta_t^\top A_{k_T}^2\Delta_t
	\le
	-\psi\,\|\Delta_t\|_{d,k_T}^2,
\end{equation}
where the inequality follows from $A_{k_T} \succeq \psi I$ (Assumption~\ref{ass:static-Phi}).

For $\Psi_{1,2}$, Cauchy--Schwarz and Young's inequality in the prediction inner product imply
\begin{equation}\label{eq:psi12}
2\eta_t\Psi_{1,2}
\le(2\psi-a')\eta_t\|\Delta_t\|_{d,k_T}^2
+\frac{\eta_t}{2\psi-a'}\|\bar G_{k_T}(\theta_{k_T}^*)\|_{d,k_T}^2.
\end{equation}
Combining Eqs.~\eqref{eq:psi1}--\eqref{eq:psi12} yields
$\Psi_1\le-a'\eta_t\|\Delta_t\|_{d,k_T}^2+
C_b\eta_t\|\bar G_{k_T}(\theta_{k_T}^*)\|_{d,k_T}^2$,
where $C_b:=1/(2\psi-a')$.

For $\Psi_2$, the exact squared-loss identity, the dictionary envelope, and Assumptions~\ref{ass:static-Phi} and \ref{assump:grad}(ii) give
\begin{align}
\mathbb{E}_t[\|G_{k_T}(\theta_t;U_{t+1})\|_{d,k_T}^2]
&=\mathbb{E}_t\!\left[\left\|G_{k_T}(\theta_{k_T}^*;U_{t+1})
-\Phi^{k_T}(w_{t+1})\Phi^{k_T}(w_{t+1})^\top\Delta_t\right\|_{d,k_T}^2\right]\notag\\
&\le 2\mathbb{E}_t[\|G_{k_T}(\theta_{k_T}^*;U_{t+1})\|_{d,k_T}^2]\notag\\
&\quad+2\mathbb{E}_t[\|\Phi^{k_T}(w_{t+1})\Phi^{k_T}(w_{t+1})^\top\Delta_t\|_{d,k_T}^2]\notag\\
&\le 2C_G k_T+2C\zeta_0(k_T)^2\|\Delta_t\|_{d,k_T}^2,\label{eq:psi2}
\end{align}
because
$\mathbb{E}[\|\Phi^{k_T}\Phi^{k_T\top}v\|_{d,k_T}^2]
\le C\zeta_0(k_T)^2v^\top A_{k_T}v$.
By Assumptions~\ref{ass:data}(i) and~\ref{assump:grad}(iii), $U_{t+1}$ is independent of $\mathcal F_t$, so the bound applies conditionally with $v=\Delta_t$. Finite second moments at all finite update times follow by induction from Assumption~\ref{assump:grad}(iii) and Eq.~\eqref{eq:psi2}.

Let $u_t:=\mathbb{E}[\|\Delta_t\|_{d,k_T}^2]$. Substituting the bounds for $\Psi_1$ and $\Psi_2$ into Eq.~\eqref{eq:expectation_step}, taking expectations, and using $2C\eta_t\zeta_0(k_T)^2\le a'-a$, we obtain
\begin{equation}\label{eq:iterate_aligned}
u_{t+1}\le(1-a\eta_t)u_t+2C_G k_T\eta_t^2+
C_b\eta_t\|\bar G_{k_T}(\theta_{k_T}^*)\|_{d,k_T}^2,\qquad 0\le t<T.
\end{equation}
Define $q_{s,t}:=\prod_{\ell=s}^{t-1}(1-a\eta_\ell)$, with $q_{t,t}:=1$. Then
\begin{equation}\label{eq:qst}
q_{s,t}\le\exp\!\left(-a\sum_{\ell=s}^{t-1}\eta_\ell\right),
\qquad 0\le s\le t\le T.
\end{equation}
Iterating Eq.~\eqref{eq:iterate_aligned}, while retaining the initialization, yields
\begin{align}
u_t
&\le q_{0,t}u_0+2C_G k_T\sum_{s=0}^{t-1}q_{s+1,t}\eta_s^2
+C_b\|\bar G_{k_T}(\theta_{k_T}^*)\|_{d,k_T}^2
\sum_{s=0}^{t-1}q_{s+1,t}\eta_s.\label{eq:fixed-risk-unfolded}
\end{align}
The last sum equals $(1-q_{0,t})/a\le1/a$. Also,
$\sum_s q_{s+1,t}\eta_s^2\le\bar\eta/\{a\zeta_0(k_T)^2\}$.
Since $k_T\le\zeta_0(k_T)^2$, the variance contribution in Eq.~\eqref{eq:fixed-risk-unfolded} is uniformly bounded. Together with the initialization bound in Assumption~\ref{assump:grad}(iii) and the bias bound following Assumption~\ref{ass:power-con}, this gives $u_t\le K$ uniformly in $T$ and $0\le t\le T$.

Let $\tau_T:=\lceil(\eta_0\zeta_0(k_T)^2/\bar\eta)^{1/\alpha}\rceil$. For $t\ge\tau_T$, $\eta_t=\eta_0t^{-\alpha}$. The dictionary growth condition in Assumption~\ref{assump:P} is $\zeta_0(k_T)^2=o(T^{\alpha/2})$, and hence $\tau_T=o(\sqrt T)$.

\medskip
\noindent\textbf{Case 1: $\alpha\in(1/2,1)$.}
For $\tau_T\le s\le t$, Eq.~\eqref{eq:qst} gives
\[
q_{s,t}\le
\exp\!\left[-\frac{a\eta_0}{1-\alpha}
(t^{1-\alpha}-s^{1-\alpha})\right].
\]
For $t\ge2\tau_T$, split the variance sum in Eq.~\eqref{eq:fixed-risk-unfolded} at $\lfloor t/2\rfloor$. Its early part is exponentially discounted; for its late part, $\eta_s\lesssim t^{-\alpha}$ and $\sum_s q_{s+1,t}\eta_s\le1/a$. Thus, for some constant $c_0>0$,
\begin{equation}\label{eq:fixed-risk-intermediate-lt1}
u_t\le K\left\{
e^{-c_0(t^{1-\alpha}-\tau_T^{1-\alpha})}
+k_Tt^{-\alpha}+\|\bar G_{k_T}(\theta_{k_T}^*)\|_{d,k_T}^2
\right\},\qquad 2\tau_T\le t\le T.
\end{equation}
Since $\tau_T=o(\sqrt T)$ and $\|\bar G_{k_T}(\theta_{k_T}^*)\|_{d,k_T}^2=o(T^{-\alpha})$ by the bound following Assumption~\ref{ass:power-con}, this gives $u_T=O(k_TT^{-\alpha})$.

\medskip
\noindent\textbf{Case 2: $\alpha=1$.}
Put $r:=a\eta_0>\max\{2,2\psi\eta_0-1\}$. For $t\ge s\ge\tau_T$,
$q_{s,t}\le(s/t)^r$. The early variance contribution is bounded by
\[
q_{\tau_T,t}\sum_{s=0}^{\tau_T-1}q_{s+1,\tau_T}\eta_s^2
\le K\zeta_0(k_T)^{-2}(\tau_T/t)^r
\le Kt^{-1},
\]
where $\tau_T\asymp\zeta_0(k_T)^2$ and $r>1$. The late contribution satisfies
\[
\sum_{s=\tau_T}^{t-1}q_{s+1,t}\eta_s^2
\le Kt^{-r}\sum_{s=\tau_T}^{t-1}s^{r-2}
\le Kt^{-1}.
\]
Keeping the initialization term in Eq.~\eqref{eq:fixed-risk-unfolded} therefore gives
\begin{equation}\label{eq:fixed-risk-intermediate-eq1}
u_t\le K\left\{(\tau_T/t)^r+k_Tt^{-1}
+\|\bar G_{k_T}(\theta_{k_T}^*)\|_{d,k_T}^2\right\},
\qquad \tau_T\le t\le T.
\end{equation}
Since $r>2$, $\tau_T=o(\sqrt T)$ and the bias bound following Assumption~\ref{ass:power-con} holds, we have
$T(\tau_T/T)^r\to0$ and
$T\|\bar G_{k_T}(\theta_{k_T}^*)\|_{d,k_T}^2\to0$.
Thus $u_T=O(k_TT^{-1})$. This completes the proof. \qed

\medskip

\subsection*{Proof of Corollary~\ref{cor:total-risk}}

Let $\Delta_T:=\theta_T-\theta_{k_T}^*$. By the definition of the sieve approximation error,
\[
\Phi^{k_T}(w_{T+1})^\top\theta_T
-\bigl(x_{T+1}^\top\theta_1^*+\lambda^*(v_{T+1})\bigr)
=
\Phi^{k_T}(w_{T+1})^\top\Delta_T-r_{k_T}^*(v_{T+1}).
\]
Conditional on $\theta_T$, independence of $w_{T+1}$, the inequality $(a-b)^2\leq 2a^2+2b^2$, and the definition of the prediction norm yield
\begin{align*}
	\mathbb{E}\!\left[
	\left|\Phi^{k_T}(w_{T+1})^\top\Delta_T-r_{k_T}^*(v_{T+1})\right|^2
	\mid\theta_T
	\right]
	&\leq
	2\Delta_T^\top A_{k_T}\Delta_T
	+2\|r_{k_T}^*\|_{L_2(P_v)}^2\\
	&=
	2\|\Delta_T\|_{d,k_T}^2
	+2\|r_{k_T}^*\|_{L_2(P_v)}^2.
\end{align*}
Taking total expectations gives
\[
\mathbb{E}\!\left[
\left|\Phi^{k_T}(w_{T+1})^\top\theta_T
-\bigl(x_{T+1}^\top\theta_1^*+\lambda^*(v_{T+1})\bigr)\right|^2
\right]
\leq
2\mathbb{E}[\|\Delta_T\|_{d,k_T}^2]
+2\|r_{k_T}^*\|_{L_2(P_v)}^2.
\]
Applying Proposition~\ref{Prop:Risk Bound} and the approximation bound from Eq.~\eqref{eq:sieve_rate}
$\|r_{k_T}^*\|_{L_2(P_v)}^2=O(k_T^{-2\varphi})$
establishes the stated bound. Finally, if $k_T\asymp T^\nu$ and $2\nu\varphi>\alpha$, then
\[
k_T^{-2\varphi}
=O(T^{-2\nu\varphi})
=o(T^{-\alpha}),
\]
while $k_TT^{-\alpha}\asymp T^{-(\alpha-\nu)}$, which proves the final claim. \qed

\subsection*{Proof of Theorem \ref{thm:inference}}
We first record a discounted-sum bound used in the proof.

\begin{lemma}\label{lemma:sum-approx}
	Let $\{\widetilde{Q}_{m,t}:t\geq m\}$ be a sequence of real numbers indexed by $(m,t)$.\\
	(a) If $0<\widetilde{Q}_{m,t}\leq \exp\left(-C (t^{1-\widetilde{\alpha}}-m^{1-\widetilde{\alpha}}) \right) $,
	for some constant $C>0$ and $\widetilde{\alpha}\in(0,1)$, then for any $a\in [0,4]$, and all sufficiently large $t$:
	\[
	\sum_{m=1}^{t} \widetilde{Q}_{m,t} m^{-a}\leq \frac{2}{C(1-\tilde{\alpha})} t^{\widetilde{\alpha}-a}.
	\]

	(b) If $0<\widetilde{Q}_{m,t}\leq (m/t)^{C}$ with $C\geq 2$, then for any $a\in (0,2)$ and $t$ large enough:
	\[
	\sum_{m=1}^{t} \widetilde{Q}_{m,t} m^{-a}\leq \frac{2}{C-a+1}t^{1-a}.
	\]
\end{lemma}

\paragraph{Proof of Lemma \ref{lemma:sum-approx}.}
\textbf{Part (a):} Using the upper bound on $\widetilde{Q}_{m,t}$, we factor out the horizon term:
\[
\sum_{m=1}^{t} \widetilde{Q}_{m,t} m^{-a} \le e^{-C t^{1-\widetilde{\alpha}}} \sum_{m=1}^{t} e^{C m^{1-\widetilde{\alpha}}} m^{-a}.
\]
Consider the continuous function $f(x) = e^{C x^{1-\widetilde{\alpha}}} x^{-a}$. Its derivative is given by $f'(x) = e^{C x^{1-\widetilde{\alpha}}} x^{-a-1} [C(1-\widetilde{\alpha})x^{1-\widetilde{\alpha}} - a]$. Thus, $f(x)$ is strictly increasing for all $x > x_0 \equiv \left(\frac{a}{C(1-\widetilde{\alpha})}\right)^{\frac{1}{1-\widetilde{\alpha}}}$. The finite initial sum satisfies $\sum_{m=1}^{\lfloor x_0 \rfloor} f(m)\le C_0$, with $C_0e^{-Ct^{1-\widetilde{\alpha}}}\to0$. Monotonicity for $x>x_0$ gives the integral upper bound:
\[
\sum_{m=\lfloor x_0 \rfloor + 1}^{t} e^{C m^{1-\widetilde{\alpha}}} m^{-a} \le \int_{\lfloor x_0 \rfloor +1}^{t+1} e^{C x^{1-\widetilde{\alpha}}} x^{-a}\,dx \le \int_{1}^{t+1} e^{C x^{1-\widetilde{\alpha}}} x^{-a}\,dx.
\]
Substituting $u=x^{1-\widetilde{\alpha}}$ gives
\[
I := \int_{1}^{t+1} e^{C x^{1-\widetilde{\alpha}}} x^{-a} dx = \frac{1}{1-\widetilde{\alpha}} \int_{1}^{(t+1)^{1-\widetilde{\alpha}}} e^{C u} u^{\beta} du,
\]
where $\beta = \frac{\widetilde{\alpha}-a}{1-\widetilde{\alpha}}$. Integration by parts gives
\[
\int_{1}^U e^{Cu} u^\beta du = \frac{1}{C} e^{CU} U^\beta - \frac{1}{C} e^C - \frac{\beta}{C} \int_{1}^U e^{Cu} u^{\beta-1} du.
\]
Since $\int_{1}^U e^{Cu} u^{\beta-1} du = O(e^{CU} U^{\beta-1}) = o(e^{CU} U^\beta)$ as $U \to \infty$, it follows that $\int_{1}^U e^{Cu} u^\beta du = \frac{1}{C} e^{CU} U^\beta \bigl(1 + O(U^{-1})\bigr)$. Hence, for any $\epsilon > 0$, choosing $U = (t+1)^{1-\widetilde{\alpha}}$ large enough ensures:
\[
I \le \frac{1+\epsilon}{C(1-\widetilde{\alpha})} e^{C(t+1)^{1-\widetilde{\alpha}}} (t+1)^{\widetilde{\alpha}-a}.
\]
Multiplying back the pre-factor $e^{-C t^{1-\widetilde{\alpha}}}$, we obtain:
\[
\sum_{m=1}^{t} \widetilde{Q}_{m,t} m^{-a} \le \frac{1+\epsilon}{C(1-\widetilde{\alpha})} \exp\left(C\left[(t+1)^{1-\widetilde{\alpha}} - t^{1-\widetilde{\alpha}}\right]\right) (t+1)^{\widetilde{\alpha}-a} + C_0 e^{-C t^{1-\widetilde{\alpha}}}.
\]
By the Mean Value Theorem, $(t+1)^{1-\widetilde{\alpha}} - t^{1-\widetilde{\alpha}} \to 0$ as $t \to \infty$. Taking $\epsilon$ sufficiently small and $t$ sufficiently large therefore gives:
\[
\sum_{m=1}^{t} \widetilde{Q}_{m,t} m^{-a} \leq \frac{2}{C(1-\widetilde{\alpha})} t^{\widetilde{\alpha}-a}.
\]
\textbf{Part (b):} Since $C\geq 2$ and $a<2$, we have $C-a>0$. The bound $\widetilde{Q}_{m,t}\le(m/t)^C$ and integral comparison give
\begin{align*}
\sum_{m=1}^{t} \widetilde{Q}_{m,t} m^{-a}
&\le t^{-C} \sum_{m=1}^{t} m^{C-a}
\le t^{-C}\int_{1}^{t+1}x^{C-a}\,dx\\*
&\le \frac{1}{C-a+1} t^{-C} (t+1)^{C-a+1}
= \frac{1}{C-a+1} t^{1-a} \left(1 + \frac{1}{t}\right)^{C-a+1}.
\end{align*}
Since $(1+1/t)^{C-a+1}\to1$, for all sufficiently large $t$ we have
\[
\sum_{m=1}^{t} \widetilde{Q}_{m,t} m^{-a} \le \frac{2}{C-a+1} t^{1-a}.
\]
\hfill\qed

\paragraph{\textbf{Proof of Theorem \ref{thm:inference}.}}
Throughout the proof, $T$ indexes the run, and $k_T$ remains fixed at every update $t<T$.
\paragraph{Step 1: Discount-factor representation.}
Let $\Delta_t := \theta_t - \theta_{k_T}^*$.
Decompose the stochastic gradient as
\begin{align*}
	G_{k_T}(\theta_t;U_{t+1})
	=\bar G_{k_T}(\theta_t) + \xi_{t+1}(\theta_t),\qquad \xi_{t+1}(\theta):=\xi_{k_T}(\theta;U_{t+1}).
\end{align*}

The SGD recursion \eqref{eq:sgd-fixedk} implies
\begin{align}
	\Delta_{t+1}
	&=
	\Delta_t + \eta_t \bar G_{k_T}(\theta_t)
	+ \eta_t \xi_{t+1}(\theta_t) \notag \\
	&=
	(I-\eta_t A_{k_T})\Delta_t
	+\eta_t\,b_T
	+ \eta_t \xi_{t+1}(\theta_t),
\end{align}
where
$A_{k_T}:=-\nabla_\theta\bar G_{k_T}(\theta_{k_T}^*)$ and $b_T:=\bar G_{k_T}(\theta_{k_T}^*)$. The second equality follows from $\bar G_{k_T}(\theta_t)-\bar G_{k_T}(\theta_{k_T}^*)=-A_{k_T}\Delta_t$ under squared loss in Eq.~\eqref{eq:grad-sq-loss}.

Define the (matrix) discount factor as
\[
Q_{s,t}:=\prod_{\ell=s}^{t-1}(I-\eta_\ell A_{k_T}),
\qquad Q_{t,t}:=I,\qquad 0\leq s\leq t\leq T.
\]
By Assumption~\ref{ass:static-Phi}, all eigenvalues of $A_{k_T}$ lie in $[\psi,C]$, uniformly in $T$.
Use $t_0=0$ and $\tau_T$ from the proof of Proposition~\ref{Prop:Risk Bound}. The step-size upper bound gives $C\eta_s\le1/2$ at every update, so
\[
\|Q_{s,t}\|_{\operatorname{op}}
\le\prod_{\ell=s}^{t-1}(1-\psi\eta_\ell)
\le\exp\!\left(-\psi\sum_{\ell=s}^{t-1}\eta_\ell\right).
\]
For $\tau_T\le s\le t$, the last expression is bounded by
$\exp[-\psi\eta_0(t^{1-\alpha}-s^{1-\alpha})/(1-\alpha)]$ if $\alpha<1$, and by $(s/t)^{\psi\eta_0}$ if $\alpha=1$. For $s<\tau_T\le t$, it is bounded by the corresponding expression with $s=\tau_T$.

Iterating the recursion gives
\begin{align}\label{eq:update}
	\Delta_{T} & = \underbrace{Q_{t_0,T}\Delta_{t_0}}_{\Psi_1} + \underbrace{\sum_{s=t_0}^{T-1}\eta_s Q_{s+1,T}\,\bar G_{k_T}(\theta_{k_T}^*)}_{\Psi_b}
	+ \underbrace{\sum_{s=t_0}^{T-1}\eta_s Q_{s+1,T}\,\xi_{s+1}(\theta_s)}_{\Psi_3}.
\end{align}

\paragraph{Step 2: Linearization of the target functional.}
Proposition~\ref{Prop:Risk Bound} gives $\|\Delta_T\|_{d,k_T}=O_p(\sqrt{k_T}T^{-\alpha/2})$. Under Assumption~\ref{ass:functional}(ii)(b), this yields
\[
g_{k_T}(\theta_T)-g_{k_T}(\theta_{k_T}^*)
=B_{k_T}^{\top}\Delta_T+o_p(T^{-\alpha/2}).
\]
We treat Assumption~\ref{ass:functional}(ii)(a) at the end of Step~5, after bounding the estimation errors of the linear functionals entering $g$. We first analyze
\[
T^{\alpha/2} B_{k_T}^\top \Delta_T
=T^{\alpha/2} B_{k_T}^\top(\Psi_1+\Psi_b+\Psi_3).
\]

\paragraph{Step 3: $\Psi_1$, $\Psi_b$ are negligible after scaling.}
\emph{(Initial condition.)}
Using norm equivalence from Assumption~\ref{ass:static-Phi}, we have
\[
\|\Psi_1\|_{d,k_T}
=\|Q_{t_0,T}\Delta_{t_0}\|_{d,k_T}
\lesssim\|Q_{t_0,T}\|_{\operatorname{op}}\|\Delta_{t_0}\|_{d,k_T}.
\]
Assumption~\ref{assump:grad}(iii) gives $\mathbb{E}[\|\Delta_0\|_{d,k_T}^2]=O(1)$. If $\alpha<1$, the product bound and $\tau_T=o(\sqrt T)$ imply
$T^{\alpha/2}\|Q_{0,T}\|_{\operatorname{op}}\to0$.
If $\alpha=1$, put $c:=\psi\eta_0>1$. Then
\[
T\|Q_{0,T}\|_{\operatorname{op}}^2
\le KT(\tau_T/T)^{2c}\to0.
\]
Consequently $T^{\alpha/2}B_{k_T}^\top\Psi_1=o_p(1)$ in both cases.

\emph{(Sieve-gradient bias).}
Since $Q_{s+1,T}$ is a polynomial in the symmetric matrix $A_{k_T}$, the two matrices are simultaneously diagonalizable, and
\[
\|Q_{s+1,T}u\|_{d,k_T}
\leq\|Q_{s+1,T}\|_{\operatorname{op}}\|u\|_{d,k_T}.
\]
Consequently,
\[
\|\Psi_b\|_{d,k_T}
\leq\|\bar G_{k_T}(\theta_{k_T}^*)\|_{d,k_T}
\sum_{s=t_0}^{T-1}\eta_s\|Q_{s+1,T}\|_{\operatorname{op}}.
\]
The product bound gives
\[
\sum_{s=0}^{T-1}\eta_s\|Q_{s+1,T}\|_{\operatorname{op}}
\le\sum_{s=0}^{T-1}\eta_s\prod_{\ell=s+1}^{T-1}(1-\psi\eta_\ell)
=\frac{1-\prod_{\ell=0}^{T-1}(1-\psi\eta_\ell)}{\psi}
\le\frac1\psi.
\]

Therefore, $\|\Psi_b\|_{d,k_T}=o(T^{-\alpha/2})$ by the bias bound following Assumption~\ref{ass:power-con}.

By norm equivalence under Assumption~\ref{ass:static-Phi} and $\sup_T\|B_{k_T}\|_2<\infty$,
\[
T^{\alpha/2} |B_{k_T}^\top \Psi_b| \lesssim T^{\alpha/2} \sup_T \|B_{k_T}\|_2 \|\Psi_b\|_{d,k_T} = o(1).
\]

Substituting the bounds for $\Psi_1$ and $\Psi_b$ into Eq.~\eqref{eq:update} gives
\[
T^{\alpha/2}B_{k_T}^\top\Delta_T
=T^{\alpha/2}B_{k_T}^\top\Psi_3+o_p(1).
\]

\paragraph{Step 4: Evaluating the gradient noise at $\theta_{k_T}^*$.}
Decompose $\Psi_3=\Psi_{3,1}+\Psi_{3,2}$, where
\begin{align*}
\Psi_{3,1}&:=\sum_{s=0}^{T-1}\eta_sQ_{s+1,T}\xi_{s+1}(\theta_{k_T}^*),\\
\Psi_{3,2}&:=\sum_{s=0}^{T-1}\eta_sQ_{s+1,T}
\{\xi_{s+1}(\theta_s)-\xi_{s+1}(\theta_{k_T}^*)\}.
\end{align*}
Under squared loss,
\[
\xi_{s+1}(\theta_s)-\xi_{s+1}(\theta_{k_T}^*)
=-\{\Phi^{k_T}(w_{s+1})\Phi^{k_T}(w_{s+1})^\top-A_{k_T}\}\Delta_s.
\]
By Assumption~\ref{assump:grad}(i), each difference has conditional mean zero given $\mathcal F_s$. Eq.~\eqref{eq:gradient-ms}, norm equivalence and martingale orthogonality therefore imply
\begin{equation}\label{eq:fixed-freezing}
T^\alpha\mathbb{E}[\|\Psi_{3,2}\|_{d,k_T}^2]
\le K\zeta_0(k_T)^2T^\alpha
\sum_{s=0}^{T-1}\eta_s^2\|Q_{s+1,T}\|_{\operatorname{op}}^2
\mathbb{E}[\|\Delta_s\|_{d,k_T}^2].
\end{equation}
For $\alpha<1$, split at $\lfloor T/2\rfloor$. The first part is bounded by a polynomial in $T$ times $e^{-c_0T^{1-\alpha}}$, since the path risks are uniformly bounded and $\tau_T=o(\sqrt T)$. In the second part, Eq.~\eqref{eq:fixed-risk-intermediate-lt1} and the exponential sum bound in Lemma~\ref{lemma:sum-approx}(a) give
\[
T^\alpha\mathbb{E}[\|\Psi_{3,2}\|_{d,k_T}^2]
\le o(1)+K\zeta_0(k_T)^2
\{k_TT^{-\alpha}+\|b_T\|_{d,k_T}^2\}=o(1).
\]
The last equality holds because $k_T\le\zeta_0(k_T)^2$ gives $\zeta_0(k_T)^2k_TT^{-\alpha}\le\{\zeta_0(k_T)^2T^{-\alpha/2}\}^2\to0$, while $\zeta_0(k_T)^2\|b_T\|_{d,k_T}^2=o(1)$ by Assumption~\ref{assump:P} and the bias bound following Assumption~\ref{ass:power-con}.

For $\alpha=1$, put $c:=\psi\eta_0>1$ and use $r=a\eta_0>2c-1$ from the risk proof. For $s<\tau_T$, the contribution to Eq.~\eqref{eq:fixed-freezing} is at most
\[
K\zeta_0(k_T)^2T
\frac{\tau_T}{\zeta_0(k_T)^4}(\tau_T/T)^{2c}
\le KT(\tau_T/T)^{2c}.
\]
For $s\ge\tau_T$, substitute Eq.~\eqref{eq:fixed-risk-intermediate-eq1}. The initialization part satisfies
\[
\zeta_0(k_T)^2 T^{1-2c}\tau_T^r
\sum_{s=\tau_T}^{T-1}s^{2c-2-r}
\le KT(\tau_T/T)^{2c},
\]
where $\tau_T\asymp\zeta_0(k_T)^2$ and $r>2c-1$. The $k_Ts^{-1}$ and bias parts yield, respectively, $K\zeta_0(k_T)^2k_T/T$ and $K\zeta_0(k_T)^2\|b_T\|_{d,k_T}^2$. Hence
\[
T\mathbb{E}[\|\Psi_{3,2}\|_{d,k_T}^2]
\le K\left\{T(\tau_T/T)^{2c}
+\zeta_0(k_T)^2k_T/T+\zeta_0(k_T)^2\|b_T\|_{d,k_T}^2\right\}\to0.
\]
Here $T(\tau_T/T)^{2c}=o(T^{1-c})\to0$ because $c>1$, while $\zeta_0(k_T)^2k_T/T\to0$ and $\zeta_0(k_T)^2\|b_T\|_{d,k_T}^2\to0$ follow from Assumption~\ref{assump:P} and the bias bound following Assumption~\ref{ass:power-con}. Thus $T^{\alpha/2}B_{k_T}^\top\Psi_{3,2}=o_p(1)$ for both step-size regimes.

\paragraph{Step 5: CLT for $T^{\alpha/2}B_{k_T}^\top\Psi_{3,1}$.}
Set $a_{T,s}:=T^{\alpha/2}\eta_sQ_{s+1,T}^\top B_{k_T}$. The product bounds give
\begin{equation}\label{eq:target-weights}
\max_{0\le s<T}\|a_{T,s}\|_2=O(T^{-\alpha/2}),
\qquad
\sum_{s=0}^{T-1}\|a_{T,s}\|_2^2=O(1).
\end{equation}
For $\alpha<1$, these follow by splitting at $T/2$ and applying Lemma~\ref{lemma:sum-approx}(a) on the late segment. For $\alpha=1$, the maximum of $\|a_{T,s}\|_2$ over $s<\tau_T$ is bounded by
$KT^{1/2}\zeta_0(k_T)^{-2}(\tau_T/T)^c
\le KT^{-1/2}$ and $\sum_{s<\tau_T}\|a_{T,s}\|_2^2\le K(\tau_T/T)^{2c-1}$. For $\tau_T\le s<T$, use
$\|a_{T,s}\|_2\le KT^{1/2-c}s^{c-1}$ and $c>1$.

To verify the Lindeberg condition for $X_{T,s}:=a_{T,s}^{\top}G_{k_T}(\theta_{k_T}^*;U_{s+1})$, we approximate $X_{T,s}$ using the first $d+m$ coordinates of $\varepsilon_{s+1}\Phi^{k_T}(w_{s+1})$. For fixed $m$, the distribution of $\varepsilon_{s+1}\Phi^m(w_{s+1})$ is independent of $T$. Under squared loss, $\mathbb{E}[\varepsilon_t\mid w_t]=0$ and Assumption~\ref{assump:Omega} give, for $k=k_T$ and all sufficiently large $T$,
\[
\mathbb{E}[\varepsilon_t^2\Phi^k(w_t)\Phi^k(w_t)^\top]\preceq\Omega_k\preceq C_\Omega I_{d+k}.
\]
The derivative of $g$ with respect to $\lambda$ at $(\theta_1^*,\lambda^*)$ has an $L_2(P_v)$ representer by the Riesz representation theorem, as in \citet[Assumption 7]{newey1997convergence}. Its sieve coefficients are square summable by Bessel's inequality. Write $B_{k,d+j}$ for the $j$th component of $\nabla_{\theta_2}g_k(\theta_k^*)$, $1\le j\le k$. By Assumption~\ref{ass:functional}(i), the first $k$ coefficients of this representer differ from the last $k$ coordinates of $B_k$ by $o(1)$ in Euclidean norm. Hence
\begin{equation}\label{eq:derivative-tail}
\lim_{m\to\infty}\limsup_{k\to\infty}
\sum_{j=m+1}^{k}B_{k,d+j}^2=0.
\end{equation}

We next bound the tail coordinates of $Q_{s+1,T}^\top B_{k_T}$. Let $J_{m,k}$ be zero-padding from $\mathbb{R}^{d+m}$ to $\mathbb{R}^{d+k}$, and set
$\widehat A_{m,k}:=J_{m,k}A_mJ_{m,k}^\top+I_{d+k}-J_{m,k}J_{m,k}^\top$.
For $h_j:=\mathbb{E}[x_tp_j(v_t)]$, the orthonormal sieve block gives
\[
\|A_k-\widehat A_{m,k}\|_{\operatorname{op}}
\le\left(\sum_{j>m}\|h_j\|_2^2\right)^{1/2},
\qquad
\sum_{j\ge1}\|h_j\|_2^2\le\mathbb{E}[\|x_t\|_2^2]<\infty.
\]
For $m\le k_T$, $A_m$ is a principal submatrix of $A_{k_T}$, and $\psi\le1\le C$ because the sieve block is $I_{k_T}$. Thus both $A_{k_T}$ and $\widehat A_{m,k_T}$ have eigenvalues in $[\psi,C]$ by Assumption~\ref{ass:static-Phi}. Write $\tau_{s,T}:=\sum_{\ell=s+1}^{T-1}\eta_\ell$. Replacing $A_{k_T}$ by $\widehat A_{m,k_T}$ one factor at a time in $Q_{s+1,T}$ and applying the contraction bound from Step~1, we obtain
\begin{align}\label{eq:tail-propagation}
&\|(I-J_{m,k_T}J_{m,k_T}^\top)Q_{s+1,T}^{\top}B_{k_T}\|_2\notag\\*
&\quad\le C e^{-\psi\tau_{s,T}}
\left\{\|(I-J_{m,k_T}J_{m,k_T}^\top)B_{k_T}\|_2
+\tau_{s,T}\left(\sum_{j>m}\|h_j\|_2^2\right)^{1/2}\right\}.
\end{align}
Indeed, the product using $\widehat A_{m,k_T}$ multiplies the last $k_T-m$ coordinates by $\prod_{\ell=s+1}^{T-1}(1-\eta_\ell)$. For a replacement at index $\ell$, Step~1 bounds the product of the norms of the remaining factors by $e^{-\psi(\tau_{s,T}-\eta_\ell)}$. Thus the operator norm of the difference between the two products is at most
\[
\sum_{\ell=s+1}^{T-1}\eta_\ell e^{-\psi(\tau_{s,T}-\eta_\ell)}
\|A_{k_T}-\widehat A_{m,k_T}\|_{\operatorname{op}}
\le C\tau_{s,T}e^{-\psi\tau_{s,T}}\|A_{k_T}-\widehat A_{m,k_T}\|_{\operatorname{op}}.
\]

The same exponential and polynomial sum bounds used for Eq.~\eqref{eq:target-weights} give
\begin{equation}\label{eq:discount-tail-weights}
T^\alpha\sum_{s=0}^{T-1}\eta_s^2(1+\tau_{s,T}^2)e^{-2\psi\tau_{s,T}}=O(1).
\end{equation}
For $\alpha<1$, split at $T/2$ and use exponential discounting. For $\alpha=1$, the sum over $s<\tau_T$ is bounded by $C(\tau_T/T)^{2c-1}\{1+\log^2(T/\tau_T)\}=o(1)$, where $c=\psi\eta_0>1$, and the sum over $\tau_T\le s<T$ is bounded by a constant times $\int_0^1x^{2c-2}(1+\log^2x)\,dx<\infty$. Combining Eqs.~\eqref{eq:derivative-tail}--\eqref{eq:discount-tail-weights} gives
\begin{equation}\label{eq:projected-tail-weights}
\lim_{m\to\infty}\limsup_{T\to\infty}
\sum_{s=0}^{T-1}\|(I-J_{m,k_T}J_{m,k_T}^\top)a_{T,s}\|_2^2=0.
\end{equation}

By Eq.~\eqref{eq:sieve_rate} and Assumptions~\ref{assump:P} and~\ref{ass:power-con}, $\zeta_0(k_T)^2\|r_{k_T}^*\|_{L_2(P_v)}^2=O(\zeta_0(k_T)^2k_T^{-2\varphi})=o(1)$. Consequently, Eq.~\eqref{eq:target-weights} and the covariance bound give
\begin{align*}
&\sum_s\mathbb{E}\!\left[
\left|X_{T,s}-\varepsilon_{s+1}a_{T,s}^{\top}J_{m,k_T}\Phi^m(w_{s+1})\right|^2\right]\\
&\quad\le 2C_\Omega\sum_s\|(I-J_{m,k_T}J_{m,k_T}^\top)a_{T,s}\|_2^2
+C\zeta_0(k_T)^2\|r_{k_T}^*\|_{L_2(P_v)}^2.
\end{align*}
For each fixed $m$, the covariance bound implies $\mathbb{E}[\varepsilon_t^2\|\Phi^m(w_t)\|_2^2]\le(d+m)C_\Omega$. Splitting according to whether $|\varepsilon_{s+1}a_{T,s}^\top J_{m,k_T}\Phi^m(w_{s+1})|>|X_{T,s}|/2$ and using Cauchy--Schwarz and Assumption~\ref{ass:data}(i), we obtain
\begin{align*}
&\sum_s\mathbb{E}[X_{T,s}^2\mathbf 1\{|X_{T,s}|>\epsilon\}]\\
&\quad\le4\sum_s\mathbb{E}\!\left[\left|X_{T,s}-\varepsilon_{s+1}a_{T,s}^\top J_{m,k_T}\Phi^m(w_{s+1})\right|^2\right]\\
&\qquad+4\left(\sum_s\|a_{T,s}\|_2^2\right)
\mathbb{E}\!\left[\varepsilon_t^2\|\Phi^m(w_t)\|_2^2\mathbf 1\left\{\max_s\|a_{T,s}\|_2|\varepsilon_t|\|\Phi^m(w_t)\|_2>\epsilon/2\right\}\right].
\end{align*}
For fixed $m$, the second term tends to zero as $T\to\infty$ by Eq.~\eqref{eq:target-weights} and dominated convergence. For the first term, the approximation bound and Eq.~\eqref{eq:projected-tail-weights} give zero upon taking $\limsup_{T\to\infty}$ and then letting $m\to\infty$. Thus, for every $\epsilon>0$,
\begin{equation}\label{eq:projected-lindeberg}
\sum_s\mathbb{E}[X_{T,s}^2\mathbf1\{|X_{T,s}|>\epsilon\}]\to0.
\end{equation}
By Eq.~\eqref{eq:target-weights}, norm equivalence under Assumption~\ref{ass:static-Phi} and the bias bound following Assumption~\ref{ass:power-con}, $\sum_s(a_{T,s}^{\top}b_T)^2\le C\|b_T\|_2^2\to0$. Thus $X_{T,s}-a_{T,s}^{\top}b_T$ also satisfies the Lindeberg condition. Within each row, these variables are independent by Assumption~\ref{ass:data}(i).

Define $\sigma_T:=(B_{k_T}^{\top}\Sigma_{k_T}B_{k_T})^{1/2}$. Assumption~\ref{assump:Omega} and the two covariance formulas imply
\[
\|\Sigma_{k_T}\|_{\operatorname{op}}\le
\begin{cases}
\eta_0C_\Omega/(2\psi),&\alpha\in(1/2,1),\\[1mm]
\eta_0C_\Omega/(2\psi-1/\eta_0),&\alpha=1.
\end{cases}
\]
The derivative bound and nondegeneracy condition yield $0<\underline\sigma\le\sigma_T\le\overline\sigma<\infty$ for large $T$.
We have $T^{\alpha/2}B_{k_T}^\top\Psi_{3,1}=\sum_s(X_{T,s}-a_{T,s}^\top b_T)$. By independence, its variance is $B_{k_T}^\top V_TB_{k_T}$, where
\[
V_T:=T^\alpha\sum_{s=0}^{T-1}\eta_s^2
Q_{s+1,T}\Omega_{k_T}Q_{s+1,T}^\top.
\]

We verify $\|V_T-\Sigma_{k_T}\|_{\operatorname{op}}\to0$ uniformly along $k_T$.
For $\alpha\in(1/2,1)$, put $u_{T,s}:=(T-1-s)\eta_0T^{-\alpha}$. For each fixed $L>0$, uniformly over $u_{T,s}\leq L$, we have $\eta_s/(\eta_0T^{-\alpha})\to1$, $\sum_{r=s+1}^{T-1}\eta_r-u_{T,s}\to0$, and $\sum_{r=s+1}^{T-1}\eta_r^2=O_L(T^{-\alpha})$. The inequality $|\log(1-x)+x|\leq2x^2$ for $0\leq x\leq1/2$, applied uniformly to the eigenvalues of $A_{k_T}$, implies
\[
\sup_{u_{T,s}\leq L}\|Q_{s+1,T}-e^{-u_{T,s}A_{k_T}}\|_{\operatorname{op}}\to0.
\]
The relation $T^\alpha\eta_s^2=\eta_0^2T^{-\alpha}(1+o(1))$ holds uniformly for $u_{T,s}\le L$. Thus the Riemann sum approximates $\eta_0\int_0^L e^{-uA_{k_T}}\Omega_{k_T}e^{-uA_{k_T}^{\top}}\,du$ in operator norm. The approximation is uniform in dimension because the integrand and its derivative have uniformly bounded operator norms. Splitting at $T/2$ and summing a geometric series for $s>T/2$, we obtain
\[
T^\alpha\sum_{u_{T,s}>L}\eta_s^2\|Q_{s+1,T}\|_{\operatorname{op}}^2
\lesssim T^\alpha e^{-c_0T^{1-\alpha}}+e^{-2\psi L}.
\] The integral tail obeys the same exponential bound. Letting $T\to\infty$ and then $L\to\infty$ gives the limit approximation with
\[
\Sigma_{k_T}=\eta_0\int_0^\infty e^{-uA_{k_T}}\Omega_{k_T}e^{-uA_{k_T}^{\top}}\,du.
\]

For $\alpha=1$, fix $\tau\in(0,1)$ and write $x^M:=\exp((\log x)M)$ for $x>0$. Uniformly for $\lceil\tau T\rceil\leq s<T$, harmonic-sum comparison and the same logarithm estimate give
\[
\|Q_{s+1,T}-(s/T)^{\eta_0A_{k_T}}\|_{\operatorname{op}}=O_\tau(T^{-1}).
\]
Using $T\eta_s^2=\eta_0^2T^{-1}(s/T)^{-2}$, we obtain the Riemann-sum approximation
\[
\left\|T\sum_{s=\lceil\tau T\rceil}^{T-1}\eta_s^2 Q_{s+1,T}\Omega_{k_T}Q_{s+1,T}^\top
-\eta_0^2\int_\tau^1 x^{\eta_0A_{k_T}-I}\Omega_{k_T}x^{\eta_0A_{k_T}^{\top}-I}\,dx\right\|_{\operatorname{op}}\to0.
\]
For fixed $\tau$, the integrand and its derivative are uniformly bounded.
With $c:=\psi\eta_0>1$, split the omitted indices at $\tau_T$:
\[
T\sum_{s=0}^{\lceil\tau T\rceil-1}\eta_s^2\|Q_{s+1,T}\|_{\operatorname{op}}^2
\le K(\tau_T/T)^{2c-1}
+KT^{1-2c}\sum_{s=\tau_T}^{\lceil\tau T\rceil-1}s^{2c-2}
\le o(1)+K\tau^{2c-1},
\]

for sufficiently large $T$; the integral over $(0,\tau)$ has the same bound. Letting $T\to\infty$ and then $\tau\downarrow0$, and substituting $x=e^{-u/\eta_0}$, yields
\begin{align*}
	\Sigma_{k_T}
	&=\eta_0^2\int_0^1x^{\eta_0A_{k_T}-I}\Omega_{k_T}x^{\eta_0A_{k_T}^{\top}-I}\,dx\\
	&=\eta_0\int_0^\infty e^{u/\eta_0}e^{-uA_{k_T}}\Omega_{k_T}e^{-uA_{k_T}^{\top}}\,du.
\end{align*}
In both cases, $B_{k_T}^\top V_TB_{k_T}=\sigma_T^2+o(1)$ and $\sigma_T\ge\underline\sigma>0$. The Lindeberg--Feller central limit theorem for independent triangular arrays therefore yields
\[
T^{\alpha/2}(B_{k_T}^\top\Sigma_{k_T}B_{k_T})^{-1/2}
B_{k_T}^\top\Psi_{3,1}\rightsquigarrow N(0,1).
\]

Under Assumption~\ref{ass:functional}(ii)(a), write $g_k(\theta)=H(C_k^\top\theta)$ locally, where the columns of $C_k\in\mathbb R^{(d+k)\times m}$ are the sieve coefficient vectors of the fixed bounded linear functionals. Boundedness and orthonormality give $\sup_k\|C_k\|_{\operatorname{op}}<\infty$. Applying Steps 3--4 and the bound $\|V_T\|_{\operatorname{op}}=O(1)$ to each column gives $T^{\alpha/2}C_{k_T}^\top\Delta_T=O_p(1)$. By Eq.~\eqref{eq:sieve_rate}, $C_k^\top\theta_k^*$ converges to the values of the linear functionals at $(\theta_1^*,\lambda^*)$. Step~2 and Assumptions~\ref{ass:static-Phi} and~\ref{assump:P} give $\|\Delta_T\|_2=o_p(1)$. By orthonormality, the local representation therefore applies at both $\theta_T$ and $\theta_{k_T}^*$ with probability tending to one. Continuous differentiability of $H$ then gives
\begin{align*}
g_{k_T}(\theta_T)-g_{k_T}(\theta_{k_T}^*)
&=\nabla H(C_{k_T}^\top\theta_{k_T}^*)^\top C_{k_T}^\top\Delta_T+o_p(T^{-\alpha/2})\\
&=B_{k_T}^\top\Delta_T+o_p(T^{-\alpha/2}).
\end{align*}

The functional expansion and $T^{\alpha/2}B_{k_T}^{\top}\Psi_{3,2}=o_p(1)$ yield
\[
\sigma_T^{-1}T^{\alpha/2}[g_{k_T}(\theta_T)-g_{k_T}(\theta_{k_T}^*)]
=\sigma_T^{-1}T^{\alpha/2}B_{k_T}^{\top}\Psi_{3,1}+o_p(1).
\]
Slutsky's theorem proves Eq.~\eqref{eq:fixed-functional-clt}. Since $\liminf_T\sigma_T^2>0$, Assumption~\ref{ass:power-con} and the Hadamard expansion following Assumption~\ref{ass:functional} give the same limit with structural centering. \qed

\subsection*{Proof of Proposition \ref{prop:Bootstrap bound}}
We analyze the multiplier recursion jointly over the observations and multipliers, fixing the terminal horizon $T$, the dimension $k_T$, and the replication $b$. Define the sequential filtration
\[
\mathcal{F}_t^b:=\sigma(U_1,\ldots,U_t,\theta_0,\omega_{0,b},\ldots,\omega_{t-1,b}).
\]
Use the step sizes in Eq.~\eqref{eq:fixed-step}. Define $\Delta_t^b:=\theta_t^b-\theta_{k_T}^*$ and $\xi_{t+1}^b(\theta_t^b):=G_{k_T}(\theta_t^b;U_{t+1})-\bar{G}_{k_T}(\theta_t^b)$. By Assumptions~\ref{ass:data}(i), \ref{assump:grad}(iii) and~\ref{ass:multiplier}(i), $U_{t+1}$ is independent of $\mathcal F_t^b$. Hence
\[
\mathbb{E}[G_{k_T}(\theta_t^b;U_{t+1})\mid\mathcal{F}_t^b]=\bar{G}_{k_T}(\theta_t^b).
\]
Rewriting \eqref{eq:SGD-bootstrap}, we obtain:
\begin{align}\label{eq:Delta_b_recursion_raw}
	\Delta_{t+1}^b &= \Delta_t^b + \eta_t \omega_{t,b} \bar G_{k_T}(\theta_t^b) + \eta_t \omega_{t,b} \xi_{t+1}^b(\theta_t^b) \nonumber \\
	&= \Delta_t^b + \eta_t \bar G_{k_T}(\theta_t^b) + \eta_t (\omega_{t,b} - 1)\bar G_{k_T}(\theta_t^b) + \eta_t \omega_{t,b} \xi_{t+1}^b(\theta_t^b).
\end{align}

Under squared loss, substituting $\bar G_{k_T}(\theta_t^b)=-A_{k_T}\Delta_t^b+\bar G_{k_T}(\theta_{k_T}^*)$ into Eq.~\eqref{eq:Delta_b_recursion_raw} gives
\begin{align}\label{eq:Delta_b_recursion_final}
	\Delta_{t+1}^b &= (I - \eta_t A_{k_T})\Delta_t^b + \eta_t \bar G_{k_T}(\theta_{k_T}^*) + \eta_t \omega_{t,b} \xi_{t+1}^b(\theta_t^b) \nonumber \\
	& \quad + \eta_t (\omega_{t,b} - 1)\left( -A_{k_T}\Delta_t^b + \bar G_{k_T}(\theta_{k_T}^*) \right).
\end{align}

By the preceding conditional mean identity and Assumption~\ref{ass:multiplier}(i), the last two terms in Eq.~\eqref{eq:Delta_b_recursion_final} have mean zero given $\mathcal F_t^b$. Their mutual cross term also vanishes, since the current multiplier is independent of $(\mathcal{F}_t^b,U_{t+1})$ and
\begin{align*}
	\mathbb{E}[(\omega_{t,b}-1)\omega_{t,b}\xi_{t+1}^b(\theta_t^b)\mid\mathcal{F}_t^b] &=\mathbb{E}[(\omega_{t,b}-1)\omega_{t,b}]\mathbb{E}[\xi_{t+1}^b(\theta_t^b)\mid\mathcal{F}_t^b]
	=0.
\end{align*}
Consequently, the conditional squared-norm expansion is:
\begin{align}\label{eq:boot-norm-expansion-linearized}
	\mathbb{E}\big[\|\Delta_{t+1}^b\|_{d,k_T}^2\mid\mathcal{F}_t^b\big] &= \|(I - \eta_t A_{k_T})\Delta_t^b + \eta_t \bar G_{k_T}(\theta_{k_T}^*)\|_{d,k_T}^2 \nonumber \\
	& \quad + \eta_t^2 \cdot \mathbb{E}\big[(\omega_{t,b} - 1)^2 \mid\mathcal{F}_t^b\big] \cdot \| -A_{k_T}\Delta_t^b + \bar G_{k_T}(\theta_{k_T}^*) \|_{d,k_T}^2 \nonumber \\
	& \quad + \eta_t^2 \cdot \mathbb{E}\big[\omega_{t,b}^2 \mid\mathcal{F}_t^b\big] \cdot \mathbb{E}\big[\|\xi_{t+1}^b(\theta_t^b)\|_{d,k_T}^2 \mid\mathcal{F}_t^b\big].
\end{align}

Under Assumption~\ref{ass:multiplier}(i), the conditional mean and second moment of $\omega_{t,b}$ given $\mathcal F_t^b$ and $U_{t+1}$ are one and two, respectively. We expand the first square in Eq.~\eqref{eq:boot-norm-expansion-linearized} and use the conditional variance identity to obtain
\begin{align*}
\mathbb{E}[\|\Delta_{t+1}^b\|_{d,k_T}^2\mid\mathcal F_t^b]
&=\|\Delta_t^b\|_{d,k_T}^2
+2\eta_t\langle\Delta_t^b,\bar G_{k_T}(\theta_t^b)\rangle_{d,k_T}\\
&\quad+2\eta_t^2\mathbb{E}[\|G_{k_T}(\theta_t^b;U_{t+1})\|_{d,k_T}^2\mid\mathcal F_t^b].
\end{align*}
The same independence of $U_{t+1}$ from $\mathcal F_t^b$ allows us to apply Eq.~\eqref{eq:psi2} at $\theta_t^b$. The gradient second moment now contributes at most $4C\eta_t^2\zeta_0(k_T)^2\le4C\bar\eta\eta_t\le(a'-a)\eta_t$ to the coefficient on $\|\Delta_t^b\|_{d,k_T}^2$. Using Young's inequality as in Eq.~\eqref{eq:psi12} and taking expectations, we obtain
\[
\mathbb{E}[\|\Delta_{t+1}^b\|_{d,k_T}^2]
\le(1-a\eta_t)\mathbb{E}[\|\Delta_t^b\|_{d,k_T}^2]
+4C_G k_T\eta_t^2+C_b\eta_t\|\bar G_{k_T}(\theta_{k_T}^*)\|_{d,k_T}^2.
\]
Here $C_b=1/(2\psi-a')$ is the coefficient from Young's inequality. Finite joint second moments follow inductively from the common initialization.
Iterating gives the bound in Eq.~\eqref{eq:fixed-risk-unfolded} for $\mathbb E[\|\Delta_t^b\|_{d,k_T}^2]$ with $2C_Gk_T$ replaced by $4C_Gk_T$. The bound for early updates and Eqs.~\eqref{eq:fixed-risk-intermediate-lt1} and~\eqref{eq:fixed-risk-intermediate-eq1} therefore hold for the joint bootstrap risk with constants independent of $b$. At $t=T$, the risk is $O(k_TT^{-\alpha})$. This proves Proposition~\ref{prop:Bootstrap bound}. \qed

\subsection*{Proof of Theorem \ref{thm:bootstrap}}
For each $T$, let $b\in\{1,\ldots,\mathcal B\}$ be an arbitrary deterministic replication index. Set $t_0=0$ and retain $\Delta_s$ and $b_T$ from the proof of Theorem~\ref{thm:inference}. The common step-size upper bound gives $C\eta_s\le1/2$ at every update. Define
\[
Q_{s,T}:=\prod_{\ell=s}^{T-1}(I-\eta_\ell A_{k_T}), \qquad Q_{T,T}:=I.
\]
Let $\Delta_s^b:=\theta_s^b-\theta_{k_T}^*$. Since
\begin{align*}
\omega_{s,b}G_{k_T}(\theta_s^b;U_{s+1})
&=-A_{k_T}\Delta_s^b+\bar G_{k_T}(\theta_{k_T}^*)+\xi_{s+1}^b(\theta_s^b)\\
&\quad+(\omega_{s,b}-1)G_{k_T}(\theta_s^b;U_{s+1}),
\end{align*}
unfolding the multiplier recursion from $t_0$ gives
\begin{equation}\label{eq:update-B-perfect}
	\Delta_T^b=\Psi_{1B}+\Psi_{3B}+\Psi_{4B}+\Psi_{5B},
\end{equation}
where
\begin{align*}
	\Psi_{1B}&:=Q_{t_0,T}\Delta_{t_0}^b,\\
	\Psi_{3B}&:=\sum_{s=t_0}^{T-1}\eta_sQ_{s+1,T}\xi_{s+1}^b(\theta_s^b),\\
	\Psi_{4B}&:=\sum_{s=t_0}^{T-1}\eta_sQ_{s+1,T}\bar{G}_{k_T}(\theta_{k_T}^*),\\
	\Psi_{5B}&:=\sum_{s=t_0}^{T-1}\eta_s(\omega_{s,b}-1) Q_{s+1,T}G_{k_T}(\theta_s^b;U_{s+1}).
\end{align*}
Comparing with Eq.~\eqref{eq:update}, we have $\Psi_{1B}=\Psi_1$ because $\theta_0^b=\theta_0$, and $\Psi_{4B}=\Psi_b$ because the two recursions have the same target and step sizes. Therefore,
\[
\theta_T^b-\theta_T=\Psi_{3B}-\Psi_3+\Psi_{5B}.
\]

\paragraph{Step 1: Bounding the difference $\Psi_{3B}-\Psi_3$.}
For squared loss, put $H(U_t):=-\Phi^{k_T}(w_t)\Phi^{k_T}(w_t)^\top$ and $\bar H:=\mathbb{E}[H(U_t)]$. The exact gradient identity gives
\[
\xi_{s+1}^b(\theta_s^b)-\xi_{s+1}(\theta_s)
=(H(U_{s+1})-\bar H)(\theta_s^b-\theta_s).
\]
Thus
\[
\Psi_{3B}-\Psi_3=\Psi_3'
:=\sum_{s=0}^{T-1}\eta_sQ_{s+1,T}
(H(U_{s+1})-\bar H)(\theta_s^b-\theta_s).
\]

As in the proof of Proposition~\ref{prop:Bootstrap bound}, $U_{s+1}$ is independent of $\mathcal F_s^b$. Since $\theta_s^b-\theta_s$ is $\mathcal F_s^b$-measurable, each summand of $\Psi_3'$ has mean zero given $\mathcal F_s^b$. Martingale orthogonality yields
\begin{align*}
\mathbb{E}[\|\Psi_3'\|_{d,k_T}^2]
&=\sum_{s=0}^{T-1}\eta_s^2\mathbb{E}\!\left[
\|Q_{s+1,T}(H(U_{s+1})-\bar H)(\theta_s^b-\theta_s)\|_{d,k_T}^2\right].
\end{align*}
Applying Eq.~\eqref{eq:gradient-ms} conditionally on $\mathcal F_s^b$ with $v=\theta_s^b-\theta_s$ gives
\[
\mathbb{E}\!\left[\|(H(U_{s+1})-\bar H)(\theta_s^b-\theta_s)\|_2^2\mid\mathcal F_s^b\right]
\le \zeta_0(k_T)^2\|\theta_s^b-\theta_s\|_{d,k_T}^2.
\]
Thus, by the upper eigenvalue bound in Assumption~\ref{ass:static-Phi},

\[
\mathbb{E}[\|\Psi_3'\|_{d,k_T}^2]\leq C\zeta_0^2(k_T)\sum_{s=t_0}^{T-1}\eta_s^2\|Q_{s+1,T}\|_{\operatorname{op}}^2\mathbb{E}[\|\theta_s^b-\theta_s\|_{d,k_T}^2].
\]

Since the two iterates share the same sieve target,
\[
\mathbb{E}[\|\theta_s^b-\theta_s\|_{d,k_T}^2]
\le2\mathbb{E}[\|\Delta_s^b\|_{d,k_T}^2+\|\Delta_s\|_{d,k_T}^2].
\]
The early bounds and Eqs.~\eqref{eq:fixed-risk-intermediate-lt1}--\eqref{eq:fixed-risk-intermediate-eq1} apply to both risks by the proofs of Propositions~\ref{Prop:Risk Bound} and~\ref{prop:Bootstrap bound}. The calculation following Eq.~\eqref{eq:fixed-freezing} now gives $T^\alpha\mathbb{E}[\|\Psi_3'\|_{d,k_T}^2]\to0$. Thus, under the joint law of the data and multipliers,
\[
T^{\alpha/2}\|\theta_T^b-\theta_T-\Psi_{5B}\|_{d,k_T}=T^{\alpha/2}\|\Psi_3'\|_{d,k_T}=o_p(1).
\]

\paragraph{Step 2: Conditional asymptotic normality of $T^{\alpha/2}B_{k_T}^\top\Psi_{5B}$.}
Use the deterministic vectors $a_{T,s}$ from the proof of Theorem~\ref{thm:inference}. The multiplier sum evaluated at $\theta_{k_T}^*$ is
\[
Z_T^{b,*}:=\sum_{s=0}^{T-1}(\omega_{s,b}-1)
a_{T,s}^\top G_{k_T}(\theta_{k_T}^*;U_{s+1}).
\]
Conditional on $\mathcal F_s^b$ and $U_{s+1}$, $\omega_{s,b}-1$ has mean zero and second moment one by Assumption~\ref{ass:multiplier}(i). Martingale orthogonality and the squared-loss identity used in Eq.~\eqref{eq:psi2} give
\begin{align*}
&\mathbb{E}\!\left[
\left|T^{\alpha/2}B_{k_T}^\top\Psi_{5B}-Z_T^{b,*}\right|^2\right]
=\sum_{s=0}^{T-1}\mathbb{E}\!\left[\left|a_{T,s}^\top\Phi^{k_T}(w_{s+1})\Phi^{k_T}(w_{s+1})^\top\Delta_s^b\right|^2\right]\\
&\quad\le K\zeta_0(k_T)^2T^\alpha
\sum_{s=0}^{T-1}\eta_s^2\|Q_{s+1,T}\|_{\operatorname{op}}^2
\mathbb{E}[\|\Delta_s^b\|_{d,k_T}^2]\to0,
\end{align*}
by the calculation following Eq.~\eqref{eq:fixed-freezing}. For any $R_T^b=o_p(1)$ under the joint law and $\epsilon,\delta>0$, Markov's inequality gives
\[
\mathbb{P}\!\left[
\mathbb{P}[|R_T^b|>\epsilon\mid\mathcal F_T]>\delta
\right]\le\frac{\mathbb{P}[|R_T^b|>\epsilon]}{\delta}\to0.
\]
We write $R_T^b=o_{p_\omega}(1)$ when $\mathbb P[|R_T^b|>\epsilon\mid\mathcal F_T]\xrightarrow{p}0$ for every $\epsilon>0$. Thus the remainder in Step~1 and $T^{\alpha/2}B_{k_T}^\top\Psi_{5B}-Z_T^{b,*}$ are both $o_{p_\omega}(1)$.

Conditional on $\mathcal F_T$, the summands of $Z_T^{b,*}$ are independent and centered. Write their conditional variance as
\[
V_T^b:=\sum_{s=0}^{T-1}
\{a_{T,s}^\top G_{k_T}(\theta_{k_T}^*;U_{s+1})\}^2.
\]
The variance calculation for Theorem~\ref{thm:inference} and Eq.~\eqref{eq:target-weights} give
\begin{align*}
\mathbb{E}[V_T^b]
&=\sum_{s=0}^{T-1}a_{T,s}^\top\Omega_{k_T}a_{T,s}
+\sum_{s=0}^{T-1}(a_{T,s}^\top b_T)^2\\
&=B_{k_T}^\top\Sigma_{k_T}B_{k_T}+o(1),
\end{align*}
since the second sum is $o(1)$ by the bound on $\sum_s(a_{T,s}^\top b_T)^2$ in Step~5 of the proof of Theorem~\ref{thm:inference}.

For variance concentration, use $X_{T,s}$ from Step 5 of the proof of Theorem~\ref{thm:inference}, so $V_T^b=\sum_sX_{T,s}^2$. For every fixed $h>0$, independence of observations gives
\[
\sum_s\operatorname{Var}[X_{T,s}^2\mathbf1\{|X_{T,s}|\le h\}]
\le h^2\sum_s\mathbb{E}[X_{T,s}^2]\le Ch^2.
\]
The expectation of the discarded sum tends to zero by Eq.~\eqref{eq:projected-lindeberg}. Chebyshev's inequality, first letting $T\to\infty$ and then $h\downarrow0$, yields $V_T^b-\mathbb{E}[V_T^b]\xrightarrow{p}0$. Hence
\begin{equation}\label{eq:bootstrap-pqv-limit}
V_T^b=B_{k_T}^\top\Sigma_{k_T}B_{k_T}+o_p(1).
\end{equation}

For conditional Lindeberg, split according to $|\omega_{s,b}-1|\le M$ and its complement. By iterated expectation, independence, $\mathbb{E}[(\omega_{s,b}-1)^2]=1$, and $\sum_s\mathbb{E}[X_{T,s}^2]=O(1)$, the expectation of the conditional Lindeberg sum at $\epsilon>0$ satisfies
\begin{align*}
&\sum_s\mathbb{E}[(\omega_{s,b}-1)^2X_{T,s}^2
\mathbf1\{|(\omega_{s,b}-1)X_{T,s}|>\epsilon\}]\\
&\quad\le\sum_s\mathbb{E}[X_{T,s}^2\mathbf1\{|X_{T,s}|>\epsilon/M\}]\\
&\quad+C\sup_{s,b}\mathbb{E}[(\omega_{s,b}-1)^2\mathbf1\{|\omega_{s,b}-1|>M\}].
\end{align*}
The first term tends to zero for fixed $M$ by Eq.~\eqref{eq:projected-lindeberg}; the second tends to zero as $M\to\infty$ by Assumption~\ref{ass:multiplier}(ii). Markov's inequality gives conditional Lindeberg in probability. Since $\sigma_T^2:=B_{k_T}^\top\Sigma_{k_T}B_{k_T}$ is bounded away from zero, Eq.~\eqref{eq:bootstrap-pqv-limit} and the conditional Lindeberg--Feller theorem, applied as in \citet[Appendix A3]{fang2018online} with the present weights, imply
\[
\sigma_T^{-1}Z_T^{b,*}\bootweak N(0,1).
\]
The conditional approximation of $T^{\alpha/2}B_{k_T}^\top\Psi_{5B}$ by $Z_T^{b,*}$ then gives
\[
T^{\alpha/2}(B_{k_T}^\top\Sigma_{k_T}B_{k_T})^{-1/2}
B_{k_T}^\top\Psi_{5B}\bootweak N(0,1).
\]

\paragraph{Step 3: Expansion of the functional.}
By Propositions~\ref{Prop:Risk Bound} and~\ref{prop:Bootstrap bound},
$\|\Delta_T\|_{d,k_T}+\|\Delta_T^b\|_{d,k_T}=O_p(\sqrt{k_T}T^{-\alpha/2})$.
Under Assumption~\ref{ass:functional}(ii)(b), the uniform expansion therefore applies to both iterates.

Under Assumption~\ref{ass:functional}(ii)(a), use $C_k$ from Step~5 of the proof of Theorem~\ref{thm:inference}. We have
\begin{align*}
T^{\alpha/2}C_{k_T}^\top\Delta_T^b
&=T^{\alpha/2}C_{k_T}^\top\Delta_T
 +T^{\alpha/2}C_{k_T}^\top(\theta_T^b-\theta_T)=O_p(1).
\end{align*}
The first term is $O_p(1)$ by Step~5 of the proof of Theorem~\ref{thm:inference}. For the second, apply the mean-square bounds in Steps~1 and~2 with each bounded column of $C_{k_T}$ in place of $B_{k_T}$. The multiplier sums have bounded second moments by Assumption~\ref{assump:Omega}, the bias bound following Assumption~\ref{ass:power-con}, and Eq.~\eqref{eq:target-weights}. The risk bounds give consistency, so we can use the local $C^1$ expansion for both iterates.

In either case, subtract the expansions about $\theta_{k_T}^*$ and multiply by $T^{\alpha/2}$. The joint $o_p(1)$ remainder is $o_{p_\omega}(1)$ by Step~2. Using Step~1, we obtain
\begin{align*}
	T^{\alpha/2}\left[ g_{k_T}(\theta_T^b) - g_{k_T}(\theta_T)\right]
	&=
	T^{\alpha/2}B_{k_T}^\top(\theta_T^b-\theta_T)
 + o_{p_{\omega}}(1)\\*
	&=T^{\alpha/2}B_{k_T}^\top\Psi_{5B} + o_{p_{\omega}}(1).
\end{align*}
The conditional limit in Step~2, $\liminf_T\sigma_T^2>0$, and Slutsky's theorem now give
\begin{align*}
	\sqrt{T^\alpha}\left(B_{k_T}^\top\Sigma_{k_T}B_{k_T}\right)^{-1/2}
	\left[ g_{k_T}(\theta_T^b) - g_{k_T}(\theta_T)\right]
	\underset{\omega}{\overset{p}{\rightsquigarrow}}
	N(0,1),
\end{align*}
which establishes Theorem~\ref{thm:bootstrap}. \qed

\subsection*{Proof of Proposition \ref{prop:incdim-risk}}
We establish a risk bound for the increasing-dimensional Semi-SGD scheme by
decomposing the total error into (i) the estimation error within the current sieve
space and (ii) the sieve approximation error.
For any $t\ge1$, independence of $w_{t+1}$ from $\mathcal F_t$ gives
\begin{align}\label{eq:total_risk_decomp_incdim}
	\mathbb{E}\!\left[\left|\Phi^{k_t}(w_{t+1})^\top\theta_t
	-(x_{t+1}^\top\theta_1^*+\lambda^*(v_{t+1}))\right|^2\right]
	&\le 2\mathbb{E}\!\left[\|\theta_t-\theta^*_{k_t}\|_{d,k_t}^2\right]
	+2\|\lambda^*_{k_t}-\lambda^*\|_{L_2(P_v)}^2.
\end{align}
By the coefficient decay \eqref{eq:coef_decay} and the sieve approximation bound \eqref{eq:sieve_rate},
\begin{equation}\label{eq:approx_term_incdim}
\|\lambda^*_{k_t}-\lambda^*\|_{L_2(P_v)}^2=O(k_t^{-2\varphi}).
\end{equation}
It remains to bound the estimation term
\(
\mathbb{E}\|\theta_t-\theta^*_{k_t}\|_{d,k_t}^2
\)
uniformly in $t$.
Let the time-varying sieve target be $\theta^*_{k_t} \in\mathbb R^{d+k_t}$ and its zero-padded extension $\tilde\theta^*_{k_t} := (\theta^*_{k_t}, \mathbf{0}_{k_{t+1}-k_t}) \in\mathbb R^{d+k_{t+1}}$ (if $k_{t+1}=k_t$ then $\tilde\theta^*_{k_t}=\theta^*_{k_t}$). Using the padded SGD update \eqref{eq:sgd_incdim_setup}, we have
\begin{align}
	\theta_{t+1}-\theta^*_{k_{t+1}}
	&=
	(\tilde\theta_t-\tilde\theta^*_{k_t})
	+\underbrace{(\tilde\theta^*_{k_t}-\theta^*_{k_{t+1}})}_{\text{dimension jump}}
	+\eta_t\bar G_{k_{t+1}}(\tilde\theta_t)
	+\eta_t\xi_t \notag
	\\
	&=
	(\tilde\theta_t-\tilde\theta^*_{k_t})
	+\underbrace{(\tilde\theta^*_{k_t}-\theta^*_{k_{t+1}})}_{\text{dimension jump}}
	+\eta_t\underbrace{\big(\bar G_{k_{t+1}}(\tilde\theta_t)-\widetilde{\bar G}_{k_t}(\theta_t)\big)}_{\text{gradient dimension jump}}
	+\eta_t\,\widetilde{\bar G}_{k_t}(\theta_t)
	+\eta_t\xi_t, \label{eq:refined-decomp}
\end{align}
where $\widetilde{\bar G}_{k_t}(\theta):=(\bar G_{k_t}(\theta)^\top,\mathbf 0_{k_{t+1}-k_t}^\top)^\top$ for $\theta\in\mathbb R^{d+k_t}$, and the martingale difference noise is $\xi_t := G_{k_{t+1}}(\tilde\theta_t;U_{t+1})-\bar G_{k_{t+1}}(\tilde\theta_t)$. By Assumption~\ref{ass:data}(i) and independence of the initialization, $\mathbb E[G_{k_{t+1}}(\tilde\theta_t;U_{t+1})\mid\mathcal F_t]=\bar G_{k_{t+1}}(\tilde\theta_t)$, so $\mathbb E[\xi_t\mid\mathcal F_t]=0$.
Define the error state and its padded counterpart:
\[
\Delta_t := \theta_t-\theta^*_{k_t}\in\mathbb R^{d+k_t},
\qquad
\tilde\Delta_t := \tilde\theta_t-\tilde\theta^*_{k_t} = (\Delta_t, \mathbf{0}_{k_{t+1}-k_t}) \in\mathbb R^{d+k_{t+1}}.
\]
Zero-padding leaves the fitted value unchanged, so Eq.~\eqref{eq:d_inner_norm} gives
\[
	\|\tilde\Delta_t\|_{d,k_{t+1}}=\|\Delta_t\|_{d,k_t}.
\]
With this notation, Eq.~\eqref{eq:refined-decomp} becomes
\begin{align}
	\Delta_{t+1}&=
	\tilde\Delta_t
	+\underbrace{(\tilde\theta^*_{k_t}-\theta^*_{k_{t+1}})}_{=:J_{\theta,t}}
	+\eta_t\underbrace{\big(\bar G_{k_{t+1}}(\tilde\theta_t)-\widetilde{\bar G}_{k_t}(\theta_t)\big)}_{=:J_{G,t}}
	+\eta_t\,\widetilde{\bar G}_{k_t}(\theta_t)
	+\eta_t\xi_t.
	\label{eq:decomp-incdim}
\end{align}

\paragraph{Step 1: Changes in the sieve projection target and the population gradient.}
When $k_{t+1}=k_t$, we have $J_{\theta,t}=0$ and $J_{G,t}=0$. When $k_{t+1}=k_t+1$, orthonormality gives
\[
\|J_{\theta,t}\|_{d,k_{t+1}}
=\|\tilde\theta^*_{k_t}-\theta^*_{k_{t+1}}\|_{d,k_{t+1}}
=|c_{k_t+1}|.
\]

Under squared loss, we can compute the gradient jump explicitly. Write $h_m:=\mathbb{E}[x_t p_m(v_t)]$. By orthonormality and Bessel's inequality,
\[
\sum_{m=1}^{\infty}\|h_m\|_2^2\le\mathbb{E}[\|x_t\|_2^2]<\infty,
\qquad \|h_m\|_2\to 0.
\]
The residual in the squared-loss gradient is unchanged by zero-padding, so the old gradient coordinates coincide. Write $\mathbb E_t[\cdot]:=\mathbb E[\cdot\mid\mathcal F_t]$. For each $k_t<j\le k_{t+1}$, the conditional mean restriction in Eq.~\eqref{eq:model_intro} and orthonormality give
\begin{align*}
&\mathbb E_t\!\left[p_j(v_{t+1})\{y_{t+1}-\Phi^{k_t}(w_{t+1})^\top\theta_t\}\right]\\*
&\quad=\mathbb E[p_j(v_{t+1})\lambda^*(v_{t+1})]-h_j^\top(\theta_{1,t}-\theta_1^*)\\*
&\quad=c_j-h_j^\top(\theta_{1,t}-\theta_1^*).
\end{align*}

In particular, when $k_{t+1}=k_t+1$, set $m=k_t+1$ and let $e_{d+m}$ be the last coordinate vector in $\mathbb{R}^{d+m}$. Taking $j=m$ gives
\[
J_{G,t}=\bigl(c_m-h_m^\top(\theta_{1,t}-\theta_1^*)\bigr)e_{d+m}.
\]
Since $\|e_{d+m}\|_{d,m}^2=\mathbb{E}[p_m(v_{t+1})^2]=1$ and $A_{k_t}\succeq\psi I_{d+k_t}$ by Assumption~\ref{ass:uniform}(i), it follows that
\[
\|J_{G,t}\|_{d,k_{t+1}}^2
\le 2c_m^2+\frac{2}{\psi}\|h_m\|_2^2\|\Delta_t\|_{d,k_t}^2.
\]

For a general dimension increase, the two jumps in Eq.~\eqref{eq:decomp-incdim} are
\[
J_{\theta,t}=-\sum_{j=k_t+1}^{k_{t+1}}c_j e_{d+j},\qquad
J_{G,t}=\sum_{j=k_t+1}^{k_{t+1}}\{c_j-h_j^\top(\theta_{1,t}-\theta_1^*)\}e_{d+j},
\]
where $e_{d+j}$ is the corresponding coordinate vector in $\mathbb R^{d+k_{t+1}}$.
Summing over the new coordinates and using orthonormality, Cauchy--Schwarz and Assumption~\ref{ass:uniform}(i), we obtain
\begin{align*}
\|J_{G,t}\|_{d,k_{t+1}}^2
&=\|J_{G,t}\|_2^2
=\sum_{j=k_t+1}^{k_{t+1}}\{c_j-h_j^\top(\theta_{1,t}-\theta_1^*)\}^2\\*
&\le 2\sum_{j=k_t+1}^{k_{t+1}}c_j^2
+\frac{2}{\psi}\|\Delta_t\|_{d,k_t}^2\sum_{j=k_t+1}^{k_{t+1}}\|h_j\|_2^2.
\end{align*}

The error before the update is $\tilde\theta_t-\theta_{k_{t+1}}^*=\tilde\Delta_t+J_{\theta,t}$. The two terms need not be orthogonal in the prediction inner product. Since $J_{\theta,t}$ is supported only on the new coordinates, where $\tilde\Delta_t$ is zero, the two terms are orthogonal in the Euclidean inner product. Thus
\[
\|\tilde\Delta_t+J_{\theta,t}\|_2^2
=\|\Delta_t\|_2^2+\sum_{j=k_t+1}^{k_{t+1}}c_j^2.
\]

\paragraph{Step 2: Gradient second moment.}
For any $k_{t+1}\ge k_t$, combining $J_{G,t}$ with the other gradient terms in Eq.~\eqref{eq:decomp-incdim} gives
\begin{align*}
\Delta_{t+1}&=\tilde\Delta_t+J_{\theta,t}+\eta_t\{\widetilde{\bar G}_{k_t}(\theta_t)+J_{G,t}+\xi_t\}\\
&=\tilde\Delta_t+J_{\theta,t}+\eta_t G_{k_{t+1}}(\tilde\theta_t;U_{t+1}).
\end{align*}

Under squared loss,
\[
G_k(\theta;U_{t+1})=G_k(\theta_k^*;U_{t+1})-\Phi^k(w_{t+1})\Phi^k(w_{t+1})^\top(\theta-\theta_k^*).
\]
Assumption~\ref{ass:uniform}(i), (ii) and independence of the fresh observation give
\begin{align*}
&\mathbb{E}_t[\|G_{k_{t+1}}(\tilde\theta_t;U_{t+1})\|_2^2]\\*
&\quad \le 2\mathbb{E}[\|G_{k_{t+1}}(\theta_{k_{t+1}}^*;U_{t+1})\|_2^2]
+2\zeta_0(k_{t+1})^2\|\tilde\theta_t-\theta_{k_{t+1}}^*\|_{d,k_{t+1}}^2\\*
&\quad\leq 2C_G k_{t+1}/\psi+2C_L\zeta_0(k_{t+1})^2\|\tilde\theta_t-\theta_{k_{t+1}}^*\|_2^2.
\end{align*}

\paragraph{Step 3: One-step risk bound.}
Taking the conditional expectation of the squared Euclidean norm on both sides of the update in Step~2 gives
\begin{align*}
	\mathbb{E}_t[\|\Delta_{t+1}\|_2^2]
	&=\|\tilde\Delta_t+J_{\theta,t}\|_2^2+2\eta_t\langle\tilde\Delta_t+J_{\theta,t},\bar G_{k_{t+1}}(\tilde\theta_t)\rangle\\*
    &\quad+\eta_t^2\mathbb{E}_t[\|G_{k_{t+1}}(\tilde\theta_t;U_{t+1})\|_2^2].
\end{align*}

Set $b_{t+1}:=\bar G_{k_{t+1}}(\theta_{k_{t+1}}^*)$. Under squared loss, $\bar G_{k_{t+1}}(\tilde\theta_t)=-A_{k_{t+1}}(\tilde\Delta_t+J_{\theta,t})+b_{t+1}$. Choose $0<a<a'<2\psi$, with $a\eta_0>1$ when $\alpha=1$, which is possible since $\psi\eta_0>1/2$ in that case. By Assumption~\ref{ass:uniform}(i), (iv) and Young's inequality with parameter $2\psi-a'$,
\begin{align*}
2\langle\tilde\Delta_t+J_{\theta,t},\bar G_{k_{t+1}}(\tilde\theta_t)\rangle
&\le -a'\|\tilde\Delta_t+J_{\theta,t}\|_2^2+\frac{\|b_{t+1}\|_2^2}{2\psi-a'}\\*
&\le -a'\|\tilde\Delta_t+J_{\theta,t}\|_2^2+C k_{t+1}^{-2\varphi}.
\end{align*}

By Assumption~\ref{ass:uniform}(ii), $\eta_t\zeta_0(k_{t+1})^2<\bar\eta$ for all sufficiently large $t$, so the upper bound is inactive and $\eta_t=\eta_0t^{-\alpha}$ there.
Combining the preceding drift bound with the gradient second-moment bound in Step~2 gives, for all sufficiently large $t$,
\begin{align*}
	\mathbb{E}_t[\|\Delta_{t+1}\|_2^2]
 &\le(1-a'\eta_t+2C_L\eta_t^2\zeta_0(k_{t+1})^2)\|\tilde\Delta_t+J_{\theta,t}\|_2^2
    +C\eta_t k_{t+1}^{-2\varphi}+C k_{t+1}\eta_t^2\\*
	&\le(1-a\eta_t)\|\tilde\Delta_t+J_{\theta,t}\|_2^2+C\eta_t k_{t+1}^{-2\varphi}+C k_{t+1}\eta_t^2.
\end{align*}

The small-step condition in Assumption~\ref{ass:uniform}(ii) implies $2C_L\eta_t\zeta_0(k_{t+1})^2\le a'-a$ for all sufficiently large $t$, giving the last inequality.

Writing $u_t:=\mathbb{E}[\|\Delta_t\|_2^2]$, we take expectations and use the Euclidean norm identity in Step~1 and $k_{t+1}\ge k_t$ to obtain
\begin{align}
	u_{t+1}&\le(1-a\eta_t)u_t+C k_{t+1}\eta_t^2+C\eta_t k_t^{-2\varphi}+\sum_{j=k_t+1}^{k_{t+1}}c_j^2.
\end{align}

Since $k_t^{-2\varphi}=O(t^{-\alpha})=O(\eta_t)$, this implies
\begin{align}
	u_{t+1}&\le(1-a\eta_t)u_t+C k_{t+1}\eta_t^2+\sum_{j=k_t+1}^{k_{t+1}}c_j^2.\label{eq:recursion-simplified-proof}
\end{align}

\paragraph{Step 4: Iteration of the risk bound.}
Define $Q_{s,t}:=\prod_{\ell=s}^{t-1}(1-a\eta_\ell)$, with $Q_{t,t}:=1$. Choose a fixed $t_0\ge1$ such that $\eta_s=\eta_0s^{-\alpha}$, Eq.~\eqref{eq:recursion-simplified-proof} holds, and $0\le1-a\eta_s\le1$ for $s\ge t_0$. Iterating gives
\[
u_t\le Q_{t_0,t}u_{t_0}+C\sum_{s=t_0}^{t-1}Q_{s+1,t}k_{s+1}\eta_s^2+C\sum_{s=t_0}^{t-1}Q_{s+1,t}\sum_{j=k_s+1}^{k_{s+1}}c_j^2.
\]

Since the dimension path is predetermined, we can choose $t_0$ independently of the horizon. The initial moment bound in Assumption~\ref{ass:uniform}(ii) and the gradient bound in Step~2 give $u_{t_0}<\infty$ by induction. Using $k_{s+1}\le k_t$, standard product bounds show that the first two terms are $O(k_tt^{-\alpha})$: for $\alpha<1$ use $Q_{s+1,t}\le\exp(-a\sum_{\ell=s+1}^{t-1}\eta_\ell)$, and for $\alpha=1$ use $Q_{s+1,t}\lesssim((s+1)/t)^{a\eta_0}$ and $a\eta_0>1$.

Since $k_t$ is nondecreasing, each $c_j^2$ enters the jump sum at most once. By orthonormality and Eq.~\eqref{eq:sieve_rate}, $\sum_{j>k}c_j^2=\|\lambda^*-\lambda_k^*\|_{L_2(P_v)}^2=O(k^{-2\varphi})$. When $\alpha\in(1/2,1)$, splitting at $n:=\lfloor t/2\rfloor$ yields
\begin{align*}
	\sum_{s=t_0}^{t-1}Q_{s+1,t}\sum_{j=k_s+1}^{k_{s+1}}c_j^2
	&\lesssim e^{-c_0t^{1-\alpha}}\sum_{m=1}^{\infty}c_m^2+\sum_{m>k_n}c_m^2\\
	&\lesssim e^{-c_0t^{1-\alpha}}+k_n^{-2\varphi}=O(t^{-\alpha}),
\end{align*}
where $c_0>0$ and the last bound uses $k_n^{-2\varphi}=O(n^{-\alpha})$. When $\alpha=1$, set $r:=a\eta_0>1$ and $J:=\lfloor\log_2(t/t_0)\rfloor$. Splitting into the dyadic intervals with endpoints $\lfloor t/2^j\rfloor$ gives
\begin{align*}
	\sum_{s=t_0}^{t-1}Q_{s+1,t}\sum_{j=k_s+1}^{k_{s+1}}c_j^2
	&\lesssim t^{-r}+\sum_{j=0}^{J-1}2^{-jr}\sum_{m>k_{\lfloor t/2^{j+1}\rfloor}}c_m^2\\
	&\lesssim t^{-r}+t^{-1}\sum_{j=0}^{J-1}2^{-j(r-1)}=O(t^{-1}),
\end{align*}
where the finite initial range contributes $O(t^{-r})$ and each interval is bounded by the coefficient tail from its starting dimension. Thus $u_t=O(k_tt^{-\alpha})$ in both cases. Since $\mathbb{E}[\|\Delta_t\|_{d,k_t}^2]\le C_Lu_t$, there exists $C_\dagger>0$ such that, for all sufficiently large $t$, the estimation error satisfies
\begin{equation}\label{eq:estimation-rate-incdim}
	\mathbb{E}\|\theta_t-\theta^*_{k_t}\|_{d,k_t}^2
	=
	\mathbb{E}\|\Delta_t\|_{d,k_t}^2
	\le
	C_\dagger k_t t^{-\alpha}.
\end{equation}

Combining \eqref{eq:total_risk_decomp_incdim}, \eqref{eq:approx_term_incdim}, and \eqref{eq:estimation-rate-incdim} yields the complete risk bound:
\[
\mathbb{E}\!\left[\left|\Phi^{k_t}(w_{t+1})^\top\theta_t
-(x_{t+1}^\top\theta_1^*+\lambda^*(v_{t+1}))\right|^2\right]
\le
2 C_\dagger k_t t^{-\alpha} + 2 C_{\mathrm{approx}}k_t^{-2\varphi}.
\]

Since $k_t^{-2\varphi}=O(t^{-\alpha})$, the total prediction risk is $O(k_tt^{-\alpha})$. This proves Proposition~\ref{prop:incdim-risk}.
\qed

\subsection*{Proof of Theorem \ref{thm:incdim-clt}}

\begin{lemma}[Discounted summation bounds]
    \label{lemma:sum-approx-indm}
    Let $\{\widetilde Q_{m,t}:1\le m\le t\}$ be a sequence of nonnegative numbers.
    \begin{enumerate}
        \item[(i)]
        Suppose
        $0<\widetilde Q_{m,t} \le \exp\!\left\{ -C\bigl(t^{1-\widetilde\alpha} - m^{1-\widetilde\alpha} \bigr) \right\}$ for some $C>0$ and $\widetilde\alpha\in(0,1)$.
        Then, for any $a\ge0$,
        \[
            \sum_{m=1}^{t} \widetilde Q_{m,t}m^{-a} = O\!\left( t^{\widetilde\alpha-a} \right).
        \]

        \item[(ii)] Suppose $0<\widetilde Q_{m,t} \le \left(\frac{m}{t}\right)^C$ for some $C>0$.
        Then, for any $a<C+1$,
        \[
            \sum_{m=1}^{t} \widetilde Q_{m,t}m^{-a} = O\!\left( t^{1-a} \right).
        \]

    \end{enumerate}

\end{lemma}

\paragraph{Proof of Lemma \ref{lemma:sum-approx-indm}.}

(i) Split the sum at $t/2$. For $m\le t/2$, the exponential bound gives, for some $c>0$,
\[
\sum_{m\le t/2}\widetilde Q_{m,t}m^{-a}
\le t\exp(-ct^{1-\widetilde\alpha}).
\]
For $m>t/2$, we have $m^{-a}\lesssim t^{-a}$ and
$t^{1-\widetilde\alpha}-m^{1-\widetilde\alpha}
\ge(1-\widetilde\alpha)t^{-\widetilde\alpha}(t-m)$. Hence
\[
\sum_{m>t/2}\widetilde Q_{m,t}m^{-a}
\lesssim t^{-a}\sum_{r=0}^{\infty}\exp(-crt^{-\widetilde\alpha})
=O(t^{\widetilde\alpha-a}).
\]
The first sum is smaller than any polynomial order, which proves (i).

(ii) Using the polynomial bound,
\[
    \sum_{m=1}^{t} \widetilde Q_{m,t}m^{-a} \le t^{-C} \sum_{m=1}^{t} m^{C-a}.
\]
Since $a<C+1$, $\sum_{m=1}^{t} m^{C-a} = O(t^{C-a+1})$,
and therefore
\[
    \sum_{m=1}^{t} \widetilde Q_{m,t}m^{-a} = O(t^{-C}t^{C-a+1}) = O(t^{1-a}).
\]
\qed

\begin{lemma}[Fourth-moment bound for scaled blocks]
    \label{lemma:B2}

 Under Assumptions~\ref{ass:data}(i) and \ref{ass:uniform}(i), (ii), let $\{k_t\}$ be predetermined and nondecreasing, with $k_t\asymp t^\nu$, and fix $t_0\ge1$ such that $\eta_t=\eta_0t^{-\alpha}$ and $C_L\eta_t\le1$ for $t\ge t_0$, where $\alpha\in(1/2,1)$ and $0<\nu<\alpha/2$.
Suppose that the deterministic vectors $B_{k_T}$ satisfy $\sup_T\|B_{k_T}\|_2<\infty$. Let $q_T$ be the number of blocks in the partition of $[t_0,T)$ constructed below. For the scaled block increments $\tilde\Psi_{T,j}^{(1)}$ defined in Eq.~\eqref{eq:B2-block-increment},
    \[
    \sum_{j=0}^{q_T-1}\mathbb{E}[|\tilde\Psi_{T,j}^{(1)}|^4]\to 0.
    \]
\end{lemma}

\paragraph{Proof of Lemma \ref{lemma:B2}.}
Let $B:=\sup_T\|B_{k_T}\|_2<\infty$, and write $E_{r,s}$ for zero-padding from $\mathbb{R}^{d+k_r}$ to $\mathbb{R}^{d+k_s}$, for $r\le s$. Such a fixed $t_0$ exists by Assumption~\ref{ass:uniform}(ii), as in Step~3 of the proof of Proposition~\ref{prop:incdim-risk}. In the terminal space, define $H_t:=I_{d+k_T}-\eta_tE_{t,T}A_{k_t}E_{t,T}^{\top}$ and $Q_{s,T}:=H_{T-1}\cdots H_s$, with $Q_{T,T}:=I_{d+k_T}$.

For sufficiently large $T$, set $n_T:=\lfloor T-pT^\alpha\log T\rfloor$, where $p>0$ is sufficiently large. Partition $[t_0,n_T)$ using successive doublings from $t_0$, with the final interior endpoint set to $n_T$, and partition $[n_T,T)$ into singleton blocks. Denote the resulting endpoints by $t_0=I_0<\cdots<I_{q_T}=T$.

For $I_j\le s<I_{j+1}$, set $K_{s,T}:=Q_{s+1,T}E_{s+1,T}$ and $\xi_s^{(j)}:=\xi_{k_{s+1}}(\theta_{k_{s+1}}^*;U_{s+1})$, where $\xi_k(\theta;U_t):=G_k(\theta;U_t)-\bar G_k(\theta)$. Define the scaled block increments by
\begin{equation}\label{eq:B2-block-increment}
\tilde\Psi_{T,j}^{(1)}:=T^{\alpha/2}\sum_{s=I_j}^{I_{j+1}-1}\eta_s B_{k_T}^{\top}K_{s,T}\xi_s^{(j)}.
\end{equation}

By Assumption~\ref{ass:data}(i) and independence of the initialization, the variables $\{\xi_s^{(j)}:I_j\le s<I_{j+1}\}$ are centered and independent conditional on $\mathcal F_{I_j}$. Set $M_{4,T}:=C_4B^4k_T^2$ and $M_{2,T}:=C_4^{1/2}B^2k_T$. The uniform fourth-moment bound at the deterministic targets in Assumption~\ref{ass:uniform}(ii) and conditional Cauchy--Schwarz give
\[
\mathbb{E}[\|B_{k_T}\|_2^r\|\xi_s^{(j)}\|_2^r\mid\mathcal{F}_{I_j}]\le M_{r,T},\qquad r\in\{2,4\}.
\]
Applying the fourth-moment formula conditionally on $\mathcal{F}_{I_j}$ and then taking expectations yields
\begin{align}
	\mathbb{E}[|\tilde\Psi_{T,j}^{(1)}|^4]
	&\le T^{2\alpha}\sum_{s=I_j}^{I_{j+1}-1}\eta_s^4\|K_{s,T}\|_{\operatorname{op}}^4M_{4,T}\notag\\
	&\quad+6T^{2\alpha}\sum_{I_j\le s_1<s_2<I_{j+1}}\eta_{s_1}^2\eta_{s_2}^2
	\|K_{s_1,T}\|_{\operatorname{op}}^2\|K_{s_2,T}\|_{\operatorname{op}}^2M_{2,T}^2.\label{eq:B2-fourth-expansion}
\end{align}

For $s\in[I_j,I_{j+1})$, $\eta_s\le\eta_0I_j^{-\alpha}$. Each $H_\ell$ contracts vectors supported on the first $d+k_\ell$ coordinates, and zero-padding preserves the Euclidean norm. Hence Assumption~\ref{ass:uniform}(i) gives
\begin{align*}
	\|K_{s,T}\|_{\operatorname{op}}
	&\le\prod_{\ell=s+1}^{T-1}(1-\psi\eta_\ell)
	\le\exp\!\left(-\psi\sum_{\ell=s+1}^{T-1}\eta_\ell\right)\\
	&\le\exp\!\left\{-\frac{\psi\eta_0}{1-\alpha}\bigl(T^{1-\alpha}-(s+1)^{1-\alpha}\bigr)\right\}.
\end{align*}
Using $s+1\le I_{j+1}$ in \eqref{eq:B2-fourth-expansion}, we obtain
\begin{align}
	\mathbb{E}[|\tilde\Psi_{T,j}^{(1)}|^4]
	&\lesssim T^{2\alpha}\exp\!\left\{-\frac{4\psi\eta_0}{1-\alpha}\bigl(T^{1-\alpha}-I_{j+1}^{1-\alpha}\bigr)\right\}I_j^{-4\alpha}\notag\\
	&\quad\times\left[M_{4,T}(I_{j+1}-I_j)+M_{2,T}^2(I_{j+1}-I_j)^2\right].\label{eq:B2-block-bound}
\end{align}
For the partition just constructed, write $\mathcal{J}_B:=\{j:I_{j+1}>n_T\}$ and $\mathcal{J}_I:=\{j:I_{j+1}\le n_T\}$.

\paragraph{Boundary region.}
For $j\in\mathcal{J}_B$, use $\|K_{s,T}\|_{\operatorname{op}}\le1$. These blocks are singletons, $I_j\asymp T$ uniformly for large $T$, and $|\mathcal{J}_B|\lesssim T^\alpha\log T$. Therefore,
\begin{align}
	\sum_{j\in\mathcal{J}_B}\mathbb{E}[|\tilde\Psi_{T,j}^{(1)}|^4]
	&\lesssim T^{2\alpha}\sum_{j\in\mathcal{J}_B}T^{-4\alpha}M_{4,T}\notag\\
	&\lesssim T^{-\alpha}k_T^2\log T
	=O(T^{-\alpha+2\nu}\log T)=o(1),\label{eq:B2-boundary}
\end{align}
where $\nu<\alpha/2$.

\paragraph{Interior region.}
For $j\in\mathcal{J}_I$, $T-I_{j+1}\ge pT^\alpha\log T$. The mean-value theorem gives
\[
T^{1-\alpha}-I_{j+1}^{1-\alpha}\ge(1-\alpha)T^{-\alpha}(T-I_{j+1})\ge(1-\alpha)p\log T,
\]
so the exponential factor in Eq.~\eqref{eq:B2-block-bound} is at most $T^{-4\psi\eta_0p}$. The interior block lengths satisfy $I_{j+1}-I_j\le I_j$, including the possibly shortened final block. Since their starting points are dyadic and $\alpha>1/2$, $\sum_{j\in\mathcal{J}_I}I_j^{2-4\alpha}\lesssim1$. It follows that
\begin{align}
	\sum_{j\in\mathcal{J}_I}\mathbb{E}[|\tilde\Psi_{T,j}^{(1)}|^4]
	&\lesssim T^{2\alpha-4\psi\eta_0p}k_T^2
	\sum_{j\in\mathcal{J}_I}\bigl(I_j^{1-4\alpha}+I_j^{2-4\alpha}\bigr)\notag\\
	&\lesssim T^{2\alpha-4\psi\eta_0p+2\nu}=o(1),\label{eq:B2-interior}
\end{align}
where it suffices to choose $p>(\alpha+\nu)/(2\psi\eta_0)$. Combining \eqref{eq:B2-boundary} and \eqref{eq:B2-interior} proves $\sum_{j=0}^{q_T-1}\mathbb{E}[|\tilde\Psi_{T,j}^{(1)}|^4]\to0$.
\qed

\medskip

\paragraph{\textbf{Proof of Theorem \ref{thm:incdim-clt}}.}
\paragraph{Step 1: Linearization of the functional.}
Proposition~\ref{prop:incdim-risk} gives $\|\theta_T-\theta_{k_T}^*\|_{d,k_T}=O_p(\sqrt{k_T}T^{-\alpha/2})$. Under Assumption~\ref{ass:functional}(ii)(b), this yields
\[
g_{k_T}(\theta_T)-g_{k_T}(\theta_{k_T}^*)
=B_{k_T}^\top(\theta_T-\theta_{k_T}^*)+o_p(T^{-\alpha/2}).
\]
Under Assumption~\ref{ass:functional}(ii)(a), the expansion requires a rate bound for the estimation errors of the finitely many linear functionals entering $g$.

\paragraph{Step 2: Decomposition and remainder bounds.}
Write $\Delta_t:=\theta_t-\theta_{k_t}^*$ and let $E_{r,s}$ denote zero-padding from $\mathbb R^{d+k_r}$ to $\mathbb R^{d+k_s}$ for $r\le s$. By Eq.~\eqref{eq:refined-decomp} and the affine population gradient under squared loss,
\begin{align*}
	\tilde\Delta_t+\eta_t\widetilde{\bar G}_{k_t}(\theta_t)
	&=\tilde\Delta_t+\eta_t\bigl[
	\widetilde{\bar G}_{k_t}(\theta_t)
	-\widetilde{\bar G}_{k_t}(\theta_{k_t}^*)\bigr]
	+\eta_t\widetilde{\bar G}_{k_t}(\theta_{k_t}^*)\\
	&=E_{t,t+1}(I_{d+k_t}-\eta_t A_{k_t})\Delta_t+R_{1,t},
\end{align*}
where $\tilde\Delta_t:=\tilde\theta_t-\tilde\theta_{k_t}^*$ and
$R_{1,t}:=\eta_t\widetilde{\bar G}_{k_t}(\theta_{k_t}^*)$ satisfies $\|R_{1,t}\|_{d,k_{t+1}}\le C_G\eta_t k_t^{-\varphi}$ by Assumption~\ref{ass:uniform}(iv).

Choose $t_0$ as in the proof of Proposition~\ref{prop:incdim-risk}, increasing it if necessary so that $C_L\eta_s\le1$ for $s\ge t_0$. To iterate the recursion, we now pad all vectors and matrices to the terminal dimension $d+k_T$. Define
\[
\widetilde A_{k_s}:=E_{s,T}A_{k_s}E_{s,T}^{\top},
\qquad H_s:=I_{d+k_T}-\eta_s\widetilde A_{k_s}.
\]
In the terminal space, Eq.~\eqref{eq:decomp-incdim} becomes
\[
E_{t+1,T}\Delta_{t+1}=H_t E_{t,T}\Delta_t+E_{t+1,T}\{R_{1,t}+J_{\theta,t}+\eta_t J_{G,t}+\eta_t\xi_t\}.
\]
Define $Q_{s,T}:=H_{T-1}\cdots H_s$, with $Q_{T,T}:=I_{d+k_T}$. Iterating gives
\[
\Delta_T=\Psi_T+R_T,
\qquad
\Psi_T:=\sum_{t=t_0}^{T-1}\eta_tQ_{t+1,T}E_{t+1,T}\xi_t,
\]
where $\xi_t$ is defined after Eq.~\eqref{eq:refined-decomp} and
\begin{align*}
R_T&:=Q_{t_0,T}E_{t_0,T}\Delta_{t_0}+R_{T,1}+R_{T,\mathrm{Jump}},\\*
R_{T,1}&:=\sum_{t=t_0}^{T-1}Q_{t+1,T}E_{t+1,T}R_{1,t},\\*
R_{T,\mathrm{Jump}}&:=\sum_{t=t_0}^{T-1}Q_{t+1,T}E_{t+1,T}(J_{\theta,t}+\eta_tJ_{G,t}).
\end{align*}

We show that
$T^{\alpha/2}B_{k_T}^{\top}R_T=o_p(1)$.
By Assumption~\ref{ass:uniform}(i), the prediction and Euclidean norms are uniformly equivalent. Each $H_\ell$ contracts vectors supported on the first $d+k_\ell$ coordinates. Since $k_\ell$ is nondecreasing, for $t_0\le s+1\le T$ we have
\[
\|Q_{s+1,T}E_{s+1,T}\|_{\operatorname{op}}
\le\prod_{\ell=s+1}^{T-1}(1-\psi\eta_\ell)
\le\exp\!\left(-\psi\sum_{\ell=s+1}^{T-1}\eta_\ell\right).
\]

By the bound on $\|Q_{t+1,T}E_{t+1,T}\|_{\operatorname{op}}$, norm equivalence and Assumption~\ref{ass:uniform}(iv),
\[
\|R_{T,1}\|_{d,k_T}
\lesssim\sum_{t=t_0}^{T-1}\eta_tk_t^{-\varphi}
\exp\!\left(-\psi\sum_{\ell=t+1}^{T-1}\eta_\ell\right).
\]
For $\alpha\in(1/2,1)$, Lemma~\ref{lemma:sum-approx-indm}(i) gives
$O(T^{-\nu\varphi})=o(T^{-\alpha/2})$ because $2\nu\varphi>\alpha$.
For $\alpha=1$, writing $c:=\psi\eta_0$, the bound is
$O(T^{-\min(c,\nu\varphi)}\log T)$, and is $o(T^{-1/2})$ provided
$c>1/2$ and $\nu\varphi>1/2$.
The proof of Proposition~\ref{prop:incdim-risk} gives $\mathbb{E}[\|\Delta_{t_0}\|_2^2]<\infty$. Boundedness of $B_{k_T}$ and the same product bound imply
\[
T^\alpha\mathbb{E}\!\left[\left|B_{k_T}^{\top}Q_{t_0,T}E_{t_0,T}\Delta_{t_0}\right|^2\right]
\lesssim T^\alpha\exp\!\left(-2\psi\sum_{s=t_0}^{T-1}\eta_s\right)\mathbb{E}[\|\Delta_{t_0}\|_2^2]=o(1).
\]
For $\alpha<1$, the bound decays faster than any power of $T^{-1}$; for $\alpha=1$, the bound is $O(T^{1-2\psi\eta_0})=o(1)$ because $\psi\eta_0>1/2$.

For the jump terms, write $R_{T,\mathrm{Jump}}=R_{T,\theta}+R_{T,G}$, where
\[
R_{T,\theta}:=\sum_{t=t_0}^{T-1}Q_{t+1,T}E_{t+1,T}J_{\theta,t},\qquad R_{T,G}:=\sum_{t=t_0}^{T-1}\eta_tQ_{t+1,T}E_{t+1,T}J_{G,t}.
\]
To bound the target jumps, set $Z_{t_0}:=0\in\mathbb{R}^{d+k_{t_0}}$ and define $Z_{t+1}:=E_{t,t+1}(I_{d+k_t}-\eta_t A_{k_t})Z_t+J_{\theta,t}$. Then
\begin{align*}
	\|Z_{t+1}\|_2^2&=\|(I_{d+k_t}-\eta_t A_{k_t})Z_t\|_2^2+\sum_{j=k_t+1}^{k_{t+1}}c_j^2\\
	&\le(1-\psi\eta_t)^2\|Z_t\|_2^2+\sum_{j=k_t+1}^{k_{t+1}}c_j^2.
\end{align*}
By construction, $Z_T=R_{T,\theta}$. The norm identity holds because the newly introduced target coefficients are orthogonal to the zero-padded contracted vector at that step.
The small-step condition in Assumption~\ref{ass:uniform}(ii) gives $k_tt^{-\alpha}\to0$, since $k_t\le\zeta_0(k_{t+1})^2$. Thus Proposition~\ref{prop:incdim-risk} bounds the path risks uniformly. Let $\iota_t:=\mathbf 1\{k_{t+1}>k_t\}$. The bound on $\|J_{G,t}\|_2^2$ in Step~1 of the proof of Proposition~\ref{prop:incdim-risk} and Bessel's inequality then give $\mathbb{E}[\|J_{G,t}\|_2]\le C\iota_t$. Hence
\[
\mathbb{E}[\|R_{T,G}\|_2]\le C\sum_{t=t_0}^{T-1}\eta_t\|Q_{t+1,T}E_{t+1,T}\|_{\operatorname{op}}\iota_t.
\]

For $\alpha\in(1/2,1)$, split the accumulated sums at $\lfloor T/2\rfloor$. Iterating the squared-norm recursion for $Z_t$ and summing coefficient squares over distinct dimension increases give
\begin{align*}
	\|R_{T,\theta}\|_2^2
	&\lesssim e^{-c_0T^{1-\alpha}}+k_{\lfloor T/2\rfloor}^{-2\varphi}\\
	&=O(T^{-2\nu\varphi})=o(T^{-\alpha}).
\end{align*}
For $R_{T,G}$, the same split at $\lfloor T/2\rfloor$ gives
\begin{align*}
	\mathbb{E}[\|R_{T,G}\|_2]
	&\lesssim T e^{-c_0T^{1-\alpha}}+T^{\nu-\alpha}\\
	&=o(T^{-\alpha/2}),
\end{align*}
where $c_0>0$, $\nu\varphi>\alpha/2$, and $\nu<\alpha/2$; the number of jumps is at most $k_T=O(T^\nu)$.

For $\alpha=1$, let $c:=\psi\eta_0>1/2$ and let $\tau_m$ be the update time at which sieve coordinate $m$ is first introduced. Coordinates introduced together have the same $\tau_m$. Thus, for $k_{t_0}<m\le k_T$, we have $k_{\tau_m}<m\le k_{\tau_m+1}$, so $\tau_m+1\asymp m^{1/\nu}$ by $k_t\asymp t^\nu$. The term $c_m^2$ enters the bound for $\|Z_{t+1}\|_2^2$ at $t=\tau_m$, so the first contraction factor applies at $\tau_m+1$. Iterating the bound and using Eq.~\eqref{eq:coef_decay}, we obtain
\begin{align*}
	\|R_{T,\theta}\|_2^2
	&\le\sum_{m=k_{t_0}+1}^{k_T}c_m^2\prod_{\ell=\tau_m+1}^{T-1}(1-\psi\eta_\ell)^2\\*
	&\lesssim T^{-2c}\sum_{m=k_{t_0}+1}^{k_T}(\tau_m+1)^{2c}c_m^2\\*
	&\lesssim T^{-2c}\left[1+\sum_{m=1}^{k_T}m^{2c/\nu}c_m^2\right]\\*
	&\lesssim T^{-2c}\left[1+\sum_{m=1}^{k_T}m^{2c/\nu-2\varphi-1}\right]
	\lesssim T^{-2\min\{c,\nu\varphi\}}\log T=o(T^{-1}).
\end{align*}
For $R_{T,G}$, each update with $\iota_t=1$ has weight bounded by a constant times $T^{-c}t^{c-1}$. Counting this weight once for each coordinate added at that update gives an upper bound. Thus
\begin{align*}
	\mathbb{E}[\|R_{T,G}\|_2]
	&\lesssim T^{-c}\sum_{m=k_{t_0}+1}^{k_T}(\tau_m+1)^{c-1}\\*
	&\lesssim T^{-c}\left[1+\sum_{m=1}^{k_T}m^{(c-1)/\nu}\right]\\*
	&\lesssim T^{-\min\{c,1-\nu\}}\log T=o(T^{-1/2}),
\end{align*}
where finite initial terms are included in the constants, $\nu\varphi>1/2$, and $\nu<1/2$. By Markov's inequality, $R_{T,G}=o_p(T^{-\alpha/2})$. Combining the bounds on $R_{T,\theta}$, $R_{T,G}$, $R_{T,1}$ and the initial term gives $T^{\alpha/2}B_{k_T}^{\top}R_T=o_p(1)$ since $\sup_T\|B_{k_T}\|_2<\infty$.

\paragraph{Step 3: Gradient noise at the sieve projection targets.}

By the preceding decomposition and remainder bounds,
\begin{align}
	T^{\alpha/2}B_{k_T}^{\top}(\theta_T-\theta_{k_T}^*)
	=T^{\alpha/2}B_{k_T}^{\top}\Psi_T+o_p(1). \label{eq:padded-bahadur}
\end{align}
Write
$K_{t,T}:=Q_{t+1,T}E_{t+1,T}$ and recall that $\xi_t:=G_{k_{t+1}}(\tilde\theta_t;U_{t+1})
-\bar G_{k_{t+1}}(\tilde\theta_t)$.
We work with the projected increments $\tilde\Psi_{T,t}:=T^{\alpha/2}\eta_t
B_{k_T}^{\top}K_{t,T}\xi_t$ for $t=t_0,\ldots,T-1$. Then
\begin{align}
	T^{\alpha/2}B_{k_T}^{\top}\Psi_T
	=\sum_{t=t_0}^{T-1}\tilde\Psi_{T,t}.
\end{align}
Since $\mathbb{E}[\xi_t\mid\mathcal F_t]=0$ and the dimension path is predetermined,
$\{\tilde\Psi_{T,t},\mathcal F_{t+1}\}_{t=t_0}^{T-1}$
is a martingale difference array.

To verify the martingale CLT conditions, we evaluate the gradient noise at the deterministic sieve target $\theta_{k_{t+1}}^*$ in place of $\tilde\theta_t$ at each update. For $\alpha\in(1/2,1)$, use the partition $t_0=I_0<\cdots<I_{q_T}=T$ from Lemma~\ref{lemma:B2}.
For $\alpha=1$, use singleton blocks throughout, so $I_j=t_0+j$ and $q_T=T-t_0$.

For either partition, we use the notation of Lemma~\ref{lemma:B2} and write $\xi_t^{(j)}:=\xi_{k_{t+1}}(\theta_{k_{t+1}}^*;U_{t+1})$ for $I_j\le t<I_{j+1}$.
The scaled block increment is
\[
\tilde\Psi_{T,j}^{(1)}
:=T^{\alpha/2}\sum_{t=I_j}^{I_{j+1}-1}
\eta_t B_{k_T}^{\top}K_{t,T}\xi_t^{(j)}.
\]
Then
\begin{align}
	\sum_{t=t_0}^{T-1}\tilde\Psi_{T,t}
	=\sum_{j=0}^{q_T-1}\tilde\Psi_{T,j}^{(1)}
	+\underbrace{T^{\alpha/2}\sum_{j=0}^{q_T-1}
		\sum_{t=I_j}^{I_{j+1}-1}
		\eta_t B_{k_T}^{\top}K_{t,T}
		(\xi_t-\xi_t^{(j)})}_{R_{T,\mathrm{block}}}. \label{eq:thm.tilde.Psi(1)}
\end{align}

To bound $R_{T,\mathrm{block}}$, write $\Phi:=\Phi^{k_{t+1}}(w_{t+1})$. Under squared loss,
\[
\xi_t-\xi_t^{(j)}=-(\Phi\Phi^\top-A_{k_{t+1}})(\widetilde\theta_t-\theta_{k_{t+1}}^*).
\]
Proposition~\ref{prop:incdim-risk} gives $\mathbb{E}[\|\Delta_t\|_{d,k_t}^2]=O(k_t\eta_t)$. To bound $R_{T,\mathrm{block}}$ in Eq.~\eqref{eq:thm.tilde.Psi(1)}, we show that the second moment of $\widetilde\theta_t-\theta_{k_{t+1}}^*$ in any unit direction is $O(\eta_t)$. Following \citet[Supplement, Sections D.2 and D.4]{zhang2022sieve}, we isolate the component of $\Delta_t$ driven by the regression errors. Set $e_{t_0}:=0$ and define
\[
e_{t+1}=(I-\eta_t\Phi\Phi^\top)E_{t,t+1}e_t
+\eta_t\varepsilon_{t+1}\Phi.
\]
The remaining component $\Delta_t-e_t$ contains the initialization, sieve residuals and target jumps. By $\mathbb{E}[\varepsilon_{t+1}\mid w_{t+1}]=0$ and Assumption~\ref{ass:uniform}(v),
$\mathbb{E}[\varepsilon_{t+1}^2\Phi\Phi^\top]\preceq\Omega_{k_{t+1}}\preceq C_\Omega I$.
The cross terms vanish by the conditional mean restriction. By Assumption~\ref{ass:data}(i), $e_t$ is independent of $\Phi$. Since zero-padding preserves the Euclidean norm, $\mathbb E[E_{t,t+1}e_te_t^\top E_{t,t+1}^\top\mid\Phi]\preceq\|\mathbb E[e_te_t^\top]\|_{\operatorname{op}} I$. Moreover,
\[
\mathbb{E}[(I-\eta_t\Phi\Phi^\top)^2]
\preceq I-\eta_t\{2-\eta_t\zeta_0(k_{t+1})^2\}A_{k_{t+1}}.
\]
Choose $a\in(0,2\psi)$, with $a\eta_0>1$ when $\alpha=1$, as in the risk proof. Assumption~\ref{ass:uniform}(i), (ii) and the preceding inequality give, for sufficiently large $t$,
\[
\|\mathbb{E}[e_{t+1}e_{t+1}^\top]\|_{\operatorname{op}}
\le(1-a\eta_t)\|\mathbb{E}[e_te_t^\top]\|_{\operatorname{op}}+C_\Omega\eta_t^2.
\]
Iterating this scalar recursion and applying Lemma~\ref{lemma:sum-approx-indm} yields
\begin{equation}\label{eq:padded-noise-second-moment}
\mathbb{E}[e_te_t^\top]\preceq C\eta_tI.
\end{equation}

Subtracting the recursion for $e_t$ from the update in Step~2 of the proof of Proposition~\ref{prop:incdim-risk} gives
\[
\Delta_{t+1}-e_{t+1}=(I-\eta_t\Phi\Phi^\top)\{E_{t,t+1}(\Delta_t-e_t)+J_{\theta,t}\}+\eta_t\Phi r_{k_{t+1}}^*(v_{t+1}).
\]
Here $k_{t+1}^{-2\varphi}=o(\eta_t)$, so Eq.~\eqref{eq:sieve_rate} and Assumption~\ref{ass:uniform}(ii) give
\[
\mathbb{E}[r_{k_{t+1}}^*(v_{t+1})^2\|\Phi\|_2^2]
\le\zeta_0(k_{t+1})^2\|r_{k_{t+1}}^*\|_{L_2(P_v)}^2=o(1).
\]
The mean of $\Phi r_{k_{t+1}}^*(v_{t+1})$ is $\bar G_{k_{t+1}}(\theta_{k_{t+1}}^*)$, whose squared norm is $O(k_{t+1}^{-2\varphi})$ by Assumption~\ref{ass:uniform}(i), (iv).
As in Step~3 of the proof of Proposition~\ref{prop:incdim-risk}, expand the conditional squared norm and apply Young's inequality with $a<a'<2\psi$ and parameter $2\psi-a'$. This gives
\begin{align*}
\mathbb E_t[\|\Delta_{t+1}-e_{t+1}\|_2^2]
&\le (1-a'\eta_t+2C_L\eta_t^2\zeta_0(k_{t+1})^2)
\|E_{t,t+1}(\Delta_t-e_t)+J_{\theta,t}\|_2^2\\*
&\quad+C\eta_t\|\bar G_{k_{t+1}}(\theta_{k_{t+1}}^*)\|_2^2
+2\eta_t^2\mathbb{E}[r_{k_{t+1}}^*(v_{t+1})^2\|\Phi\|_2^2].
\end{align*}
By Assumption~\ref{ass:uniform}(ii), $2C_L\eta_t\zeta_0(k_{t+1})^2\le a'-a$ for all sufficiently large $t$. The last two terms are $O(\eta_t k_{t+1}^{-2\varphi})+o(\eta_t^2)=o(\eta_t^2)$. Taking expectations and using the orthogonality of the old and new coordinates gives
\[
\mathbb{E}[\|\Delta_{t+1}-e_{t+1}\|_2^2]\le(1-a\eta_t)\mathbb{E}[\|\Delta_t-e_t\|_2^2]+C\sum_{m=k_t+1}^{k_{t+1}}c_m^2+o(\eta_t^2).
\]
For any $\epsilon>0$, the $o(\eta_s^2)$ terms are bounded in absolute value by $\epsilon\eta_s^2$ beyond a fixed index. On iteration, the product bound gives $o(\eta_t)$ for the initial terms and Lemma~\ref{lemma:sum-approx-indm} gives $O(\epsilon\eta_t)$ for the rest, so the total is $o(\eta_t)$. For $\alpha<1$, splitting the jump sum at $\lfloor t/2\rfloor$ as in Step~4 of the proof of Proposition~\ref{prop:incdim-risk} gives $o(\eta_t)$ because $\sum_{m>k_{\lfloor t/2\rfloor}}c_m^2=O(t^{-2\nu\varphi})=o(t^{-\alpha})$.

For $\alpha=1$, put $r:=a\eta_0>1$. Coordinate $m$ enters at update $\tau_m$, with $\tau_m+1\asymp m^{1/\nu}$ by Step~2. The product bound in Step~4 of the proof of Proposition~\ref{prop:incdim-risk} and Eq.~\eqref{eq:coef_decay} give
\begin{align*}
\sum_{s=t_0}^{t-1}\left\{\prod_{\ell=s+1}^{t-1}(1-a\eta_\ell)\right\}
\sum_{m=k_s+1}^{k_{s+1}}c_m^2
&\lesssim t^{-r}\sum_{m=k_{t_0}+1}^{k_t}(\tau_m+1)^r c_m^2\\*
&\lesssim t^{-r}\sum_{m=1}^{k_t}m^{r/\nu-2\varphi-1}\\*
&\lesssim t^{-\min\{r,2\nu\varphi\}}\log t=o(t^{-1}),
\end{align*}
since $2\nu\varphi>1$. The initial term is also $o(\eta_t)$, using $a\eta_0>1$ when $\alpha=1$. Hence $\mathbb{E}[\|\Delta_t-e_t\|_2^2]=o(\eta_t)$.

At the next sieve dimension,
\[
\widetilde\theta_t-\theta_{k_{t+1}}^*
=E_{t,t+1}e_t+\{E_{t,t+1}(\Delta_t-e_t)+J_{\theta,t}\}.
\]
The second term has mean squared norm $\mathbb{E}[\|\Delta_t-e_t\|_2^2]+\sum_{m=k_t+1}^{k_{t+1}}c_m^2=o(\eta_t)$ by orthogonality and the tail bound $\sum_{m>k_t}c_m^2=O(k_t^{-2\varphi})=o(\eta_t)$ from Eq.~\eqref{eq:sieve_rate}. Together with Eq.~\eqref{eq:padded-noise-second-moment}, this gives
\begin{equation}\label{eq:padded-iterate-second-moment}
\mathbb{E}[(\widetilde\theta_t-\theta_{k_{t+1}}^*)(\widetilde\theta_t-\theta_{k_{t+1}}^*)^\top]\preceq C\eta_t I.
\end{equation}
Since $U_{t+1}$ is independent of $\mathcal F_t$, we can condition on $\Phi$ and apply this bound in the direction $(\Phi\Phi^\top-A_{k_{t+1}})u$. Taking $u:=K_{t,T}^\top B_{k_T}$ and using Eq.~\eqref{eq:gradient-ms} and Assumption~\ref{ass:uniform}(i), we obtain
\begin{align*}
\mathbb{E}[|B_{k_T}^\top K_{t,T}(\xi_t-\xi_t^{(j)})|^2]
&\le C\eta_t\mathbb{E}[\|(\Phi\Phi^\top-A_{k_{t+1}})u\|_2^2]\\*
&\le C\eta_t\zeta_0(k_{t+1})^2\|K_{t,T}^\top B_{k_T}\|_2^2.
\end{align*}
Since both $\xi_t$ and $\xi_t^{(j)}$ have conditional mean zero given $\mathcal F_t$, martingale orthogonality gives
\[
\mathbb{E}[|R_{T,\mathrm{block}}|^2]
\le CT^\alpha\sum_{t=t_0}^{T-1}\eta_t^2\|K_{t,T}\|_{\operatorname{op}}^2
\eta_t\zeta_0(k_{t+1})^2=o(1).
\]
Indeed, the product bound and Lemma~\ref{lemma:sum-approx-indm} give $T^\alpha\sum_{t=t_0}^{T-1}\eta_t^2\|K_{t,T}\|_{\operatorname{op}}^2=O(1)$, with the contribution of any fixed number of initial updates tending to zero. For $\alpha=1$, both bounds use $2\psi\eta_0>1$. The last step now follows from $\eta_t\zeta_0(k_{t+1})^2\to0$ in Assumption~\ref{ass:uniform}(ii). Hence $R_{T,\mathrm{block}}=o_p(1)$.

Thus it suffices to prove a martingale CLT for $\sum_j\tilde\Psi_{T,j}^{(1)}$ in both cases.
\paragraph{Step 4: Conditional variance and Lindeberg condition.}

The targets are deterministic, and the observations within each block are independent of $\mathcal F_{I_j}$ and of one another. Hence $\mathbb{E}[\xi_t^{(j)}\mid\mathcal F_{I_j}]=0$, and $\mathbb{E}[\tilde\Psi_{T,j}^{(1)}\mid\mathcal F_{I_j}]=0$.
Therefore
$\{\tilde\Psi_{T,j}^{(1)},\mathcal F_{I_{j+1}}\}_{j=0}^{q_T-1}$
is a martingale difference array.

\paragraph{Conditional variance.}
Recall that $\Omega_k(\theta):=\mathbb{E}[\xi_k(\theta;U_t)\xi_k(\theta;U_t)^\top]$ and $\Omega_k:=\Omega_k(\theta_k^*)$. Thus the predictable variance satisfies
\begin{align*}
	V_T&:=\sum_{j=0}^{q_T-1}\mathbb{E}\!\left[(\tilde\Psi_{T,j}^{(1)})^2\,\middle|\,\mathcal{F}_{I_j}\right]\\*
	&=T^\alpha\sum_{j=0}^{q_T-1}\sum_{t=I_j}^{I_{j+1}-1}\eta_t^2
	B_{k_T}^\top K_{t,T}\Omega_{k_{t+1}}K_{t,T}^\top B_{k_T}\\*
	&=T^\alpha\sum_{t=t_0}^{T-1}\eta_t^2
	B_{k_T}^\top K_{t,T}\Omega_{k_{t+1}}K_{t,T}^\top B_{k_T}.
\end{align*}

We first compare $K_{t,T}$ with the product obtained by using $A_{k_T}$ at every step after update $t$, keeping $\Omega_{k_{t+1}}$ unchanged in $V_T$. Define $\overline Q_{s,T}:=(I_{d+k_T}-\eta_{T-1}A_{k_T})\cdots(I_{d+k_T}-\eta_sA_{k_T})$, with $\overline Q_{T,T}:=I_{d+k_T}$, and put $\tau_{t,T}:=\sum_{\ell=t+1}^{T-1}\eta_\ell$. For $s\ge t+1$, the input to $H_s$ in $K_{t,T}$ is supported on the first $d+k_s$ coordinates since $k_s$ is nondecreasing. Thus, with $\widehat A_{k_s,k_T}$ from Step~5 of the proof of Theorem~\ref{thm:inference},
\[
H_sE_{s,T}=(I_{d+k_T}-\eta_s\widehat A_{k_s,k_T})E_{s,T}.
\]
By Assumption~\ref{ass:uniform}(i) and $C_L\eta_s\le1$, both $I-\eta_s\widehat A_{k_s,k_T}$ and $I-\eta_s A_{k_T}$ have operator norm at most $1-\psi\eta_s$. Replacing one factor at a time as in Eq.~\eqref{eq:tail-propagation} and using $k_s\ge k_{t+1}$, we obtain
\begin{align*}
\|K_{t,T}-\overline Q_{t+1,T}E_{t+1,T}\|_{\operatorname{op}}
&\le\sum_{s=t+1}^{T-1}\eta_s e^{-\psi(\tau_{t,T}-\eta_s)}\|\widehat A_{k_s,k_T}-A_{k_T}\|_{\operatorname{op}}\\*
&\le C\tau_{t,T}e^{-\psi\tau_{t,T}}\left(\sum_{j>k_{t+1}}\|h_j\|_2^2\right)^{1/2}.
\end{align*}
For $\alpha<1$, $(1+\tau_{t,T}^2)e^{-2\psi\tau_{t,T}}\le C e^{-\psi\tau_{t,T}}$, so Lemma~\ref{lemma:sum-approx-indm}(i) with $a=2\alpha$ gives
\[
T^\alpha\sum_{t=t_0}^{T-1}\eta_t^2(1+\tau_{t,T}^2)e^{-2\psi\tau_{t,T}}=O(1).
\]
The contribution of any fixed number of initial updates tends to zero by exponential decay. When $\alpha=1$, these bounds follow from $2\psi\eta_0>1$ and the integrability of $x^{2\psi\eta_0-2}(1+\log^2 x)$ near zero. Since $\sum_{j>k_{t+1}}\|h_j\|_2^2\to0$ by Bessel's inequality and $\|\Omega_{k_{t+1}}\|_{\operatorname{op}}\le C_\Omega$ by Assumption~\ref{ass:uniform}(v), we obtain
\[
V_T=T^\alpha\sum_{t=t_0}^{T-1}\eta_t^2 B_{k_T}^\top\overline Q_{t+1,T}E_{t+1,T}\Omega_{k_{t+1}}E_{t+1,T}^\top\overline Q_{t+1,T}^\top B_{k_T}+o(1).
\]

For each $t$, we next compare $E_{t+1,T}\Omega_{k_{t+1}}E_{t+1,T}^\top$ and $\Omega_{k_T}$ in the direction $v:=\overline Q_{t+1,T}^\top B_{k_T}$. Set $D_k:=\operatorname{Cov}(\Phi^k(w_t)r_k^*(v_t),\Phi^k(w_t)r_k^*(v_t))$. Under squared loss,
\[
\Omega_k=\mathbb{E}[\varepsilon_t^2\Phi^k(w_t)\Phi^k(w_t)^\top]+D_k,
\qquad
\|D_k\|_{\operatorname{op}}\le\zeta_0(k)^2\|r_k^*\|_{L_2(P_v)}^2.
\]
By the bound on $\zeta_0(k_{t+1})^2\|r_{k_{t+1}}^*\|_{L_2(P_v)}^2$ in Step~3, $\|D_{k_{t+1}}\|_{\operatorname{op}}\to0$ as $t\to\infty$ and $\|D_{k_T}\|_{\operatorname{op}}\to0$ as $T\to\infty$. By nesting, $\Phi^{k_{t+1}}(w_t)=E_{t+1,T}^\top\Phi^{k_T}(w_t)$. Thus the noise variance at dimension $k_{t+1}$ uses only the first $d+k_{t+1}$ coordinates of $v$. Cauchy--Schwarz and Assumption~\ref{ass:uniform}(v) give
\begin{align*}
&\left|v^\top E_{t+1,T}\Omega_{k_{t+1}}E_{t+1,T}^\top v-v^\top\Omega_{k_T}v\right|\\*
&\quad\le C\|v\|_2\|(I-E_{t+1,T}E_{t+1,T}^\top)v\|_2
+(\|D_{k_{t+1}}\|_{\operatorname{op}}+\|D_{k_T}\|_{\operatorname{op}})\|v\|_2^2.
\end{align*}
Applying the bound in Eq.~\eqref{eq:tail-propagation} to $\overline Q$ with $m=k_{t+1}$ gives
\[
\|(I-E_{t+1,T}E_{t+1,T}^\top)v\|_2
\le Ce^{-\psi\tau_{t,T}}\left\{\|(I-E_{t+1,T}E_{t+1,T}^\top)B_{k_T}\|_2+
\tau_{t,T}\left(\sum_{j>k_{t+1}}\|h_j\|_2^2\right)^{1/2}\right\}.
\]
By Eq.~\eqref{eq:derivative-tail} and $k_{t+1}\to\infty$,
\[
\sup_{T>t}\|(I-E_{t+1,T}E_{t+1,T}^\top)B_{k_T}\|_2^2
=\sup_{T>t}\sum_{j=k_{t+1}+1}^{k_T}B_{k_T,d+j}^2\to0.
\] Since $\|v\|_2\le Ce^{-\psi\tau_{t,T}}$, Bessel's inequality and the preceding weight bound imply that the weighted sum of the covariance differences is $o(1)$. Thus
\begin{align*}
V_T
&=T^\alpha\sum_{t=t_0}^{T-1}\eta_t^2
B_{k_T}^\top\overline Q_{t+1,T}\Omega_{k_T}\overline Q_{t+1,T}^\top B_{k_T}+o(1)\\*
&=B_{k_T}^\top\Sigma_{k_T}B_{k_T}+o(1).
\end{align*}

For the last equality, apply the covariance calculation in Step~5 of the proof of Theorem~\ref{thm:inference} to $\overline Q_{t+1,T}$ with the present step sizes $\eta_t=\eta_0t^{-\alpha}$, $t\ge t_0$. The approximation is uniform in $k_T$ by the eigenvalue and covariance bounds. For $\alpha<1$, the change of scale $u=\eta_0(T-1-t)T^{-\alpha}$ and the exponential tail bound give Eq.~\eqref{eq:Sigma_alpha_lt_1_full}.

For $\alpha=1$, recall $c:=\psi\eta_0>1/2$. For each fixed $\epsilon\in(0,1)$, the same Riemann-sum calculation applies on $\epsilon T\le t<T$. The omitted indices satisfy, for all sufficiently large $T$,
\[
T\sum_{t=t_0}^{\lfloor\epsilon T\rfloor}\eta_t^2
\|\overline Q_{t+1,T}\|_{\operatorname{op}}^2
\lesssim T^{1-2c}\sum_{t=t_0}^{\lfloor\epsilon T\rfloor}t^{2c-2}
\lesssim\epsilon^{2c-1}.
\]
The corresponding integral over $(0,\epsilon)$ has the same bound. Letting $T\to\infty$ and then $\epsilon\downarrow0$, and using $u=\eta_0\log(T/t)$, gives Eq.~\eqref{eq:Sigma_alpha_eq_1_full} under $c>1/2$.

\paragraph{Lindeberg condition.}
For any $\varepsilon>0$, define the conditional Lindeberg sum
\[
L_T(\varepsilon):=\sum_{j=0}^{q_T-1}
\mathbb{E}\!\left[
|\tilde\Psi_{T,j}^{(1)}|^2
\mathbf{1}\{|\tilde\Psi_{T,j}^{(1)}|>\varepsilon\}
\,\middle|\,\mathcal F_{I_j}
\right].
\]
For $\alpha\in(1/2,1)$, Lemma~\ref{lemma:B2} applies to the partition in Step~3 by Assumptions~\ref{ass:data}(i) and~\ref{ass:uniform}(i)--(ii) and $\nu<\alpha/2$. Thus
\[
\sum_{j=0}^{q_T-1}\mathbb{E}[|\tilde\Psi_{T,j}^{(1)}|^4]\to 0.
\]

For $\alpha=1$, all blocks are singletons. Write $c:=\psi\eta_0>1/2$. Since
$\|K_{t,T}\|_{\operatorname{op}}\lesssim(t/T)^c$,
the same fourth-moment condition gives
\begin{align*}
	\sum_{j=0}^{q_T-1}\mathbb{E}[|\tilde\Psi_{T,j}^{(1)}|^4]
	&\lesssim T^2\sum_{t=t_0}^{T-1}
	\eta_t^4(t/T)^{4c}k_{t+1}^2\\*
	&\lesssim T^{2-4c}\sum_{t=t_0}^{T-1}t^{4c-4+2\nu}\\*
 &\lesssim (T^{-1+2\nu}+T^{2-4c})\log T=o(1).
\end{align*}
The last step uses
$c>1/2$ and $\nu<1/2$.

In either case,
\[
\mathbb{E}[L_T(\varepsilon)]
\le\varepsilon^{-2}
\sum_{j=0}^{q_T-1}\mathbb{E}[|\tilde\Psi_{T,j}^{(1)}|^4]
=o(1).
\]
Since $L_T(\varepsilon)\ge0$, Markov's inequality gives
$L_T(\varepsilon)\xrightarrow{p}0$.

\paragraph{Step 5: Asymptotic normality of the functional.}

By Step~4, the block martingale difference array $\{\tilde{\Psi}_{T,j}^{(1)},\mathcal{F}_{I_{j+1}}\}_{j=0}^{q_T-1}$
satisfies
$V_T = B_{k_T}^\top \Sigma_{k_T} B_{k_T} +o(1)$
and the conditional Lindeberg condition. Let
$\sigma_T^2:=B_{k_T}^{\top}\Sigma_{k_T}B_{k_T}$.
Since $\liminf_T\sigma_T^2>0$, the normalized block array has predictable variance
$V_T/\sigma_T^2\xrightarrow{p}1$ and also satisfies the conditional Lindeberg condition. Hence, by the martingale central limit theorem,
\[
    \Big( B_{k_T}^\top \Sigma_{k_T} B_{k_T} \Big)^{-1/2} \sum_{j=0}^{q_T-1} \tilde{\Psi}_{T,j}^{(1)} \rightsquigarrow N(0,1).
\]

Since $R_{T,\mathrm{block}}=o_p(1)$, combining the block CLT with \eqref{eq:padded-bahadur}--\eqref{eq:thm.tilde.Psi(1)} and applying Slutsky's theorem gives
\[
    \Big( B_{k_T}^\top \Sigma_{k_T} B_{k_T} \Big)^{-1/2} T^{\alpha/2} B_{k_T}^\top (\theta_T-\theta_{k_T}^*) \rightsquigarrow N(0,1).
\]

Under Assumption~\ref{ass:functional}(ii)(a), write $g_k(\theta)=H(C_k^\top\theta)$ locally as in the proof of Theorem~\ref{thm:inference}. The remainder bounds in Steps 2 and 3 hold with each column of $C_{k_T}$ in place of $B_{k_T}$ because $\sup_k\|C_k\|_{\operatorname{op}}<\infty$. With the same substitution in $V_T$, Assumption~\ref{ass:uniform}(v) and Step~4 give $V_T\lesssim T^\alpha\sum_{t=t_0}^{T-1}\eta_t^2\|K_{t,T}\|_{\operatorname{op}}^2=O(1)$. Hence $T^{\alpha/2}C_{k_T}^\top\Delta_T=O_p(1)$. Proposition~\ref{prop:incdim-risk}, Assumption~\ref{ass:uniform}(i) and Eq.~\eqref{eq:sieve_rate} ensure that the local representation applies at $\theta_T$ and $\theta_{k_T}^*$ with probability tending to one. The first-order expansion of $H$ under part (ii)(a), or Step 1 under part (ii)(b), gives
\[
g_{k_T}(\theta_T)-g_{k_T}(\theta_{k_T}^*)
=B_{k_T}^{\top}(\theta_T-\theta_{k_T}^*)
+o_p(T^{-\alpha/2}).
\]
Since $\liminf_T\sigma_T^2>0$, Slutsky's theorem yields
\[
\sigma_T^{-1}T^{\alpha/2}
[g_{k_T}(\theta_T)-g_{k_T}(\theta_{k_T}^*)]
\rightsquigarrow N(0,1).
\]
Since $k_T^{-\varphi}=o(T^{-\alpha/2})$, the Hadamard expansion following Assumption~\ref{ass:functional} and Slutsky's theorem give the same normalized limit with structural centering.
\qed

\subsection*{Proof of Proposition~\ref{prop:padded-bootstrap-risk}}
Use the joint filtration $\mathcal F_t^b$ from the proof of Proposition~\ref{prop:Bootstrap bound}. For $r\le s$, let $E_{r,s}$ denote zero-padding from $\mathbb R^{d+k_r}$ to $\mathbb R^{d+k_s}$. Write $\Delta_t^b:=\theta_t^b-\theta_{k_t}^*$ and $\widetilde\Delta_t^b:=E_{t,t+1}\Delta_t^b$. As in Eq.~\eqref{eq:decomp-incdim}, the error relative to the next target is
\[
\widetilde\theta_t^b-\theta_{k_{t+1}}^*=\widetilde\Delta_t^b+J_{\theta,t},
\qquad J_{\theta,t}=E_{t,t+1}\theta_{k_t}^*-\theta_{k_{t+1}}^*.
\]
The fresh observation and multiplier are independent of $\mathcal F_t^b$ by Assumption~\ref{ass:data}(i), the initialization in Section~\ref{sec:setup}, and Assumption~\ref{ass:multiplier}(i). Choose $0<a<a'<2\psi$ with $a\eta_0>1$ when $\alpha=1$. Since $\mathbb{E}[\omega_{t,b}]=1$ and $\mathbb{E}[\omega_{t,b}^2]=2$, Algorithm~\ref{algo:Sieve-SGD-padded} gives, for all sufficiently large $t$,
\begin{align*}
\mathbb{E}[\|\Delta_{t+1}^b\|_2^2\mid\mathcal F_t^b]
&=\|\widetilde\Delta_t^b+J_{\theta,t}\|_2^2
 +2\eta_t\langle\widetilde\Delta_t^b+J_{\theta,t},\bar G_{k_{t+1}}(\widetilde\theta_t^b)\rangle\\*
&\quad+2\eta_t^2\mathbb{E}[\|G_{k_{t+1}}(\widetilde\theta_t^b;U_{t+1})\|_2^2\mid\mathcal F_t^b]\\*
&\le (1-a'\eta_t+4C_L\eta_t^2\zeta_0(k_{t+1})^2)\|\widetilde\Delta_t^b+J_{\theta,t}\|_2^2
 +C\eta_t k_{t+1}^{-2\varphi}+Ck_{t+1}\eta_t^2\\*
&\le (1-a\eta_t)\|\widetilde\Delta_t^b+J_{\theta,t}\|_2^2+C\eta_t k_{t+1}^{-2\varphi}+Ck_{t+1}\eta_t^2.
\end{align*}
The first inequality uses the drift bound in Step~3 and the gradient second-moment bound in Step~2 of the proof of Proposition~\ref{prop:incdim-risk}, with the latter multiplied by $\mathbb E[\omega_{t,b}^2]=2$. The last inequality uses $4C_L\eta_t\zeta_0(k_{t+1})^2\le a'-a$ from Assumption~\ref{ass:uniform}(ii).

The jump $J_{\theta,t}$ affects only the new coordinates, where $\widetilde\Delta_t^b$ is zero. Hence
\[
\|\widetilde\Delta_t^b+J_{\theta,t}\|_2^2=\|\Delta_t^b\|_2^2+\sum_{j=k_t+1}^{k_{t+1}}c_j^2.
\]
Taking expectations and using $k_{t+1}^{-2\varphi}=O(\eta_t)$, we obtain Eq.~\eqref{eq:recursion-simplified-proof} for $\mathbb{E}[\|\Delta_t^b\|_2^2]$ with different constants. Fix $t_0\ge1$ large enough that this recursion holds and $0\le 1-a\eta_t\le1$ for all $t\ge t_0$. By Assumptions~\ref{ass:uniform}(i)--(ii) and~\ref{ass:multiplier}(i), induction over the first $t_0$ updates gives $\sup_b\mathbb E[\|\Delta_{t_0}^b\|_2^2]<\infty$. Step~4 of the proof of Proposition~\ref{prop:incdim-risk} and Assumption~\ref{ass:uniform}(i) now yield, uniformly in $b$,
\[
\mathbb E[\|\Delta_t^b\|_{d,k_t}^2]\le C_L\mathbb E[\|\Delta_t^b\|_2^2]=O(k_tt^{-\alpha}).
\] \qed

\subsection*{Proof of Theorem~\ref{thm:padded-bootstrap}}
\paragraph{Step 1: Difference between the original and bootstrap iterates.}
Take $t_0$ as in the proof of Theorem~\ref{thm:incdim-clt}, increasing it if necessary for the bounds below. By Assumption~\ref{ass:uniform}(ii), the cap is inactive for $t\ge t_0$. For each $T$, let $b\in\{1,\ldots,\mathcal B\}$ be an arbitrary deterministic replication index. Retain $E_{r,s}$ and $\Delta_t^b$ from the preceding proof and write $\Delta_t:=\theta_t-\theta_{k_t}^*$. With $\Phi:=\Phi^{k_{t+1}}(w_{t+1})$, subtract the two updates in Algorithm~\ref{algo:Sieve-SGD-padded}. The target jump $J_{\theta,t}$ in Eq.~\eqref{eq:decomp-incdim} cancels in the difference of the two paths. Under squared loss, we obtain
\begin{align*}
\theta_{t+1}^b-\theta_{t+1}
&=(I-\eta_t\Phi\Phi^\top)E_{t,t+1}(\theta_t^b-\theta_t)
+\eta_t(\omega_{t,b}-1)G_{k_{t+1}}(\widetilde\theta_t^b;U_{t+1})\\*
&=(I-\eta_t A_{k_{t+1}})E_{t,t+1}(\theta_t^b-\theta_t)\\
&\quad+\eta_t(\omega_{t,b}-1)G_{k_{t+1}}(\theta_{k_{t+1}}^*;U_{t+1})+\eta_t R_t^b,\\
R_t^b
&:=-(\Phi\Phi^\top-A_{k_{t+1}})E_{t,t+1}(\theta_t^b-\theta_t)
-(\omega_{t,b}-1)\Phi\Phi^\top(\widetilde\theta_t^b-\theta_{k_{t+1}}^*).
\end{align*}
{By Assumption~\ref{ass:multiplier}(i) and the independence used in the proof of Proposition~\ref{prop:padded-bootstrap-risk}, $\mathbb{E}[R_t^b\mid\mathcal{F}_t^b]=0$.}

{To bound $\mathbb{E}[|u^\top R_t^b|^2]$ for deterministic $u$, consider the largest second moment of the difference along a unit vector,
\[
m_t:=\left\|\mathbb{E}[(\theta_t^b-\theta_t)(\theta_t^b-\theta_t)^\top]\right\|_{\operatorname{op}}
=\sup_{\|u\|_2=1}\mathbb{E}[|u^\top(\theta_t^b-\theta_t)|^2].
\]
For the second term of $R_t^b$, write
\[
\widetilde\theta_t^b-\theta_{k_{t+1}}^*
=E_{t,t+1}(\theta_t^b-\theta_t)+(\widetilde\theta_t-\theta_{k_{t+1}}^*).
\]
Since zero-padding preserves the Euclidean norm, the second moment matrix of the first term on the right is bounded by $m_t I$. For the second term, Eq.~\eqref{eq:padded-iterate-second-moment} in Step~3 of the proof of Theorem~\ref{thm:incdim-clt} gives the bound $C\eta_t I$. Thus $\mathbb{E}[vv^\top]\preceq C(m_t+\eta_t)I$ for both $v=E_{t,t+1}(\theta_t^b-\theta_t)$ and $v=\widetilde\theta_t^b-\theta_{k_{t+1}}^*$. In either case $v$ is independent of $\Phi$. Conditioning on $\Phi$ and using Assumption~\ref{ass:uniform}(i), we obtain}
\begin{align*}
\mathbb{E}[|u^\top\Phi\Phi^\top v|^2]
&=\mathbb{E}[(u^\top\Phi)^2\Phi^\top\mathbb{E}[vv^\top]\Phi]\\*
&\le C(m_t+\eta_t)\mathbb{E}[(u^\top\Phi)^2\|\Phi\|_2^2]\\*
&\le C\zeta_0(k_{t+1})^2(m_t+\eta_t)\|u\|_2^2.
\end{align*}
Subtracting $A_{k_{t+1}}$ from $\Phi\Phi^\top$ only reduces the conditional second moment given the past. {Since $\mathbb{E}[(\omega_{t,b}-1)^2]=1$ by Assumption~\ref{ass:multiplier}(i), it follows that
\[
\mathbb{E}[|u^\top R_t^b|^2]\le C\zeta_0(k_{t+1})^2(m_t+\eta_t)\|u\|_2^2.
\]}

For any unit vector $u$, Assumptions~\ref{ass:multiplier}(i) and~\ref{ass:uniform}(i), (iv), (v) also give
\[
\mathbb{E}\!\left[|(\omega_{t,b}-1)u^\top G_{k_{t+1}}(\theta_{k_{t+1}}^*;U_{t+1})|^2\right]
=u^\top\Omega_{k_{t+1}}u+\{u^\top\bar G_{k_{t+1}}(\theta_{k_{t+1}}^*)\}^2\le C.
\]
Both $(\omega_{t,b}-1)u^\top G_{k_{t+1}}(\theta_{k_{t+1}}^*;U_{t+1})$ and $u^\top R_t^b$ are centered given $\mathcal{F}_t^b$, so their cross terms with the drift vanish. We bound the square of their sum by twice the sum of their squares. Since $\|I-\eta_t A_{k_{t+1}}\|_{\operatorname{op}}\le1-\psi\eta_t$ by Assumption~\ref{ass:uniform}(i) for $t\ge t_0$, taking the supremum over $u$ gives
\begin{align*}
m_{t+1}
&\le (1-\psi\eta_t)^2m_t+C\eta_t^2\{1+\zeta_0(k_{t+1})^2(m_t+\eta_t)\}\\*
&\le (1-a\eta_t)m_t+C\eta_t^2.
\end{align*}
The last inequality follows from $\eta_t\zeta_0(k_{t+1})^2\to0$ in Assumption~\ref{ass:uniform}(ii) for any fixed $0<a<2\psi$. Choose $a\eta_0>1$ when $\alpha=1$, as in the proof of Proposition~\ref{prop:padded-bootstrap-risk}. Since $m_{t_0}=O(1)$, we obtain $m_t=O(\eta_t)$ by iteration and Lemma~\ref{lemma:sum-approx-indm}. Substituting this bound into the estimate for $R_t^b$ yields
\[
\mathbb{E}[|u^\top R_t^b|^2]\le C\eta_t\zeta_0(k_{t+1})^2\|u\|_2^2.
\]

\paragraph{Step 2: Linear representation and conditional variance.}
To use the same matrix product $K_{t,T}$ as in the proof of Theorem~\ref{thm:incdim-clt}, we separate the contribution of the new coordinates to the population gradient. Let $J_{G,t}^b$ denote the population gradient jump $J_{G,t}$ in Eq.~\eqref{eq:decomp-incdim} evaluated at $\theta_t^b$ in place of $\theta_t$. Since the population gradient has slope $-A_k$ under squared loss,
\begin{align*}
(I-\eta_t A_{k_{t+1}})E_{t,t+1}(\theta_t^b-\theta_t)
&=E_{t,t+1}(I-\eta_t A_{k_t})(\theta_t^b-\theta_t)\\*
&\quad+\eta_t(J_{G,t}^b-J_{G,t}).
\end{align*}
In the formula for $J_{G,t}$ in Step~1 of the proof of Proposition~\ref{prop:incdim-risk}, the coefficients $c_j$ cancel when we subtract the two gradient jumps, leaving
\[
J_{G,t}^b-J_{G,t}=-\sum_{j=k_t+1}^{k_{t+1}}h_j^\top(\theta_{1,t}^b-\theta_{1,t})e_{d+j},
\]
where $h_j:=\mathbb{E}[x_tp_j(v_t)]$ and $e_{d+j}$ is the $(d+j)$th coordinate vector in $\mathbb R^{d+k_{t+1}}$.

Recall that $K_{t,T}=Q_{t+1,T}E_{t+1,T}$ in the proof of Theorem~\ref{thm:incdim-clt}. Equivalently, $K_{T-1,T}=I_{d+k_T}$ and
\[
K_{s-1,T}=K_{s,T}E_{s,s+1}(I-\eta_s A_{k_s}),\qquad t_0\le s<T.
\]
For $t_0\le t<T$, set
\[
X_{T,t}:=T^{\alpha/2}\eta_t B_{k_T}^\top K_{t,T}G_{k_{t+1}}(\theta_{k_{t+1}}^*;U_{t+1}).
\]
Iterating the difference recursion gives
\begin{align*}
T^{\alpha/2}B_{k_T}^\top(\theta_T^b-\theta_T)
&=T^{\alpha/2}B_{k_T}^\top K_{t_0-1,T}(\theta_{t_0}^b-\theta_{t_0})
 +\sum_{t=t_0}^{T-1}(\omega_{t,b}-1)X_{T,t}\\*
&\quad+T^{\alpha/2}\sum_{t=t_0}^{T-1}\eta_t B_{k_T}^\top K_{t,T}(J_{G,t}^b-J_{G,t})\\*
&\quad+T^{\alpha/2}\sum_{t=t_0}^{T-1}\eta_t B_{k_T}^\top K_{t,T}R_t^b.
\end{align*}
By Assumption~\ref{ass:uniform}(i) and $C_L\eta_s\le1$ for $s\ge t_0$,
\[
\|K_{t,T}\|_{\operatorname{op}}\le\prod_{s=t+1}^{T-1}(1-\psi\eta_s)\le e^{-\psi\tau_{t,T}},
\qquad \tau_{t,T}:=\sum_{s=t+1}^{T-1}\eta_s.
\]
By Assumption~\ref{ass:uniform}(i) and the proofs of Propositions~\ref{prop:incdim-risk} and~\ref{prop:padded-bootstrap-risk}, $\mathbb E[\|\theta_{t_0}^b-\theta_{t_0}\|_2^2]=O(1)$, so the contribution of $\theta_{t_0}^b-\theta_{t_0}$ tends to zero in $L_2$ under the joint law. For $\alpha=1$, this uses $Te^{-2\psi\tau_{t_0-1,T}}=O(T^{1-2\psi\eta_0})=o(1)$.

For the gradient jumps, recall $\iota_t:=\mathbf 1\{k_{t+1}>k_t\}$. Bessel's inequality gives $\sum_{j\ge1}\|h_j\|_2^2<\infty$. Using the definition of $m_t$ in Step~1, we obtain
\begin{align*}
\mathbb{E}[\|J_{G,t}^b-J_{G,t}\|_2^2]
&=\sum_{j=k_t+1}^{k_{t+1}}\mathbb{E}\!\left[|h_j^\top(\theta_{1,t}^b-\theta_{1,t})|^2\right]\\*
&\le m_t\sum_{j=k_t+1}^{k_{t+1}}\|h_j\|_2^2
\le C\eta_t\iota_t.
\end{align*}
The last inequality uses $m_t=O(\eta_t)$ from Step~1. By Cauchy--Schwarz, $\mathbb E[\|J_{G,t}^b-J_{G,t}\|_2]\le C\iota_t$, so the bound for $R_{T,G}$ in Step~2 of the proof of Theorem~\ref{thm:incdim-clt} yields
\[
\mathbb{E}\!\left[\left\|T^{\alpha/2}\sum_{t=t_0}^{T-1}\eta_t K_{t,T}(J_{G,t}^b-J_{G,t})\right\|_2\right]\le CT^{\alpha/2}\sum_{t=t_0}^{T-1}\eta_t\|K_{t,T}\|_{\operatorname{op}}\iota_t=o(1).
\]
Martingale orthogonality and the bound on $R_t^b$ give
\[
\mathbb{E}\!\left[\left|T^{\alpha/2}\sum_{t=t_0}^{T-1}\eta_t B_{k_T}^\top K_{t,T}R_t^b\right|^2\right]
\le CT^\alpha\sum_{t=t_0}^{T-1}\eta_t^2e^{-2\psi\tau_{t,T}}\eta_t\zeta_0(k_{t+1})^2=o(1).
\]
The last step uses $\eta_t\zeta_0(k_{t+1})^2\to0$ from Assumption~\ref{ass:uniform}(ii) and the weight bound in Step~4 of the proof of Theorem~\ref{thm:incdim-clt}. Combining these bounds and using $\sup_T\|B_{k_T}\|_2<\infty$, we obtain
\[
T^{\alpha/2}B_{k_T}^\top(\theta_T^b-\theta_T)=\sum_{t=t_0}^{T-1}(\omega_{t,b}-1)X_{T,t}+o_p(1).
\]
This representation also holds if $B_{k_T}$ on the left and in $X_{T,t}$ is replaced by any deterministic sequence of uniformly bounded vectors.

By Assumption~\ref{ass:multiplier}(i), given $\mathcal F_T$ the summands $(\omega_{t,b}-1)X_{T,t}$ are independent and centered, with total variance $V_T^b:=\sum_{t=t_0}^{T-1}X_{T,t}^2$. Put $\sigma_T^2:=B_{k_T}^\top\Sigma_{k_T}B_{k_T}$. Let $V_T$ be the predictable variance in Step~4 of the proof of Theorem~\ref{thm:incdim-clt} with the same starting time $t_0$. Since $b_{t+1}:=\bar G_{k_{t+1}}(\theta_{k_{t+1}}^*)=\mathbb E[G_{k_{t+1}}(\theta_{k_{t+1}}^*;U_{t+1})]$,
\begin{align*}
\mathbb{E}[V_T^b]
&=T^\alpha\sum_{t=t_0}^{T-1}\eta_t^2B_{k_T}^\top K_{t,T}(\Omega_{k_{t+1}}+b_{t+1}b_{t+1}^\top)K_{t,T}^\top B_{k_T}\\*
&=V_T+T^\alpha\sum_{t=t_0}^{T-1}\eta_t^2(B_{k_T}^\top K_{t,T}b_{t+1})^2\\*
&=\sigma_T^2+o(1).
\end{align*}
Step~4 of the proof of Theorem~\ref{thm:incdim-clt} gives $V_T=\sigma_T^2+o(1)$. By Assumption~\ref{ass:uniform}(i), (iv), $\|b_{t+1}\|_2^2=O(k_{t+1}^{-2\varphi})$, so the term involving $b_{t+1}$ is $o(1)$ by the weight bound above.

\paragraph{Step 3: Conditional asymptotic normality and coverage.}
Assumption~\ref{ass:uniform}(ii) bounds the fourth moment of the gradient noise at $\theta_{k_{t+1}}^*$, and parts (i) and (iv) bound the Euclidean norm of $b_{t+1}$. This gives $\mathbb{E}[\|G_{k_{t+1}}(\theta_{k_{t+1}}^*;U_{t+1})\|_2^4]\le Ck_{t+1}^2$. Hence
\[
\sum_{t=t_0}^{T-1}\mathbb{E}[X_{T,t}^4]\le CT^{2\alpha}\sum_{t=t_0}^{T-1}\eta_t^4e^{-4\psi\tau_{t,T}}k_{t+1}^2=o(1).
\]
For $\alpha<1$, the part before $T/2$ is exponentially small and the remaining exponential weights sum to $O(T^\alpha)$, giving $O(T^{2\nu-\alpha})$ on the latter part. For $\alpha=1$, let $c:=\psi\eta_0>1/2$. As in Step~4 of the proof of Theorem~\ref{thm:incdim-clt}, since $\nu<1/2$,
\[
\sum_{t=t_0}^{T-1}\mathbb E[X_{T,t}^4]
\lesssim T^{2-4c}\sum_{t=t_0}^{T-1}t^{4c-4+2\nu}
\lesssim (T^{-1+2\nu}+T^{2-4c})\log T=o(1).
\]

The $X_{T,t}$ are independent across $t$ by Assumption~\ref{ass:data}(i) and the deterministic dimension path. Hence
\[
\operatorname{Var}[V_T^b]=\sum_{t=t_0}^{T-1}\operatorname{Var}[X_{T,t}^2]\le\sum_{t=t_0}^{T-1}\mathbb{E}[X_{T,t}^4]=o(1).
\]
Since $\mathbb{E}[V_T^b]=\sigma_T^2+o(1)$ and $\liminf_T\sigma_T^2>0$, we have $V_T^b/\sigma_T^2\xrightarrow{p}1$. By Assumption~\ref{ass:multiplier}(i) and (ii), for any $\epsilon>0$,
\begin{align*}
&\sum_{t=t_0}^{T-1}\mathbb{E}_\omega\!\left[(\omega_{t,b}-1)^2X_{T,t}^2\mathbf 1\{|(\omega_{t,b}-1)X_{T,t}|>\epsilon\}\right]\\*
&\qquad\le\epsilon^{-2}\sum_{t=t_0}^{T-1}X_{T,t}^4\mathbb{E}[|\omega_{t,b}-1|^4]
\le C\epsilon^{-2}\sum_{t=t_0}^{T-1}X_{T,t}^4=o_p(1).
\end{align*}
The last limit follows from the fourth-moment bound and Markov's inequality. As in the proof of Theorem~\ref{thm:bootstrap}, conditional Lindeberg--Feller yields
\[
\sigma_T^{-1}\sum_{t=t_0}^{T-1}(\omega_{t,b}-1)X_{T,t}\bootweak N(0,1).
\]

{Under Assumption~\ref{ass:functional}(ii)(b), the uniform expansion applies to both iterates because Propositions~\ref{prop:incdim-risk} and \ref{prop:padded-bootstrap-risk} give $\|\Delta_T\|_{d,k_T}+\|\Delta_T^b\|_{d,k_T}=O_p(\sqrt{k_T}T^{-\alpha/2})$.} For part (ii)(a), use the bounded columns of $C_k$ from the proof of Theorem~\ref{thm:inference}. Then
\[
T^{\alpha/2}C_{k_T}^{\top}\Delta_T^b
=T^{\alpha/2}C_{k_T}^{\top}\Delta_T+T^{\alpha/2}C_{k_T}^{\top}(\theta_T^b-\theta_T)=O_p(1).
\]
Step~5 of the proof of Theorem~\ref{thm:incdim-clt} gives $T^{\alpha/2}C_{k_T}^\top\Delta_T=O_p(1)$. For the second term, apply Step~2 to each column of $C_{k_T}$. The weight bound in Step~2 and Assumption~\ref{ass:uniform}(i), (iv), (v) give bounded second moments for the multiplier sums. The risk bounds give consistency, so the local $C^1$ expansion applies to both iterates. With $D_T^b=g_{k_T}(\theta_T^b)-\widehat g_T$ as in Algorithm~\ref{algo:Sieve-SGD-padded}, either functional expansion combined with Step~2 gives
\begin{align*}
T^{\alpha/2}D_T^b
&=T^{\alpha/2}B_{k_T}^{\top}(\theta_T^b-\theta_T)+o_p(1)\\*
&=\sum_{t=t_0}^{T-1}(\omega_{t,b}-1)X_{T,t}+o_p(1)
\end{align*}
under the joint law. The remainder is also $o_{p_\omega}(1)$ by Step~2 of the proof of Theorem~\ref{thm:bootstrap}. Since $\liminf_T\sigma_T^2>0$, conditional Slutsky gives
\[
\sigma_T^{-1}T^{\alpha/2}D_T^b\bootweak N(0,1).
\]

Let $\widehat F_T$ be the empirical distribution function of $\{\sigma_T^{-1}T^{\alpha/2}D_T^b\}_{b=1}^{\mathcal B}$ and let $z_p$ be the standard normal $p$-quantile for $0<p<1$. Conditional independence under Assumption~\ref{ass:multiplier}(i) gives $\operatorname{Var}[\widehat F_T(z_p)\mid\mathcal F_T]\le 1/(4\mathcal B)$. Thus, as $T\to\infty$ with $\mathcal B\to\infty$, the triangle and Cauchy--Schwarz inequalities give
\begin{align*}
\mathbb{E}[|\widehat F_T(z_p)-p|]
&\le\mathbb{E}\!\left[\left|\mathbb{E}_{\omega}[\widehat F_T(z_p)]-p\right|\right]
+\frac{1}{2\sqrt{\mathcal B}}\\*
&\le\sup_{1\le b\le\mathcal B}\mathbb{E}\!\left[\left|
\mathbb{P}\!\left[\sigma_T^{-1}T^{\alpha/2}D_T^b\le z_p\mid\mathcal{F}_T\right]-p\right|\right]
+\frac{1}{2\sqrt{\mathcal B}}\to0.
\end{align*}
For each $T$, take a deterministic $b$ attaining the supremum. Along this sequence the conditional probability converges to $p$ in $L_1$ by the conditional CLT and boundedness.
Since the standard normal distribution function is continuous and strictly increasing,
\[
\sigma_T^{-1}T^{\alpha/2}q_{p,T}^{\omega}\xrightarrow{p}z_p,\qquad 0<p<1.
\]
The endpoints in Algorithm~\ref{algo:Sieve-SGD-padded}, the quantile limits and Theorem~\ref{thm:incdim-clt} give
\[
\mathbb{P}[g_0\in CI_{Q,T}]
=\mathbb{P}\!\left[q_{\gamma/2,T}^{\omega}\le\widehat g_T-g_0\le q_{1-\gamma/2,T}^{\omega}\right]
\to 1-\gamma
\]
{for both $g_0=g_{k_T}(\theta_{k_T}^*)$ and $g_0=g(\theta_1^*,\lambda^*)$.} \qed

\end{APPENDICES}

\end{document}

%% file: Preamble.tex
\usepackage{amsmath,amsfonts,amssymb,placeins}
\usepackage{mathtools}
    \allowdisplaybreaks
\usepackage{bm}
\usepackage[mathscr]{euscript}
\usepackage{enumitem}
\usepackage{graphicx}
\usepackage{subcaption}
\usepackage{multirow}
\usepackage{booktabs}
\usepackage{microtype}
\usepackage{fix-cm}
\usepackage[ruled,vlined]{algorithm2e}
\usepackage{physics}
\usepackage{xfrac}
\usepackage{nicematrix}
\usepackage{tikz, pgfplots}
\pgfplotsset{compat=1.16}
\usepackage[para]{threeparttable}

%% file: algorithm1.tex
\begin{algorithm}[ht]
	\caption{Fixed-Within-Run Semi-SGD with Multiplier Bootstrap}
	\label{algo:Sieve-SGD-SMR}
	\SetAlgoLined
	\DontPrintSemicolon
	\SetKwInOut{Input}{Input}
	\SetKwInOut{Init}{Initialization}
	\SetKwInOut{Output}{Output}

	\providecommand{\sgdMultiplierInput}{multipliers satisfying Assumption~\ref{ass:multiplier}}
	\Input{Data stream $\{U_t=(y_t,w_t)\}_{t=1}^T$; sieve dimension $k_T$ fixed throughout the run; basis $P^{k_T}$; scalar functional $g_{k_T}$; number of bootstrap paths $\mathcal B$; confidence level $1-\gamma$; and \sgdMultiplierInput.}

	\Init{Choose $\theta_0\in\mathbb R^{d+k_T}$ and set $\theta_0^b=\theta_0$ for $b=1,\ldots,\mathcal B$. Choose $\alpha\in(1/2,1]$, $\eta_0>0$, and a sufficiently small $\bar\eta>0$. Use the
step sizes $\eta_{t,T}$ in Eq.~\eqref{eq:fixed-step} for $t=0,\ldots,T-1$.}

	\For{$t=0,\ldots,T-1$}{
		Construct $\phi_{t+1}\leftarrow\Phi^{k_T}(w_{t+1})
		=\bigl(x_{t+1}^\top,P^{k_T}(v_{t+1})^\top\bigr)^\top$\;

		Update the original Semi-SGD path:
		$\theta_{t+1}\leftarrow\theta_t+\eta_{t,T}
		\bigl(y_{t+1}-\phi_{t+1}^\top\theta_t\bigr)\phi_{t+1}$\;

		\For{$b=1,\ldots,\mathcal B$}{
			Draw $\omega_{t,b}$ independently and update
			$\theta_{t+1}^b\leftarrow\theta_t^b+\eta_{t,T}\omega_{t,b}
			\bigl(y_{t+1}-\phi_{t+1}^\top\theta_t^b\bigr)\phi_{t+1}$\;
		}
	}

	Set $\widehat g_T\leftarrow g_{k_T}(\theta_T)$ and
	$D_T^b\leftarrow g_{k_T}(\theta_T^b)-\widehat g_T$ for $b=1,\ldots,\mathcal B$\;

	Let $q_{p,T}^{\omega}$ denote the empirical $p$-quantile of the bootstrap differences $\{D_T^b\}_{b=1}^{\mathcal B}$\;

	\Output{The terminal estimate $\theta_T$, the functional estimate $\widehat g_T$, and the multiplier-quantile interval
		$CI_{Q,T}=
		[\widehat g_T-q_{1-\gamma/2,T}^{\omega},
		\widehat g_T-q_{\gamma/2,T}^{\omega}]$.}

\end{algorithm}

%% file: algorithm2.tex
\begin{algorithm}[ht]
	\caption{Padded Increasing-Dimensional Semi-SGD with Multiplier Bootstrap}
	\label{algo:Sieve-SGD-padded}
	\SetAlgoLined
	\DontPrintSemicolon
	\SetKwInOut{Input}{Input}
	\SetKwInOut{Init}{Initialization}
	\SetKwInOut{Output}{Output}

	\Input{Data stream $\{U_t=(y_t,w_t)\}_{t=1}^T$; a predetermined non-decreasing dimension path $\{k_t\}_{t=1}^T$; bases $\{P^{k_t}\}_{t=1}^T$; scalar terminal functional $g_{k_T}$; number of bootstrap paths $\mathcal B$; confidence level $1-\gamma$; and multipliers satisfying Assumption~\ref{ass:multiplier}.}

	\Init{Choose $\theta_0\in\mathbb R^{d+k_1}$ and set $\theta_0^b=\theta_0$ for $b=1,\ldots,\mathcal B$. Set $\widetilde\theta_0=\theta_0$ and $\widetilde\theta_0^b=\theta_0^b$. Choose $\alpha\in(1/2,1]$, $\eta_0>0$ and fixed $\bar\eta>0$. Set $\eta_t:=\min\{\eta_0t^{-\alpha},\bar\eta/\zeta_0(k_{t+1})^2\}$ for $t\geq1$. At $t=0$, use $\min\{\eta_0,\bar\eta/\zeta_0(k_1)^2\}$ in place of $\eta_t$ in both updates.}

	\For{$t=0,\ldots,T-1$}{
		\If{$t\geq1$}{
			Embed the original iterate into the next sieve space:
			$\widetilde\theta_t\leftarrow
			\bigl(\theta_{1,t}^\top,\theta_{2,t}^\top,
			\mathbf 0_{k_{t+1}-k_t}^\top\bigr)^\top$\;

			\For{$b=1,\ldots,\mathcal B$}{
				Embed the multiplier iterate:
				$\widetilde\theta_t^b\leftarrow
				\bigl(\theta_{1,t}^{b\top},\theta_{2,t}^{b\top},
				\mathbf 0_{k_{t+1}-k_t}^\top\bigr)^\top$\;
			}
		}

		Construct $\phi_{t+1}\leftarrow\Phi^{k_{t+1}}(w_{t+1})
		=\bigl(x_{t+1}^\top,P^{k_{t+1}}(v_{t+1})^\top\bigr)^\top$\;

		Update the original padded Semi-SGD path:
		$\theta_{t+1}\leftarrow\widetilde\theta_t+
		\eta_t\bigl(y_{t+1}-\phi_{t+1}^\top\widetilde\theta_t\bigr)\phi_{t+1}$\;

		\For{$b=1,\ldots,\mathcal B$}{
			Draw $\omega_{t,b}$ independently and update
			$\theta_{t+1}^b\leftarrow\widetilde\theta_t^b+
			\eta_t\omega_{t,b}
			\bigl(y_{t+1}-\phi_{t+1}^\top\widetilde\theta_t^b\bigr)\phi_{t+1}$\;
		}
	}

	Set $\widehat g_T\leftarrow g_{k_T}(\theta_T)$ and
	$D_T^b\leftarrow g_{k_T}(\theta_T^b)-\widehat g_T$ for $b=1,\ldots,\mathcal B$\;

	Let $q_{p,T}^{\omega}$ denote the empirical $p$-quantile of
	$\{D_T^b\}_{b=1}^{\mathcal B}$\;

	\Output{The terminal estimate $\theta_T$, the functional estimate $\widehat g_T$, and the multiplier-quantile interval
		$CI_{Q,T}=
		[\widehat g_T-q_{1-\gamma/2,T}^{\omega},
		\widehat g_T-q_{\gamma/2,T}^{\omega}]$.}
\end{algorithm}

%% file: Simulations.tex
\section{Simulations}
\label{sec:simulations}

We use Monte Carlo experiments to compare the prediction risks of the fixed and padded recursions in Algorithms~\ref{algo:Sieve-SGD-SMR} and \ref{algo:Sieve-SGD-padded} and to assess inference for a smooth functional under each recursion. At each sample size $T$, both recursions have the same terminal sieve dimension $k_T$.

\paragraph{Design.}
The observations are i.i.d. over $t$. Let $v_t\sim\mathrm{Unif}[0,1]$ and $x_t=(1,x_{1,t},x_{2,t},x_{3,t})^\top$. The binary regressor $x_{1,t}\in\{-1,1\}$ satisfies $\mathbb{P}[x_{1,t}=1\mid v_t]=3/8+v_t/4$. The covariates $x_{2,t}$ and $x_{3,t}$ are independent $\mathrm{Unif}[-\sqrt{3},\sqrt{3}]$ variables, independent of $(x_{1,t},v_t)$. We generate
\[
y_t=x_t^\top\theta_1^*+\lambda^*(v_t)+\varepsilon_t,
\qquad \theta_1^*=(1,1/2,-1/3,1/4)^\top,
\]
where $\varepsilon_t\sim N(0,4)$ is independent of $(x_t,v_t)$. The nuisance function is
\[
\lambda^*(v)=\frac{(2\pi)^5}{2\cdot5!}\left(v^5-\frac{5}{2}v^4+\frac{5}{3}v^3-\frac{1}{6}v\right).
\]
This Bernoulli-polynomial construction with a trigonometric dictionary follows the structure of \citet{zhang2022sieve}. We use a mean-zero Fourier dictionary\footnote{The nuisance function has the Fourier expansion $\lambda^*(v)=-\sum_{j\ge1}p_{2j}(v)/(\sqrt{2}j^5)$, where $p_{2j-1}(v)=\sqrt{2}\cos(2\pi jv)$ and $p_{2j}(v)=\sqrt{2}\sin(2\pi jv)$ for $j\ge1$.} and estimate the intercept jointly with the other coefficients.

We use the bounded linear functional
\[
g(\theta_1,\lambda)=e_2^\top\theta_1+\int_0^1 2v\lambda(v)\,dv,
\qquad e_2=(0,1,0,0)^\top.
\]
Its structural value is $1/2+\pi^5/945$, and the sieve approximation bias is
\[
g(\theta_1^*,\lambda^*)-g_k(\theta_k^*)=\frac{1}{\pi}\sum_{j>\lfloor k/2\rfloor}j^{-6}=O(k^{-5}).
\]
We set $k_t=1+\lfloor3(t^{1/6}-1)\rfloor$ for $t\ge1$ and take $T\in\{500,1000,2000,3000,4000,5000\}$. The Fourier coefficients satisfy the decay condition with $\varphi=9/2$. For $\alpha\in\{0.75,1\}$, $k_t\asymp t^{1/6}$ satisfies the growth restrictions for both schemes because $\alpha/9<1/6<\alpha/2$. The functional bias is negligible at the scale of inference, as $T^{\alpha/2}k_T^{-5}\to0$. For each horizon, the fixed recursion uses $k_T$ from its first update, whereas the padded recursion follows $k_t$ and appends zeros when new coordinates become active. Their respective step sizes are
\[
\eta_{t,T}=\min\{\eta_0t^{-\alpha},0.1/\zeta_0(k_T)^2\},
\qquad
\eta_t=\min\{\eta_0t^{-\alpha},1/\zeta_0(k_{t+1})^2\},
\qquad t\ge1,
\]
where $\zeta_0(k)^2=8+2\lceil k/2\rceil$. We set $\eta_0=0.75$ for $\alpha=0.75$ and $\eta_0=2$ for $\alpha=1$. At $t=0$, the step sizes are $0.1/\zeta_0(k_T)^2$ and $1/\zeta_0(k_1)^2$, respectively. We choose a smaller cap constant for the fixed recursion to limit early updates with the full terminal dictionary. All paths start from zero. At each combination of horizon, recursion and exponent, we use $M=5000$ Monte Carlo replications with $\mathcal B=2500$ multiplier paths per replication and independent $\operatorname{Exp}(1)$ weights.

\begin{figure}[p!]
\centering
\includegraphics[width=\textwidth]{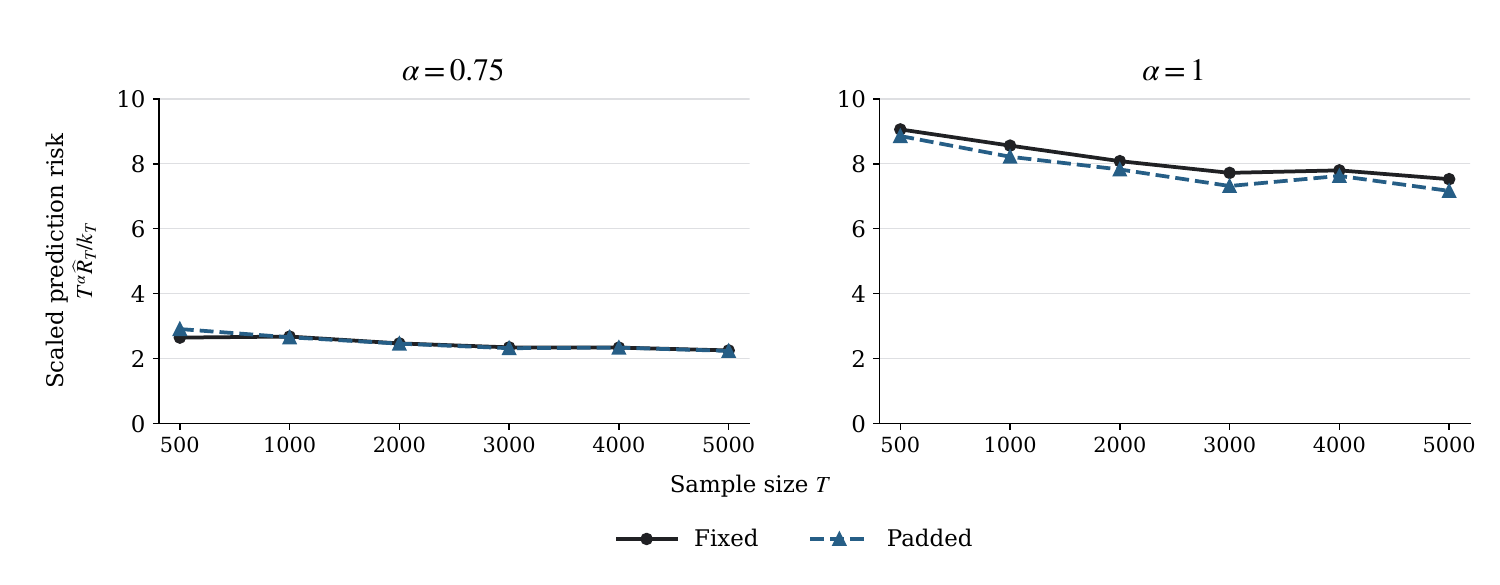}
\caption{Sieve-target prediction risk for the fixed and padded recursions, divided by $k_T T^{-\alpha}$.}
\label{fig:sim-risk}
\end{figure}

\paragraph{Prediction risk.}
For each recursion, let $\widehat R_T$ denote the Monte Carlo estimate of the prediction risk relative to the sieve target, $\mathbb{E}[\|\theta_T-\theta_{k_T}^*\|_{d,k_T}^2]$. Table~\ref{tab:sim-risk} and Figure~\ref{fig:sim-risk} report $T^\alpha\widehat R_T/k_T$, using the scale of the bounds in Propositions~\ref{Prop:Risk Bound} and \ref{prop:incdim-risk} at the terminal horizon. At $T=500$ and $\alpha=0.75$, the normalized risk is higher for the padded recursion ($2.910$ versus $2.647$). Since the two recursions use different step-size caps, the reported risk differences reflect both the choice of step sizes and the dimension paths.   From $T=1000$ onward, the two risks are nearly identical for this exponent. For $\alpha=1$, the padded recursion has a slightly lower normalized risk at every reported horizon. The normalized risks generally decline over the reported horizons.

\begin{table}[htbp!]\centering\SingleSpacedXI\small
\caption{Sieve-target prediction risk divided by $k_T T^{-\alpha}$}\label{tab:sim-risk}
\begin{tabular}{rr rr @{\hspace{1.8em}} rr}\toprule
 & & \multicolumn{2}{c}{$\alpha=0.75$} & \multicolumn{2}{c}{$\alpha=1$}\\
\cmidrule(lr){3-4}\cmidrule(lr){5-6}
$T$ & $k_T$ & Fixed & Padded & Fixed & Padded\\\midrule
500  & 6  & 2.647 & 2.910 & 9.059 & 8.855 \\
1000 & 7  & 2.679 & 2.656 & 8.560 & 8.217 \\
2000 & 8  & 2.468 & 2.460 & 8.082 & 7.825 \\
3000 & 9  & 2.346 & 2.321 & 7.721 & 7.316 \\
4000 & 9  & 2.340 & 2.338 & 7.798 & 7.627 \\
5000 & 10 & 2.252 & 2.236 & 7.527 & 7.165 \\
\bottomrule\end{tabular}
\end{table}

\begin{figure}[p!]
\centering
\includegraphics[width=\textwidth]{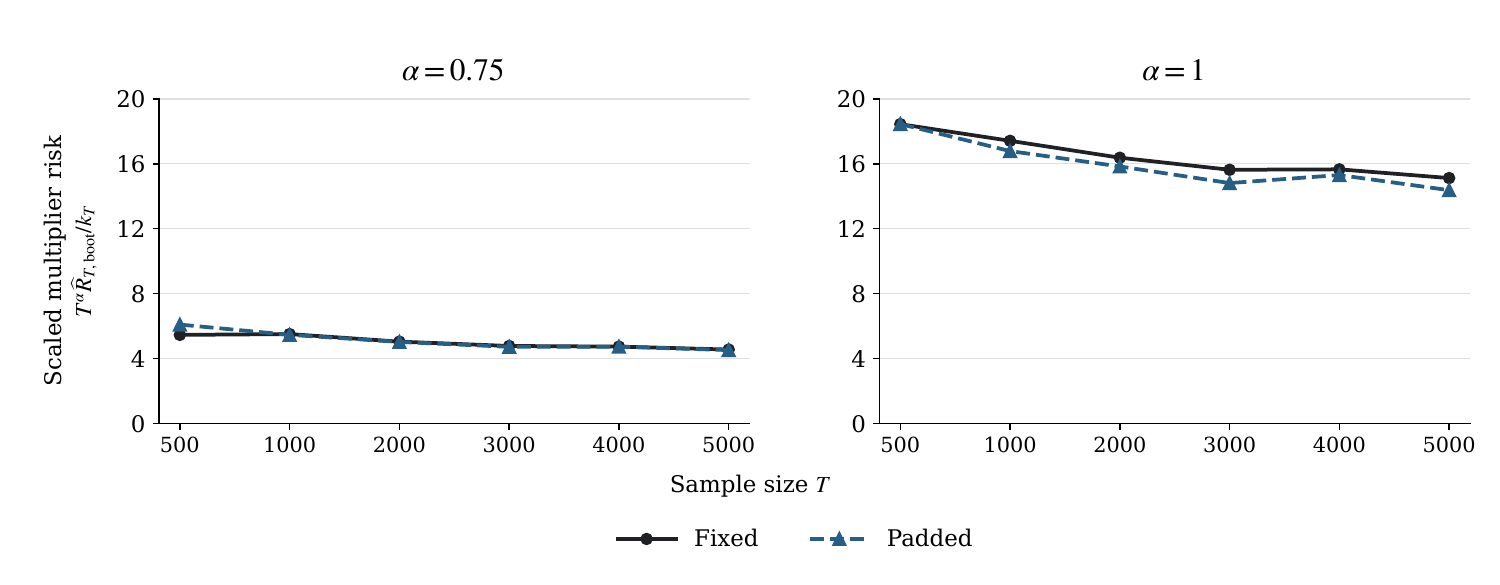}
\caption{Prediction risk of the fixed and padded multiplier iterates relative to the sieve target, averaged over the data and multiplier weights and divided by $k_T T^{-\alpha}$.}
\label{fig:sim-bootstrap-risk}
\end{figure}

\paragraph{Multiplier prediction risk.}
Let $\widehat R_{T,\mathrm{boot}}$ denote the Monte Carlo estimate of $\mathbb{E}[\|\theta_T^b-\theta_{k_T}^*\|_{d,k_T}^2]$, where the expectation is over the data and multiplier weights. Figure~\ref{fig:sim-bootstrap-risk} shows $\widehat R_{T,\mathrm{boot}}/(k_T T^{-\alpha})$ for the two multiplier recursions studied in Propositions~\ref{prop:Bootstrap bound} and \ref{prop:padded-bootstrap-risk}. The normalized multiplier risk is higher for the padded recursion at $T=500$ and $\alpha=0.75$. The two risks are close at larger sample sizes for $\alpha=0.75$ and throughout the grid for $\alpha=1$. For both exponents, the normalized multiplier risks generally decline with $T$.

\begin{figure}[p!]
\centering
\includegraphics[width=\textwidth]{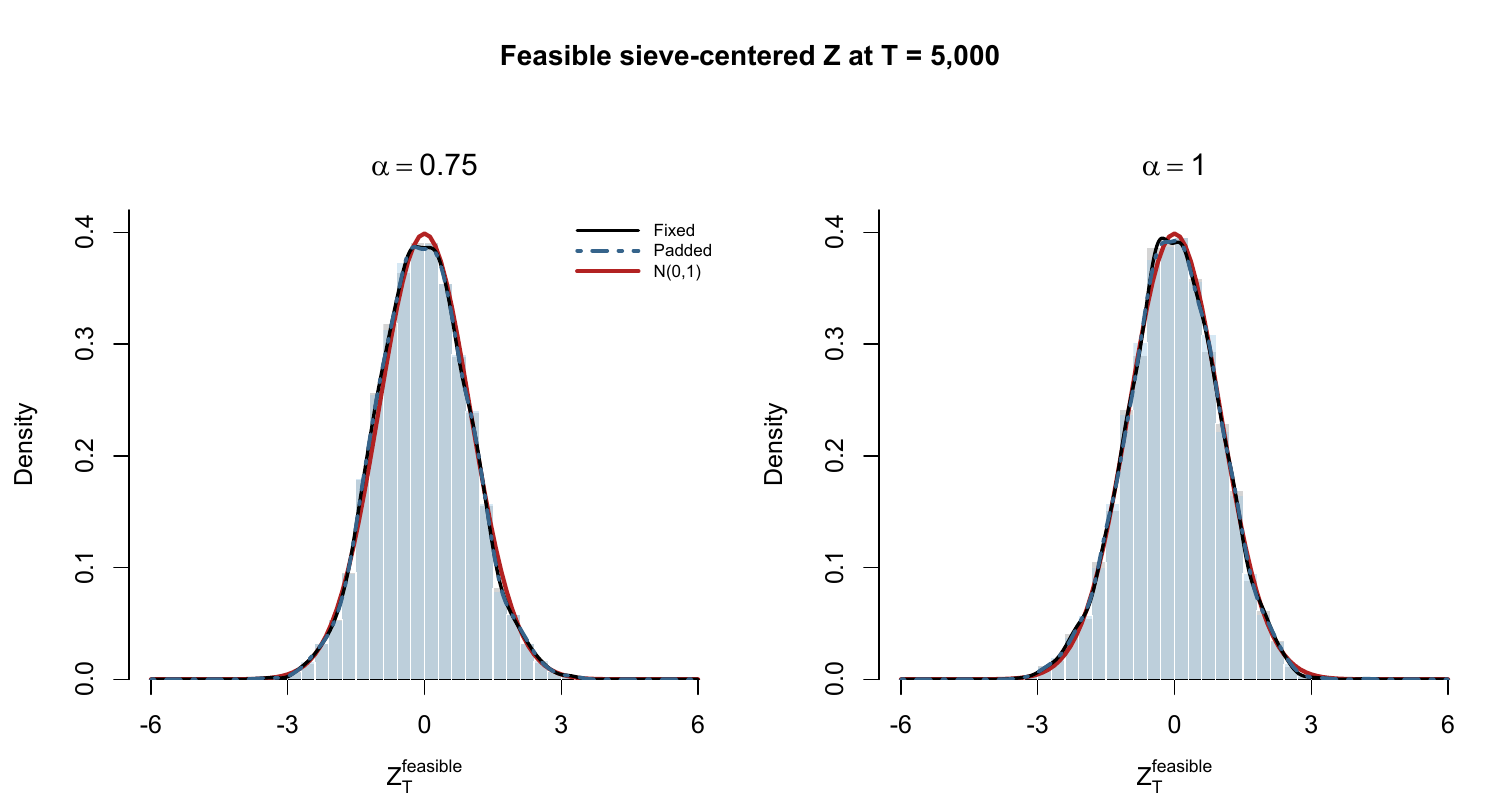}
\caption{Sampling distributions of sieve-centered functional errors at $T=5000$, standardized by multiplier bootstrap standard errors. The red curve shows the standard normal density.}
\label{fig:sim-feasible-density}
\end{figure}

\paragraph{Functional distributions.}
To assess the normal approximation in Theorems~\ref{thm:inference} and \ref{thm:incdim-clt}, we consider the sieve-centered functional error $D_T:=g_{k_T}(\theta_T)-g_{k_T}(\theta_{k_T}^*)$. Figure~\ref{fig:sim-feasible-density} reports the distribution of the studentized error $Z_T^{\mathrm{feasible}}$. In each replication, we divide $D_T$ by the sample standard deviation of the $\mathcal B$ multiplier differences $g_{k_T}(\theta_T^b)-g_{k_T}(\theta_T)$. At $T=5000$, the resulting sampling densities for both recursions are close to the standard-normal density.

\paragraph{Multiplier intervals.}
Table~\ref{tab:sim-bootstrap} reports the empirical coverage and length of the $95\%$ multiplier-quantile intervals in Algorithms~\ref{algo:Sieve-SGD-SMR} and \ref{algo:Sieve-SGD-padded} for the structural target $g(\theta_1^*,\lambda^*)$. Coverage ranges from $94.64\%$ to $95.84\%$ across the two recursions and all settings, close to the nominal $95\%$ level. At nominal coverage, the Monte Carlo standard error is approximately $0.31$ percentage points. Mean interval length decreases with $T$ for both recursions. The padded intervals are slightly longer on average at $T=500$, while the reported mean lengths differ by at most $0.001$ for $T\geq 1000$.

\begin{table}[htbp!]\centering\SingleSpacedXI\small
\caption{Empirical coverage and mean length of nominal 95\% multiplier intervals}\label{tab:sim-bootstrap}
\setlength{\tabcolsep}{4pt}
\begin{tabular}{r cccc @{\hspace{1.8em}} cccc}\toprule
 & \multicolumn{4}{c}{$\alpha=0.75$} & \multicolumn{4}{c}{$\alpha=1$}\\
\cmidrule(lr){2-5}\cmidrule(lr){6-9}
 & \multicolumn{2}{c}{Fixed} & \multicolumn{2}{c}{Padded}
 & \multicolumn{2}{c}{Fixed} & \multicolumn{2}{c}{Padded}\\
\cmidrule(lr){2-3}\cmidrule(lr){4-5}\cmidrule(lr){6-7}\cmidrule(lr){8-9}
$T$ & Coverage (\%) & Length & Coverage (\%) & Length
    & Coverage (\%) & Length & Coverage (\%) & Length\\\midrule
500  & 95.76 & 0.558 & 95.84 & 0.592 & 95.26 & 0.464 & 95.60 & 0.474 \\
1000 & 95.60 & 0.443 & 95.56 & 0.443 & 95.02 & 0.327 & 95.20 & 0.328 \\
2000 & 95.56 & 0.335 & 95.54 & 0.335 & 95.28 & 0.230 & 95.10 & 0.229 \\
3000 & 95.64 & 0.285 & 95.62 & 0.285 & 95.36 & 0.187 & 95.18 & 0.186 \\
4000 & 94.84 & 0.254 & 94.76 & 0.254 & 94.78 & 0.161 & 94.64 & 0.161 \\
5000 & 95.26 & 0.234 & 95.16 & 0.234 & 94.78 & 0.144 & 94.68 & 0.144 \\
\bottomrule\end{tabular}\end{table}

\FloatBarrier

%% file: ref.bib
@article{chen1998nonparametric,
	author  = {Chen, Xiaohong and White, Halbert},
	title   = {Nonparametric Adaptive Learning with Feedback},
	journal = {Journal of Economic Theory},
	year    = {1998},
	volume  = {82},
	number  = {1},
	pages   = {190--222},
	doi     = {10.1006/jeth.1998.2432}
}

@article{chen2007large,
  title={Large sample sieve estimation of semi-nonparametric models},
  author={Chen, Xiaohong},
  journal={Handbook of econometrics},
  volume={6},
  pages={5549--5632},
  year={2007},
  publisher={Elsevier}
}

@article{chen2026fast,
  title   = {Fast Online Inference on Semiparametric Models},
  author  = {Chen, Xiaohong and Tamer, Elie and Yao, Qingsong},
  journal = {arXiv preprint arXiv:2603.08614},
  year    = {2026},
  doi     = {10.48550/arXiv.2603.08614}
}

@techreport{chenetal2026evolution,
  author      = {Chen, Mingli and Li, Tianxi and Liu, Hongyu and Tang, Tianze and Yang, Kai and Zhang, Hanzhe and Zhang, Zhengyu and Zhou, Wen},
  title       = {The Evolution of Econometric Methods: {AI}-Augmented Topic Modeling},
  institution = {arXiv},
  year        = {2026},
  type        = {Preprint},
  number      = {2612.08511},
  url         = {https://arxiv.org/abs/2612.08511}
}

@article{demingkahn2018skill,
  author  = {Deming, David and Kahn, Lisa B.},
  title   = {Skill Requirements across Firms and Labor Markets:
             Evidence from Job Postings for Professionals},
  journal = {Journal of Labor Economics},
  year    = {2018},
  volume  = {36},
  number  = {S1},
  pages   = {S337--S369},
  doi     = {10.1086/694106}
}

@article{forneronng2021three,
  author  = {Forneron, Jean-Jacques and Ng, Serena},
  title   = {Estimation and Inference by Stochastic
             Optimization: Three Examples},
  journal = {AEA Papers and Proceedings},
  year    = {2021},
  volume  = {111},
  pages   = {626--630},
  doi     = {10.1257/pandp.20211038}
}

@article{forneron2022estimation,
  author  = {Forneron, Jean-Jacques},
  title   = {Estimation and Inference by Stochastic Optimization},
  journal = {Journal of Econometrics},
  year    = {2024},
  volume  = {238},
  number  = {2},
  pages   = {105638},
  doi     = {10.1016/j.jeconom.2023.105638}
}

@article{zhang2022sieve,
  title={A sieve stochastic gradient descent estimator for online nonparametric regression in {Sobolev} ellipsoids},
  author={Zhang, Tianyu and Simon, Noah},
  journal={Annals of statistics},
  volume={50},
  number={5},
  pages={2848--2871},
  year={2022},
  doi={10.1214/22-AOS2212}
}

@article{chen2023synthetic,
  title={Synthetic control as online linear regression},
  author={Chen, Jiafeng},
  journal={Econometrica},
  volume={91},
  number={2},
  pages={465--491},
  year={2023},
  publisher={Wiley Online Library}
}

@article{chen2020statistical,
  title={Statistical inference for model parameters in stochastic gradient descent},
  author={Chen, Xi and Lee, Jason D and Tong, Xin T and Zhang, Yichen},
  journal={The Annals of Statistics},
  volume={48},
  number={1},
  pages={251--273},
  year={2020},
  publisher={Institute of Mathematical Statistics}
}

@article{chen2021first,
  author  = {Chen, Xi and Liu, Weidong and Zhang, Yichen},
  title   = {First-Order {Newton}-Type Estimator for
             Distributed Estimation and Inference},
  journal = {Journal of the American Statistical Association},
  year    = {2022},
  volume  = {117},
  number  = {540},
  pages   = {1858--1874},
  doi     = {10.1080/01621459.2021.1891925}
}

@article{blundell2004endogeneity,
  title={Endogeneity in semiparametric binary response models},
  author={Blundell, Richard W and Powell, James L},
  journal={The Review of Economic Studies},
  volume={71},
  number={3},
  pages={655--679},
  year={2004},
  publisher={Wiley-Blackwell}
}

@article{fang2018online,
  title={Online bootstrap confidence intervals for the stochastic gradient descent estimator},
  author={Fang, Yixin and Xu, Jinfeng and Yang, Lei},
  journal={Journal of Machine Learning Research},
  volume={19},
  number={78},
  pages={1--21},
  year={2018},
  url={https://www.jmlr.org/papers/v19/17-370.html}
}

@article{robbins1951stochastic,
  title={A stochastic approximation method},
  author={Robbins, Herbert and Monro, Sutton},
  journal={The annals of mathematical statistics},
  pages={400--407},
  year={1951},
  publisher={JSTOR}
}

@article{kiefer1952stochastic,
  title={Stochastic estimation of the maximum of a regression function},
  author={Kiefer, Jack and Wolfowitz, Jacob},
  journal={The Annals of Mathematical Statistics},
  pages={462--466},
  year={1952},
  publisher={JSTOR}
}

@article{lee2007endogeneity,
  title={Endogeneity in quantile regression models: A control function approach},
  author={Lee, Sokbae},
  journal={Journal of Econometrics},
  volume={141},
  number={2},
  pages={1131--1158},
  year={2007},
  publisher={Elsevier}
}

@article{lee2022fast,
  author  = {Lee, Sokbae and Liao, Yuan and
             Seo, Myung Hwan and Shin, Youngki},
  title   = {Fast Inference for Quantile Regression
             with Tens of Millions of Observations},
  journal = {Journal of Econometrics},
  year    = {2025},
  volume  = {249},
  pages   = {105673},
  doi     = {10.1016/j.jeconom.2024.105673}
}

@article{bottou1998online,
  title={Online learning and stochastic approximations},
  author={Bottou, L{\'e}on},
  journal={On-line learning in neural networks},
  volume={17},
  number={9},
  pages={142},
  year={1998}
}

@book{kushner2003stochastic,
  title={Stochastic approximation and recursive algorithms and applications},
  author={Kushner, Harold and Yin, G George},
  volume={35},
  year={2003},
  publisher={Springer Science \& Business Media}
}

@article{newey1997convergence,
  title={Convergence rates and asymptotic normality for series estimators},
  author={Newey, Whitney K},
  journal={Journal of econometrics},
  volume={79},
  number={1},
  pages={147--168},
  year={1997},
  publisher={Elsevier}
}

@article{newey1999nonparametric,
  title={Nonparametric estimation of triangular simultaneous equations models},
  author={Newey, Whitney K and Powell, James L and Vella, Francis},
  journal={Econometrica},
  volume={67},
  number={3},
  pages={565--603},
  year={1999},
  publisher={Wiley Online Library}
}

@article{robinson1988root,
  title={Root-N-consistent semiparametric regression},
  author={Robinson, Peter M},
  journal={Econometrica: Journal of the Econometric Society},
  pages={931--954},
  year={1988},
  publisher={JSTOR}
}

@techreport{ruppert1988efficient,
  title={Efficient estimations from a slowly convergent Robbins-Monro process},
  author={Ruppert, David},
  year={1988},
  institution={Cornell University Operations Research and Industrial Engineering}
}

@article{polyak1992acceleration,
  title={Acceleration of stochastic approximation by averaging},
  author={Polyak, Boris T and Juditsky, Anatoli B},
  journal={SIAM journal on control and optimization},
  volume={30},
  number={4},
  pages={838--855},
  year={1992},
  publisher={SIAM}
}

@book{kosorok2008introduction,
	title={Introduction to empirical processes and semiparametric inference},
	author={Kosorok, Michael R},
	year={2008},
	publisher={Springer}
}

@article{olley1996dynamics,
  author = {Olley, G. Steven and Pakes, Ariel},
  title = {The Dynamics of Productivity in the Telecommunications Equipment Industry},
  journal = {Econometrica},
  year = {1996},
  volume = {64},
  number = {6},
  pages = {1263--1297},
  doi = {10.2307/2171831}
}

@article{levinsohn2003estimating,
  author = {Levinsohn, James and Petrin, Amil},
  title = {Estimating Production Functions Using Inputs to Control for Unobservables},
  journal = {The Review of Economic Studies},
  year = {2003},
  volume = {70},
  number = {2},
  pages = {317--341},
  doi = {10.1111/1467-937X.00246}
}

@article{einav2013impact,
  author = {Einav, Liran and Jenkins, Mark and Levin, Jonathan},
  title = {The Impact of Credit Scoring on Consumer Lending},
  journal = {The RAND Journal of Economics},
  year = {2013},
  volume = {44},
  number = {2},
  pages = {249--274},
  doi = {10.1111/1756-2171.12015}
}

@article{deschenes2007economic,
  author = {Desch{\^e}nes, Olivier and Greenstone, Michael},
  title = {The Economic Impacts of Climate Change: Evidence from Agricultural Output and Random Fluctuations in Weather},
  journal = {American Economic Review},
  year = {2007},
  volume = {97},
  number = {1},
  pages = {354--385},
  doi = {10.1257/aer.97.1.354}
}

@inproceedings{gower2019sgd,
  title = {{SGD}: General Analysis and Improved Rates},
  author = {Gower, Robert Mansel and Loizou, Nicolas and Qian, Xun and Sailanbayev, Alibek and Shulgin, Egor and Richt{\'a}rik, Peter},
  booktitle = {Proceedings of the 36th International Conference on Machine Learning},
  series = {Proceedings of Machine Learning Research},
  volume = {97},
  pages = {5200--5209},
  year = {2019},
  url = {https://proceedings.mlr.press/v97/qian19b.html}
}

@article{zhu2023online,
	author = {Zhu, Wanrong and Chen, Xi and Wu, Wei Biao},
	title = {Online Covariance Matrix Estimation in Stochastic Gradient Descent},
	journal = {Journal of the American Statistical Association},
	year = {2023},
	volume = {118},
	number = {541},
	pages = {393--404},
	doi = {10.1080/01621459.2021.1933498},
	url = {https://doi.org/10.1080/01621459.2021.1933498}
}
